\documentclass[11pt]{article}

\usepackage[T1]{fontenc}
\usepackage[utf8]{inputenc}
\usepackage[margin=1in]{geometry}
\usepackage{amsmath,amssymb,amsthm,mathtools}
\usepackage{array}
\usepackage{booktabs}
\usepackage{tabularx}
\usepackage{enumitem}
\usepackage{float}
\usepackage{tikz}
\usetikzlibrary{arrows.meta,positioning,shapes.geometric}
\usepackage[colorlinks=true,linkcolor=blue!60!black,citecolor=green!45!black,urlcolor=blue!60!black]{hyperref}
\usepackage[nameinlink,capitalize]{cleveref}

\allowdisplaybreaks[1]
\newcolumntype{L}[1]{>{\raggedright\arraybackslash}p{#1}}
\newcolumntype{Y}{>{\raggedright\arraybackslash}X}

\newtheorem{theorem}{Theorem}[section]
\newtheorem{proposition}[theorem]{Proposition}
\newtheorem{lemma}[theorem]{Lemma}
\newtheorem{corollary}[theorem]{Corollary}
\theoremstyle{definition}
\newtheorem{definition}[theorem]{Definition}
\newtheorem{example}[theorem]{Example}
\theoremstyle{remark}
\newtheorem*{approximation}{Uniform approximation by discrete payments}
\newtheorem{remark}[theorem]{Remark}

\newcommand{\E}{\mathbb{E}}
\newcommand{\Prob}{\Pr}
\newcommand{\R}{\mathbb{R}}
\newcommand{\N}{\mathbb{N}}
\newcommand{\ind}{\mathbf{1}}
\newcommand{\OPT}{\mathrm{OPT}}
\newcommand{\Leb}{\operatorname{Leb}}
\newcommand{\supp}{\operatorname{supp}}
\newcommand{\conv}{\operatorname{conv}}
\newcommand{\Unif}{\mathrm{Unif}}
\newcommand{\Bern}{\mathrm{Bern}}
\newcommand{\Bin}{\mathrm{Bin}}

\title{Sharp \texorpdfstring{$1/n$}{1/n} Convergence Rates in Prophet Inequalities}
\author{
  Dongchen Li\\
  School of Computing and Data Science, The University of Hong Kong\\
  \texttt{dongchen.li@connect.hku.hk}
}
\date{}
\hypersetup{
  pdftitle={Sharp 1/n Convergence Rates in Prophet Inequalities},
  pdfauthor={Dongchen Li},
  pdfsubject={Finite-horizon bounds for optimal stopping with known distributions},
  pdfkeywords={prophet inequalities, optimal stopping, prophet secretary, order selection}
}

\begin{document}
\maketitle

\begin{abstract}
In single-choice prophet inequalities, a gambler observes $n$ independent nonnegative values with known distributions and irrevocably accepts at most one, competing against the expected maximum. Across fixed order, random order with visible identities ($\mathrm{ro}$, prophet secretary), order selection ($\mathrm{os}$), and i.i.d.\ ($\mathrm{iid}$), how fast do the worst-case competitive ratios $R_n^\bullet$ approach their limits? In fixed order, the classical $1/2$ ratio is tight for all $n\ge 2$. At the other end, the i.i.d.\ limit $\Gamma^\star=(1+\alpha_\star)^{-1}\approx 0.74544$ ($\int_0^1(\alpha_\star+x-x\log x)^{-1}\,dx=1$) comes from the Hill--Kertz recursion, and prior work proved that order selection shares $\Gamma^\star$ with a $\Theta(1/n)$ gap for both. In random order, successive bounds narrow the unknown limit $\rho$ to $[0.7000149,0.7235)$, leaving open its convergence rate and the exact i.i.d.\ leading constant.

We resolve both. Controlling the singular endpoint of the Hill--Kertz recursion yields
\[
  R_n^{\mathrm{iid}}-\Gamma^\star
  =\frac{C_{\mathrm{iid}}}{n}-\frac{C_{\mathrm{iid}}}{6}\frac{\log n}{n^2}+O(n^{-2}),
  \qquad C_{\mathrm{iid}}=\frac{(\Gamma^\star)^2}{2D_\star}\approx 0.2435486590,
\]
where $D_\star=\int_0^1(\alpha_\star+x-x\log x)^{-2}\,dx$. This gives the exact leading constant, a logarithmic second-order term, and $\limsup_n n(R_n^{\mathrm{os}}-\Gamma^\star)\le C_{\mathrm{iid}}$ for order selection. For random order, without knowing $\rho$, we prove $R_n^{\mathrm{ro}}-\rho=\Theta(1/n)$ ($R_n^{\mathrm{ro}}\ge\rho$). The upper bound compresses large instances and controls continuation-value curvature; the lower bound pairs an observation of the remaining rare-item count near a threshold with a three-rate comparison. The existence and values of the leading constants for order selection and random order remain open.
\end{abstract}

%==============================================================================
\section{Introduction}
\label{sec:intro}
%==============================================================================

A gambler observes independent nonnegative values $X_1,\ldots,X_n$ sequentially, knows their distributions, and may irrevocably accept at most one value. Accepting nothing pays zero. The prophet receives the maximum, whose expectation we assume satisfies $0<\OPT(X_1,\ldots,X_n):=\E[\max_{i\le n}X_i]<\infty$. We consider four arrival models.
\begin{enumerate}[leftmargin=2em,itemsep=2pt]
  \item In \emph{fixed order} ($\mathrm{fix}$), the items arrive in the specified order $1,\ldots,n$.
  \item In \emph{random order} ($\mathrm{ro}$), a uniform permutation $\sigma$ of $[n]=\{1,\ldots,n\}$, independent of the values, determines the order. The gambler observes the label $\sigma(k)$ and value $X_{\sigma(k)}$ together. This is the prophet secretary model with visible identities~\cite{esfandiari2017prophet}.
  \item In \emph{order selection} ($\mathrm{os}$), the gambler chooses a permutation before observing any values.
  \item In the \emph{i.i.d.\ model} ($\mathrm{iid}$), all distributions coincide, so the order is immaterial.
\end{enumerate}
For each model $\bullet \in \{\mathrm{fix}, \mathrm{ro}, \mathrm{os}, \mathrm{iid}\}$ and integer $n \ge 1$, let $V^{\bullet}(X_1, \dots, X_n)$ denote the optimal online expected reward, and define the finite-$n$ worst-case competitive ratio and its asymptotic limit by
\begin{equation}
  \label{eq:R-def}
  R_n^{\bullet}
  := \inf_{(X_1,\dots,X_n):\,0<\OPT(X_1,\dots,X_n)<\infty}
     \frac{V^{\bullet}(X_1,\dots,X_n)}{\OPT(X_1,\dots,X_n)},
  \qquad
  R_\infty^{\bullet} := \lim_{n \to \infty} R_n^{\bullet}
\end{equation}
(where for $\bullet = \mathrm{iid}$ the infimum is restricted to i.i.d.\ tuples, and for $\bullet = \mathrm{ro}$ the limit equals $R_\infty^{\mathrm{ro}} := \inf_{m \ge 1} R_m^{\mathrm{ro}}$ by monotonicity below). Clearly $R_1^{\bullet} = 1$ in all four models. Moreover, for every $n \ge 2$,
\[
  \frac{1}{2} = R_n^{\mathrm{fix}} \le R_n^{\mathrm{ro}} \le R_n^{\mathrm{os}} \le R_n^{\mathrm{iid}}.
\]
For the first comparison, use the same rule in every permutation. Set $z=\OPT/2$ and take the first value strictly greater than $z$. Write $q=\Prob(\max_i X_i\le z)$. For the analysis alone, condition on any order $\sigma$ drawn independently of the values. The event $A_i$ of reaching item $i$ depends only on earlier values, so it is independent of $X_i$ and has probability at least $q$. The expected reward in this order is
\[
  z(1-q)+\sum_i\Prob(A_i)\E[(X_i-z)^+]
  \ \ge\ z(1-q)+q(\OPT-z)=\OPT/2,
\]
since $\max_i X_i\le z+\sum_i(X_i-z)^+$. This proves the guarantee in random order without revealing $\sigma$ to the gambler. The fixed-order example in \cref{sec:comparison} makes the bound tight in fixed order. For the next comparison, the order-selection gambler can sample a uniform permutation and run the random-order rule, ignoring future identities. Some deterministic permutation does at least as well as this average. Finally, restricting the infimum to i.i.d.\ inputs gives the last inequality because all orders are then equivalent.

\paragraph{Known limits and finite bounds.}
In fixed order the classical inequality is tight for every $n\ge2$~\cite{krengel1977semiamarts,krengel1978amarts,samuelcahn1984comparison}. In particular,
\[
  R_n^{\mathrm{fix}} - R_\infty^{\mathrm{fix}} = 0 \qquad (\forall n \ge 2).
\]
At the opposite end of the hierarchy, let $\alpha_\star \approx 0.3414889924$ be the unique positive solution to
\begin{equation}
  \label{eq:alpha-star-def}
  I(\alpha) := \int_0^1 \frac{dx}{\alpha + x - x\log x} = 1,
\end{equation}
and let $\Gamma^\star := \frac{1}{1 + \alpha_\star} \approx 0.7454403321$ be the classical optimal i.i.d.\ prophet constant~\cite{hill1982comparisons,kertz1986stop,correa2021posted}. Recent work on the order-selection prophet inequality~\cite[Theorem~1, p.~2; Theorem~5, p.~4]{li2026sharp} proved that order selection shares the same asymptotic limit $R_\infty^{\mathrm{os}} = R_\infty^{\mathrm{iid}} = \Gamma^\star$ and established a two-sided $\Theta(1/n)$ convergence rate for both models: for every $n \ge 1$,
\begin{equation}
  \label{eq:os-finite-rate}
  \frac{1}{800n}
  \le R_n^{\mathrm{os}} - \Gamma^\star
  \le R_n^{\mathrm{iid}} - \Gamma^\star
  \le \frac{\Gamma^\star}{n(1 - \Gamma^\star)}
  < \frac{3}{n},
\end{equation}
even though $R_n^{\mathrm{os}}$ and $R_n^{\mathrm{iid}}$ already differ at $n = 2$ ($R_2^{\mathrm{os}} = 4/5 < (2 + \sqrt{2})/4 = R_2^{\mathrm{iid}}$; \cite[Theorem~6, p.~4]{li2026sharp}).

Two questions remain. Does $n(R_n^{\mathrm{iid}}-\Gamma^\star)$ converge, and can one compute its limit from the finite recursion of Hill and Kertz~\cite{hill1982comparisons}? In random order, how quickly does $R_n^{\mathrm{ro}}$ approach its limit? With independent uniform arrival times, the fraction of labels remaining at a fixed interior time has standard deviation of order $n^{-1/2}$. The effect of these fluctuations on the optimal reward is less clear.

The exact random-order limit is unknown. A gambler who knows the distributions can compute $\mu=\E[\max_i X_i]$ and run the two-stage mean-only algorithm of Li~\cite[Theorem~5.3, p.~12]{li2026meanonly}. Its expected reward exceeds $0.7000149\,\mu$ on every instance. Taking infima gives $R_\infty^{\mathrm{ro}}\ge0.7000149$. For the other direction, Giambartolomei, Mallmann-Trenn, and Saona~\cite[Theorem~1.1, p.~4]{giambartolomei2023prophet} bound the optimal stopping value on a family of i.i.d.\ three-point variables with one additional distinct constant. Visible identities give no extra information on this family, whose limiting upper bound is strictly below $0.7235$.

\paragraph{Monotonicity.}
In the three models allowing heterogeneous distributions ($\mathrm{fix}$, $\mathrm{ro}$, $\mathrm{os}$), appending a deterministic zero variable $X_{n+1} \equiv 0$ to any $n$-item instance $(X_1, \dots, X_n)$ preserves $\OPT$ and also preserves the optimal online value. In particular, in the random-order model, the arrival slot $J \in [n+1]$ of $X_{n+1}$ in a uniformly random permutation is uniform and independent of both the relative order and the realized values of $(X_1, \dots, X_n)$. Any online policy $\pi$ on $(X_1, \dots, X_n, 0)$ can therefore be simulated on $(X_1, \dots, X_n)$ by privately sampling $J \sim \Unif([n+1])$, presenting a dummy zero with label $n+1$ at step $J$, and running $\pi$ (stopping on the dummy zero yields $0$, no better than rejecting all items). Thus randomly inserting a deterministic zero adds \emph{no effective information}, so $V^{\mathrm{ro}}(X_1, \dots, X_n, 0) = V^{\mathrm{ro}}(X_1, \dots, X_n)$ and $R_{n+1}^{\mathrm{ro}} \le R_n^{\mathrm{ro}}$ for all $n \ge 1$. Since $R_n^{\mathrm{ro}} \ge 1/2$, the sequence decreases monotonically to its infimum:
\begin{equation}
  \label{eq:monotone-limit}
  R_n^{\mathrm{ro}} \downarrow R_\infty^{\mathrm{ro}} := \inf_{m \ge 1} R_m^{\mathrm{ro}},
  \qquad\text{so}\qquad
  R_n^{\mathrm{ro}} - R_\infty^{\mathrm{ro}} \ge 0 \quad (\forall n \ge 1).
\end{equation}
Appending a zero generally destroys the i.i.d.\ constraint. For that model we use the finite recursion directly. Positivity of the i.i.d.\ gap also follows from \eqref{eq:os-finite-rate}. For random order, \eqref{eq:monotone-limit} gives the sign of the gap, while a positive lower bound of order $1/n$ requires a separate argument.

%------------------------------------------------------------------------------
\subsection{Main Results}
\label{sec:results}
%------------------------------------------------------------------------------

\subsubsection*{The leading constant for i.i.d.\ observations}

Recall $\alpha_\star > 0$ and $\Gamma^\star = (1 + \alpha_\star)^{-1}$ from \eqref{eq:alpha-star-def}. Define the integral constant
\begin{equation}
  \label{eq:C-iid-def}
  D_\star := \int_0^1 \frac{dx}{(\alpha_\star + x - x\log x)^2} \approx 1.1408013720,
  \qquad
  C_{\mathrm{iid}} := \frac{(\Gamma^\star)^2}{2 D_\star} \approx 0.2435486590.
\end{equation}
Our first main theorem determines the exact leading $1/n$ constant of $R_n^{\mathrm{iid}} - \Gamma^\star$ directly from the finite-$n$ Hill--Kertz recursion.

\begin{theorem}[Exact $1/n$ Leading Constant for I.I.D.]
  \label{thm:iid-exact}
  As $n \to \infty$, the worst-case $n$-item i.i.d.\ competitive ratio satisfies
  \begin{equation}
    \label{eq:iid-main}
    R_n^{\mathrm{iid}} - \Gamma^\star
    = \frac{C_{\mathrm{iid}}}{n} + O\Bigl(\frac{\log n}{n^2}\Bigr),
  \end{equation}
  and in particular
  \begin{equation}
    \label{eq:iid-limit}
    \lim_{n \to \infty} n(R_n^{\mathrm{iid}} - \Gamma^\star)
    = C_{\mathrm{iid}}
    = \frac{(\Gamma^\star)^2}{2 \int_0^1 (\alpha_\star + x - x\log x)^{-2}\,dx}
    \approx 0.2435486590.
  \end{equation}
  Furthermore (\cref{thm:iid-log} in \cref{app:iid-log}), the second-order expansion has a genuine logarithmic term:
  \begin{equation}
    \label{eq:iid-log-preview}
    R_n^{\mathrm{iid}} - \Gamma^\star
    = \frac{C_{\mathrm{iid}}}{n}
      - \frac{C_{\mathrm{iid}}}{6}\frac{\log n}{n^2}
      + O(n^{-2}),
  \end{equation}
  showing in particular that $R_n^{\mathrm{iid}} \ne \Gamma^\star + \frac{C_{\mathrm{iid}}}{n} + O(n^{-2})$.
\end{theorem}

By the model inclusion $R_n^{\mathrm{os}} \le R_n^{\mathrm{iid}}$ ($n \ge 1$), \cref{thm:iid-exact} alone sharpens the asymptotic upper constant for order selection by more than a factor of $12$ (from $\frac{\Gamma^\star}{1 - \Gamma^\star} \approx 2.9284$ in \eqref{eq:os-finite-rate} down to $C_{\mathrm{iid}} \approx 0.24355$). Combining this upper bound with the lower bound $R_n^{\mathrm{os}} - \Gamma^\star \ge \frac{1}{800n}$ of~\cite[Theorem~5, p.~4]{li2026sharp} yields the following sharpened bracket.

\begin{corollary}[Sharpened Asymptotic Upper Constant for Order Selection]
  \label[corollary]{cor:os-limsup}
  The finite-$n$ order-selection excess satisfies
  \begin{equation}
    \label{eq:os-limsup}
    \frac{1}{800}
    \le \liminf_{n \to \infty} n(R_n^{\mathrm{os}} - \Gamma^\star)
    \le \limsup_{n \to \infty} n(R_n^{\mathrm{os}} - \Gamma^\star)
    \le C_{\mathrm{iid}} \approx 0.24355.
  \end{equation}
\end{corollary}

\subsubsection*{The convergence rate in random order}

Formally, an $n$-item random-order instance $\mathcal{I} = (X_1, \dots, X_n)$ consists of $n$ independent nonnegative random variables with known distributions $\mu_1, \dots, \mu_n$ and finite positive $\OPT(\mathcal{I}) = \E[\max_{i \in [n]} X_i] \in (0, \infty)$, arriving in a uniformly random permutation $\sigma$ of $[n]$ independent of $(X_1, \dots, X_n)$. An online strategy $\pi$ produces a stopping time $\tau_\pi \in \{1, \dots, n, \infty\}$ adapted to the filtration generated by the observed labels, realized values, and any independent internal randomization of $\pi$, and its optimal expected reward is
\[
  V(\mathcal{I}) := V^{\mathrm{ro}}(\mathcal{I}) = \sup_\pi \E\biggl[\sum_{k=1}^{n} X_{\sigma(k)} \ind_{\{\tau_\pi = k\}}\biggr].
\]

The next two theorems determine the order of the random-order gap. The third separates bounded instances from the limiting worst case and is the last ingredient of the lower bound.

\begin{theorem}[Random-Order Upper Bound]
  \label{thm:upper}
  There exists an absolute constant $C_{\mathrm{ub}} > 0$ such that for all integers $m > n \ge 2$,
  \begin{equation}
    \label{eq:upper-mn}
    R_n^{\mathrm{ro}} \le R_m^{\mathrm{ro}} + \frac{C_{\mathrm{ub}}}{n}.
  \end{equation}
  Consequently, letting $m \to \infty$ and combining with \eqref{eq:monotone-limit},
  \begin{equation}
    \label{eq:upper-main}
    0 \le R_n^{\mathrm{ro}} - R_\infty^{\mathrm{ro}} \le \frac{C_{\mathrm{ub}}}{n} \qquad \text{for all } n \ge 2.
  \end{equation}
\end{theorem}

\begin{theorem}[Random-Order Lower Bound]
  \label{thm:lower}
  The finite-horizon random-order excess competitive ratio satisfies
  \begin{equation}
    \label{eq:lower-main}
    \liminf_{n \to \infty} n(R_n^{\mathrm{ro}} - R_\infty^{\mathrm{ro}}) > 0.
  \end{equation}
  Together with \cref{thm:upper}, this gives $R_n^{\mathrm{ro}} - R_\infty^{\mathrm{ro}}=\Theta(1/n)$.
\end{theorem}

\begin{theorem}[Bounded-Support Impossibility in Random Order]
  \label{thm:bounded-impossibility}
  For every $d_0\in(0,1]$ there is a constant $g_{\rm b}(d_0)>0$ such that every finite ordinary random-order instance $\mathcal I$ with $0\le X_i\le1$ and $\OPT(\mathcal I)\ge d_0$ satisfies
  \begin{equation}
    \label{eq:bounded-hyp}
    V(\mathcal I)-R_\infty^{\mathrm{ro}}\OPT(\mathcal I)\ge g_{\rm b}(d_0).
  \end{equation}
  Equivalently, along every sequence of ordinary instances whose competitive ratios approach $R_\infty^{\mathrm{ro}}$, the essential supremum of $\max_i X_i$ divided by $\OPT$ tends to infinity.
\end{theorem}

\begin{remark}[Scope of the results]
  \label[remark]{rem:scope}
  The random-order proofs use only $1/2\le R_\infty^{\mathrm{ro}}\le R_n^{\mathrm{ro}}\le3/4$ for $n\ge2$.
  For the last inequality, use $X_1=1$ and $X_2=M\cdot\Bern(1/M)$ and send $M$ to infinity. See \cref{rem:R2-exact} for equality at $n=2$.
  We use structural bounds for finite minimizers in \cref{sec:prelim} without identifying an extremal law or evaluating the limiting ratio. The existence of a limit for the scaled gap is a separate question in each of random order and order selection.
\end{remark}

%------------------------------------------------------------------------------
\subsection{Proof overview and two examples}
\label{sec:overview}
%------------------------------------------------------------------------------

\paragraph{Cancellation in the i.i.d.\ recursion.}
For $n \ge 2$ i.i.d.\ items $X_1, \dots, X_n$, let $v_j$ denote the optimal online reward with $j$ remaining observations ($v_0 := 0$) and let $d_j := v_j - v_{j-1}$ be the Bellman increments. Applying Jensen's inequality to the concave function $u \mapsto 1 - u^n$ and matching the resulting upper bound with asymptotically extremal $(n + 1)$-point distributions yields the exact Hill--Kertz characterization~\cite{hill1982comparisons}: $R_n^{\mathrm{iid}} = (1 + \alpha_n)^{-1}$, where $\alpha_n \in (0, 1 - 1/n)$ is uniquely determined by the $n$-step recursion
\[
  x_0 = 0, \qquad
  x_{j+1} = x_j + h F_{\alpha_n, h}(x_j) \quad (0 \le j < n), \qquad
  x_n = 1,
\]
with $h := 1/n$ and $F_{\alpha,h}(x) := \frac{\alpha + x + (x^{1-h} - x)/h}{1 - h} \to f_\alpha(x) := \alpha + x - x\log x$. Here $0\le x\le 1$, $0\log 0:=0$, and the limit is as $h\downarrow0$ with $\alpha>0$ fixed. On each fixed interval $[\delta,1]$ with $0<\delta<1$, the uncorrected Euler time defect per step is $O_\delta(h^2)$ uniformly for $\alpha$ in a compact subinterval of $(0,\infty)$. This estimate deteriorates near zero. The first-order correction suggested by the interior steps is
\[
  \frac{h}{2}\int_0^1\frac{F'_{\alpha,h}(x)}{F_{\alpha,h}(x)}\,dx
  =\frac{h}{2}\log\frac{1+\alpha}{\alpha}.
\]
The integral converges since $F_{\alpha,h}(0)>0$ and $x^{-h}$ is integrable for $0<h<1$. Adding the correction gives the modified time integral
\[
  \mathcal{T}_h(\alpha) := \int_0^1 \frac{dx}{F_{\alpha,h}(x)} + \frac{h}{2}\log\frac{1+\alpha}{\alpha}.
\]
The correction cancels the leading interior defect. We obtain $\mathcal{T}_h(\alpha_n) = 1 + O(h^2 \log(1/h))$ once the weak power singularity of $F_{\alpha,h}'(x) = (x^{-h} - 1)/h$ at $x = 0$ (for fixed $x>0$, $F'_{\alpha,h}(x)\to f'_\alpha(x)=-\log x$) is controlled explicitly by the trapezoid cancellation in \cref{prop:T-defect} on the first $j_0 = O(1)$ steps (with $x_{j_0} = \Theta(h)$). A short Fatou argument gives an $n$-independent constant $a_0 > 0$ such that $\alpha_n \in [a_0, 1]$ for all $n \ge 2$. Expanding $1/F_{\alpha,h}(x)$ uniformly for $x\in[0,1]$ and $\alpha\in[a_0,1]$ around $1/f_\alpha(x)$ produces both a $-h I(\alpha)$ term (from the $(1 - h)^{-1}$ factor) and $-\frac{h}{2}\int_0^1 \frac{x\ell(x)^2}{f_\alpha(x)^2}\,dx$ (where $\ell(x) := -\log x$), i.e.,
\[
  \int_0^1 \frac{dx}{F_{\alpha, h}(x)}
  = (1 - h) I(\alpha) - \frac{h}{2}\int_0^1 \frac{x\ell(x)^2}{f_\alpha(x)^2}\,dx + O(h^2).
\]
Integration by parts evaluates $\int_0^1 \frac{x\ell(x)^2}{f_\alpha(x)^2}\,dx = \log\frac{1+\alpha}{\alpha} - I(\alpha)$, so adding $\frac{h}{2}\log\frac{1+\alpha}{\alpha}$ cancels the logarithmic term \emph{identically} and combines $-h I(\alpha) + \frac{h}{2} I(\alpha)$ into
\[
  \mathcal{T}_h(\alpha) = \Bigl(1 - \frac{h}{2}\Bigr) I(\alpha) + O(h^2) \qquad (\alpha \in [a_0, 1]).
\]
Equating the two estimates at $\alpha = \alpha_n$ gives $I(\alpha_n) = 1 + \frac{h}{2} + O(h^2\log(1/h))$, which inverts via $I'(\alpha_\star) = -D_\star$ to $\alpha_n = \alpha_\star - \frac{1}{2 D_\star n} + O(\frac{\log n}{n^2})$ and $R_n^{\mathrm{iid}} = \Gamma^\star + \frac{(\Gamma^\star)^2}{2 D_\star n} + O(\frac{\log n}{n^2})$. Pushing the Taylor expansion of the step defect one order further (\cref{app:iid-log}) reveals that the singular curvature $F''(x) = -x^{-1-h}$ accumulates across $j \ge j_0$ (with $x_{j_0} = \Theta(h)$) into $-\frac{h^2}{12}\int_{x_{j_0}}^1 x^{-1-h}\,dx = -\frac{h^2}{12}\log n + O(h^2)$, producing the genuine $-\frac{C_{\mathrm{iid}}}{6}\frac{\log n}{n^2}$ term.

\paragraph{What a threshold crossing can change.}
Give each label an independent remaining time $\bar U_i\sim\Unif[0,1]$ and reveal the labels in decreasing order of these times. At remaining time $t$ the number still to come has law $\Bin(n,t)$. The following examples show how a correction of order $1/n$ can arise and why its sign depends on the family. We use lowercase $r_N(c)$ and $r_n^{\mathrm{1J}}$ for the family ratios. The calculations appear in \cref{app:toy}.

\begin{example}[Positive correction: one deterministic item $1$ plus $N$ i.i.d.\ rare jackpots]
  \label[example]{ex:one-det-N-rare}
  Let $X_0 \equiv 1$ be a single deterministic item, and let $Y_1, \dots, Y_N$ be $N$ i.i.d.\ low-probability huge jackpots, each taking value $M$ with probability $c/(NM)$ and $0$ otherwise, where $c > 0$ is fixed and $M \ge c/N$. The total number of items is $n = N + 1$. Take $M \to \infty$ first for each fixed $N \ge 1$, then let $N \to \infty$ (i.e., $n = N + 1 \to \infty$). In the $M \to \infty$ limit, the offline expectation is $D_N(c) = 1 + c$. In a uniform random permutation of the $n = N + 1$ items, the number $k$ of rare jackpots arriving \emph{after} $X_0$ is uniform on $\{0, 1, \dots, N\}$. Upon $X_0$'s arrival, the continuation value from the remaining $k$ jackpots is $ck/N$, so the gambler compares $1$ against $ck/N$, yielding exact online value and competitive ratio
  \begin{equation}
    \label{eq:toy-dual}
    V_N(c) = c + \frac{1}{N+1} \sum_{k=0}^{N} \Bigl(1 - \frac{ck}{N}\Bigr)^+,
    \qquad
    r_N(c) := \frac{V_N(c)}{1 + c}.
  \end{equation}
  When $c > 1$, the continuation threshold $ck/N$ crosses $1$ at $k^* = \lfloor N/c \rfloor$. Letting $\theta := N/c - k^* \in [0, 1)$, an exact algebraic identity (\cref{prop:toy-dual-exact} in \cref{app:toy}) cancels the linear fractional-part terms identically, leaving a positive $1/n$ correction:
  \begin{align}
    \label{eq:toy-dual-asymp}
    V_N(c) &= c + \frac{1}{2c} + \frac{c - 1}{2c(N+1)} + \frac{c\,\theta(1 - \theta)}{2N(N+1)},\\
    r_N(c) &= \frac{c + \frac{1}{2c}}{1 + c} + \frac{c - 1}{2c(1 + c)}\cdot\frac{1}{n}
             + \frac{c\,\theta(1 - \theta)}{2(1 + c)(n - 1)n}
            = \frac{c + \frac{1}{2c}}{1 + c} + \frac{c - 1}{2c(1 + c)}\cdot\frac{1}{N} + O(N^{-2}),
    \label{eq:toy-dual-ratio}
  \end{align}
  with $n = N + 1$. Minimizing $r_\infty(c) = \frac{2c^2 + 1}{2c(1 + c)}$ over $c > 1$ yields $c^* = \frac{1 + \sqrt{3}}{2} \approx 1.36603$, where $r_\infty(c^*) = \sqrt{3} - 1 \approx 0.7320508$ (matching~\cite[Theorem~1.3]{correa2021prophet}) and the family-specific $1/N$ (and $1/n$) coefficient is
  \[
    \frac{c^* - 1}{2c^*(1 + c^*)} = \frac{9 - 5\sqrt{3}}{6} \approx 0.056624327.
  \]
  When $0 < c \le 1$, the threshold $ck/N$ never crosses $1$, and \eqref{eq:toy-dual} collapses to $r_N(c) = \frac{1 + c/2}{1 + c}$ with \emph{identically zero} finite-$N$ correction.
\end{example}

Reversing the roles of ordinary items and rare jackpots---pairing $n$ i.i.d.\ ordinary items with a single huge item---gives a cautionary contrast. A deterministic overwhelming item $X_0 \equiv M > 1$ paired with $n$ i.i.d.\ items in $[0, 1]$ is trivial ($V/\OPT = 1$ identically). Replacing $X_0$ by a low-probability huge jackpot restores a nontrivial tradeoff that \emph{can} converge from below, as illustrated by $c = \lambda = 1$ (whereas other parameters, such as $c = 1, \lambda = 4$, converge from above):

\begin{example}[Sign-dependent contrast: $n$ i.i.d.\ ordinary items plus one rare jackpot, negative at $c = \lambda = 1$]
  \label[example]{ex:n-iid-one-jackpot}
  Let $X_1, \dots, X_n \stackrel{\mathrm{i.i.d.}}{\sim} \Bern(\lambda/n)$ (fixed $\lambda > 0$, $n \ge \lambda$) and let $X_0$ take value $M$ with probability $c/M$ and $0$ otherwise (fixed $c \ge 1$, $M \ge c$; total $n + 1$ items), taking $M \to \infty$ first for fixed $n$ and then $n \to \infty$. Identity visibility reveals when $X_0$ arrives: rejecting all ordinary items prior to $X_0$, accepting $X_0$ immediately if it realizes $M$, and otherwise accepting the first subsequent $X_i = 1$ is optimal, giving (\cref{prop:toy-1J-exact} in \cref{app:toy})
  \begin{equation}
    \label{eq:toy-1J}
    V_n^{\mathrm{1J}}(\lambda, c)
    = c + 1 - \frac{1 - (1 - \lambda/n)^{n+1}}{(n+1)(\lambda/n)},
    \qquad
    D_n^{\mathrm{1J}}(\lambda, c) = c + 1 - \Bigl(1 - \frac{\lambda}{n}\Bigr)^n.
  \end{equation}
  For $c = \lambda = 1$, the ratio $r_n^{\mathrm{1J}} := V_n^{\mathrm{1J}}(1, 1) / D_n^{\mathrm{1J}}(1, 1)$ converges from \emph{below}:
  \begin{equation}
    \label{eq:toy-1J-asymp}
    r_n^{\mathrm{1J}}
    = \frac{1 + e^{-1}}{2 - e^{-1}}
      + \frac{2 - \frac{13}{2} e^{-1} + 2 e^{-2}}{(2 - e^{-1})^2}\cdot\frac{1}{n}
      + O(n^{-2})
    \approx 0.83810 - \frac{0.04525}{n} + O(n^{-2}).
  \end{equation}
  (By contrast, the general formula in \cref{prop:toy-1J-exact} gives a positive $+0.03065/n$ leading term at $c = 1, \lambda = 4$.)
\end{example}

\noindent\textbf{Warning on family coefficients vs.\ global bounds.}
In \cref{ex:one-det-N-rare} the positive correction appears when $c>1$, precisely when the threshold crosses the ordinary value. The coefficient $(9-5\sqrt3)/6$ belongs only to that family. Both limiting ratios, about $0.73205$ and $0.83810$, exceed the upper bound $0.7235$ on $R_\infty^{\mathrm{ro}}$~\cite[Theorem~1.1, p.~4]{giambartolomei2023prophet}. A global lower bound must address the minimizing instances themselves.

\paragraph{The common starting point for random order.}
In \cref{sec:prelim} we keep track of expectation that can escape to infinity. A label $(X_i,c_i)$ pays $c_i\ge0$ whenever the gambler reaches it, before the decision on the ordinary value $X_i$. For $n\ge2$, \cref{lem:truncation,lem:finite-support} give a normalized minimizer with finitely supported $0\le X_i\le3/4$, rare mass $c=C_*=\sum_i c_i\in[1/4,3/4]$, and ordinary prophet value $D_0=1-c$. A choice of tie rules monotone under removal of labels lets us apply Sion's minimax theorem~\cite{sion1958general}. We obtain
\begin{equation}
  \label{eq:overview-tail}
  \begin{aligned}
    H(x) := \sum_{i} \Prob(X_i > x) &\le K + \log\frac{1}{x} \quad (0 < x \le 1),\\
    M_{\mathrm{tot}} := C_* + \sum_i \E[X_i] &\le K,
    \qquad
    \sum_i \E[\sqrt{X_i}] \le K',
  \end{aligned}
\end{equation}
for universal constants $K, K' > 0$.
\paragraph{Compressing a large instance.}
For $m>n$, retain the labels with $\E\sqrt{X_i}>2K'/n$. There are at most $n/2$ such heavy labels. Replace the light labels by $L\ge n/2$ identical independent copies whose tail is the sum of the light tails divided by $L$, capped at one. Divide the light rare mass equally among the copies. The last bound in \eqref{eq:overview-tail} limits the offline loss to $2(K')^2/n$.

In \cref{sec:upper} we compare both instances to a process in which the light labels generate Poisson arrivals. The original gambler can attain its value. For the compressed instance the Bellman step has length $1/L$. The accumulated error depends on the positive curvature of the continuation values along a nested sequence of remaining heavy sets. A common thinning and an identity for uniform order statistics bound this curvature by $2(K+m\eta)$ after smoothing at scale $\eta$. We pass to the limit only in the resulting inequality for values, obtaining \cref{thm:upper}.

\paragraph{Using one count to improve a decision.}
Split off the rare payments and average them over $n$ extra labels. This weakly decreases the online value. A policy that ignores the extra labels earns their payments in expectation at a constant rate $c$ until it stops. Write $\Phi_n(a)$ for the optimal value at rate $a$ and $W_n^{\mathrm d}$ for the value with the extra labels. With $\rho=R_\infty^{\mathrm{ro}}$, \cref{sec:decoupling} gives
\[
   R_n^{\mathrm{ro}}\ge W_n^{\mathrm d}\ge\Phi_n(c)\ge\rho,
   \qquad \Phi_n(a)\ge\rho(D_0+a)\quad(a\ge0).
\]
At an ordinary arrival chosen using the ordinary history alone, the remaining count of extra labels has law $\Bin(n,t)$ conditional on that history. For an active gambler and a time bounded away from both endpoints, observing the count improves the decision by at least a constant times $n^{-1/2}$ whenever the value lies within $n^{-1/2}$ of the threshold (\cref{lem:Jn}). The threshold may jump as other items arrive. We show that an interior value has probability at least a constant times $n^{-1/2}$ of reaching this window while the gambler is still active. Multiplying the two bounds gives \cref{prop:crossing}.

\begin{figure}[H]
  \centering
  \begin{tikzpicture}[
    boxA/.style={draw, rounded corners=3pt, align=center, font=\scriptsize, inner sep=5pt, text width=7.2cm, minimum height=1.72cm, fill=orange!6},
    boxB/.style={draw, rounded corners=3pt, align=center, font=\scriptsize, inner sep=5pt, text width=7.2cm, minimum height=1.72cm, fill=blue!5},
    hdrA/.style={draw, thick, rounded corners=3pt, align=center, font=\footnotesize\bfseries, inner sep=5pt, text width=7.2cm, fill=orange!15},
    hdrB/.style={draw, thick, rounded corners=3pt, align=center, font=\footnotesize\bfseries, inner sep=5pt, text width=7.2cm, fill=blue!13},
    resbox/.style={draw, thick, rounded corners=3pt, align=center, font=\scriptsize\bfseries, inner sep=5pt, text width=7.2cm, minimum height=1.40cm, fill=green!9},
    arr/.style={-{Stealth[length=1.8mm]}, thick, shorten <=1mm, shorten >=1mm}
  ]
    % Left column: Main Line A (I.I.D.) at x = 0
    \node[hdrA] (a0) at (0, 0) {
      I.i.d.\ observations (\S\ref{sec:iid} and Appendix~\ref{app:iid-log})
    };
    \node[boxA, below=6mm of a0] (a1) {
      \textbf{\S\ref{sec:iid-recursion}--\ref{sec:iid-uniform}. The Hill--Kertz recursion}\\[2pt]
      $x_{j+1} = x_j + h F_{\alpha_n, h}(x_j)$,\; $x_0 = 0$,\; $x_n = 1$ ($h = 1/n$)\\
      $R_n^{\mathrm{iid}}=(1+\alpha_n)^{-1}$,\quad $a_0\le\alpha_n<1-h$
    };
    \node[boxA, below=6mm of a1] (a2) {
      \textbf{\S\ref{sec:iid-cancellation}. Cancellation in the time integral}\\[2pt]
      $\mathcal{T}_h(\alpha) = \int_0^1 \frac{dx}{F_{\alpha,h}(x)} + \frac{h}{2}\log\frac{1+\alpha}{\alpha} = (1 - \frac{h}{2})I(\alpha) + O(h^2)$\\
      The two boundary terms cancel by parts.
    };
    \node[boxA, minimum height=2.12cm, below=6mm of a2] (a3) {
      \textbf{\S\ref{sec:iid-endpoint}. The singular endpoint}\\[2pt]
      The first $j_0=O(1)$ steps cost $O(h^2)$ in total.\\
      Sum the third-order errors for $j\ge j_0$.\\
      $\mathcal{T}_h(\alpha_n)=1+O(h^2\log(1/h))$
    };
    \node[boxA, below=6mm of a3] (a4) {
      \textbf{Appendix~\ref{app:iid-log}. The logarithmic correction}\\[2pt]
      Isolate the singular part of $\sum F^{\prime\prime}$.\\
      $\implies \mathcal{T}_h(\alpha_n) = 1 - \frac{1}{12}h^2\log n + O(h^2)$
    };
    \node[resbox, below=6mm of a4] (ares) {
      Thm.~\ref{thm:iid-exact}, Cor.~\ref{cor:os-limsup}, Thm.~\ref{thm:iid-log}:\\[2pt]
      $R_n^{\mathrm{iid}} - \Gamma^\star = \frac{C_{\mathrm{iid}}}{n} - \frac{C_{\mathrm{iid}}}{6}\frac{\log n}{n^2} + O(n^{-2})$
    };

    % Right column: Main Line B (Random Order) at x = 8.05cm
    \node[hdrB] (b0) at (8.05, 0) {
      Random order with visible labels (\S\ref{sec:prelim}--\ref{sec:bounded})
    };
    \node[boxB, below=6mm of b0] (b1) {
      \textbf{\S\ref{sec:prelim}. Choose a normalized, truncated minimizer}\\[2pt]
      $0 \le X_i \le R_n^{\mathrm{ro}} \le \frac{3}{4}$,\; $C_* \in [\frac{1}{4}, \frac{3}{4}]$,\; Sion minimax\\
      $M_{\mathrm{tot}}\le K$,\quad $H(x)\le K+\log(1/x)$,\quad $\sum_i\E[\sqrt{X_i}]\le K'$
    };
    \node[boxB, below=6mm of b1] (b2) {
      \textbf{\S\ref{sec:upper}. Upper bound by compression}\\[2pt]
      $D_{\mathrm{comp}}\ge 1-O(1/n)$,\quad $v_B(1)\le V_{\mathrm{orig}}$\\
      Curvature $\le 2(K+m\eta)$ after smoothing.\\
      Pass to the limit in the value bound.
    };
    \node[boxB, minimum height=2.12cm, below=6mm of b2] (b3) {
      \textbf{\S\ref{sec:decoupling}--\ref{sec:crossing}. One count observation}\\[2pt]
      For $t\in[s_0,1-\epsilon]$ and large $n$,\\
      $|x-v_S(t;c)|\le 1/\sqrt n\ \Rightarrow\ J_n\ge b'/\sqrt n$.\\
      $n(W_n^{\mathrm d}-\Phi_n(c))\ge b_*M_n(\tau,\kappa)$\\
      for $\epsilon\le\tau\le1-\epsilon$.
    };
    \node[boxB, below=6mm of b3] (b4) {
      \textbf{\S\ref{sec:regret} and \S\ref{sec:bounded}. The lower bound}\\[2pt]
      $G(0)\ge g_*>0$ by Theorem~\ref{thm:bounded-impossibility}.\\
      Run $\pi_c$ at $0,c,c+h$ and bound both regrets.\\
      $G(c+h)\ge0$ by \eqref{eq:Phi-ge-rho}.
    };
    \node[resbox, below=6mm of b4] (bres) {
      Thms.~\ref{thm:upper}--\ref{thm:lower}:\\[2pt]
      $0\le R_n^{\mathrm{ro}}-R_\infty^{\mathrm{ro}}\le C_{\mathrm{ub}}/n$\\
      $\liminf_n n(R_n^{\mathrm{ro}}-R_\infty^{\mathrm{ro}})>0$
    };

    \draw[arr] (a0.south) -- (a1.north);
    \draw[arr] (a1.south) -- (a2.north);
    \draw[arr] (a2.south) -- (a3.north);
    \draw[arr] (a3.south) -- (a4.north);
    \draw[arr] (a4.south) -- (ares.north);

    \draw[arr] (b0.south) -- (b1.north);
    \draw[arr] (b1.south) -- (b2.north);
    \draw[arr,shorten <=0.3mm,shorten >=0.3mm] (b1.west) -- ++(-2.55mm,0) |- (b3.west);
    \draw[arr,shorten <=0.3mm,shorten >=0.3mm] (b2.east) -- ++(3.6mm,0) |- (bres.east);
    \draw[arr] (b3.south) -- (b4.north);
    \draw[arr] (b4.south) -- (bres.north);
  \end{tikzpicture}
  \caption{The i.i.d.\ expansion and the random-order bounds. In the right column, compression proves the upper bound. The count observation and the independent bounded-support bound give the lower bound.}
  \label{fig:architecture}
\end{figure}
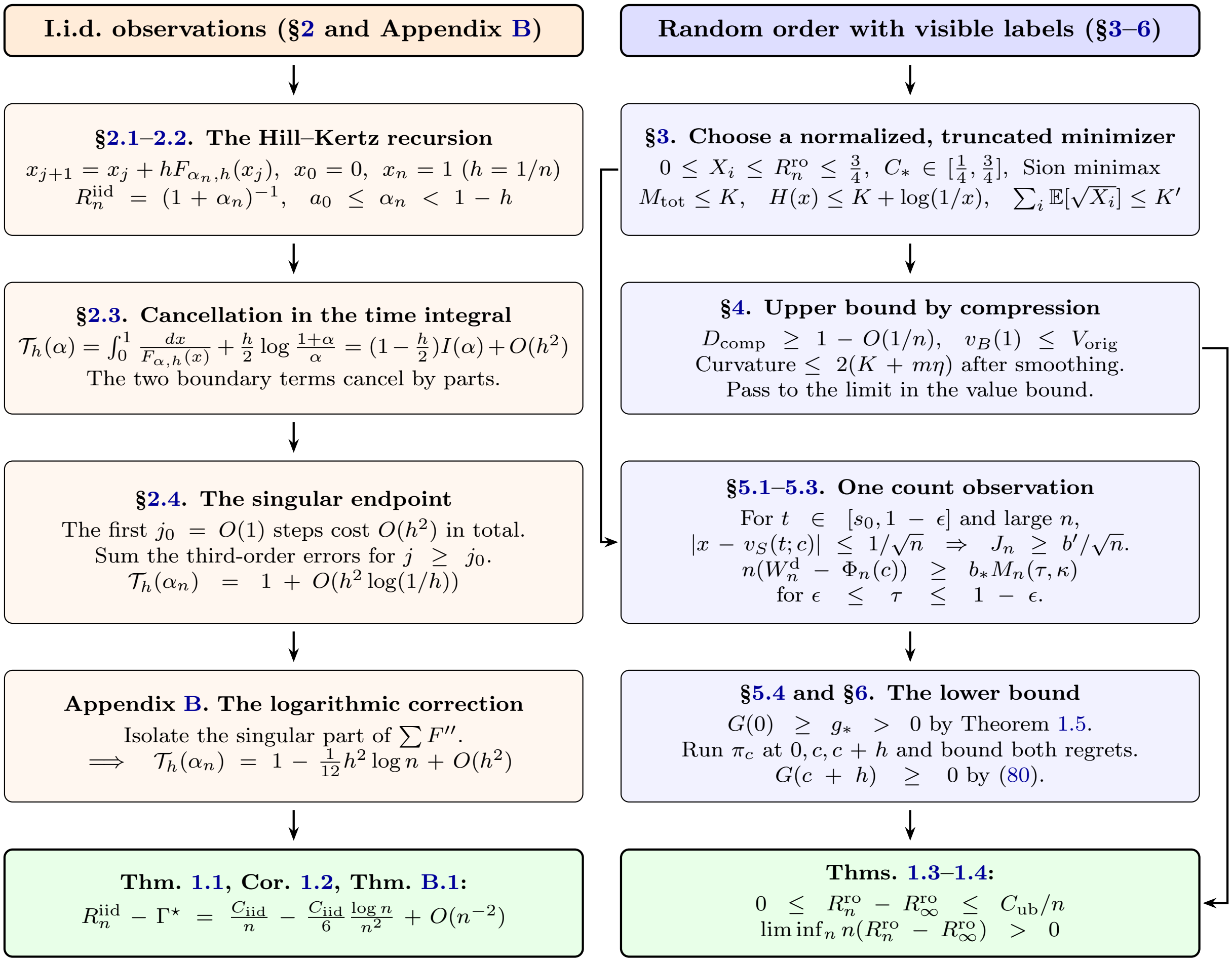

\paragraph{Why improvement is necessary.}
At rate zero, \cref{thm:bounded-impossibility} gives a uniform positive gap above $\rho D_0$. We prove this in \cref{sec:bounded} independently of \cref{thm:lower} by lowering high values on one label and paying for waiting. To transfer the gap to rate $c$, run the same rate-$c$ rule at $0,c,c+h$. Its expected reward is affine in the rate. The three-rate identity \eqref{eq:three-rate} then relates the gap at zero to the gap at $c$ and two regrets. The threshold-crossing bound controls the first regret, and a slope bound controls the second. Choosing all parameters independently of $n$ proves \cref{thm:lower} in \cref{sec:regret}. The two arguments are summarized in \cref{fig:architecture}.

%------------------------------------------------------------------------------
\subsection{Four-Model Comparison and Related Work}
\label{sec:comparison}
%------------------------------------------------------------------------------
\Cref{tab:four-models} compares the finite ratios and their limits. The last column gives the sources of the bounds for each model.

\begin{table}[H]
  \centering
  \footnotesize
  \setlength{\tabcolsep}{3.5pt}
  \renewcommand{\arraystretch}{1.26}
  \caption{Finite ratios and convergence rates. Write $\Delta_n^\bullet=R_n^\bullet-R_\infty^\bullet$. The i.i.d.\ and order-selection limits equal $\Gamma^\star$. In random order identities are visible.}
  \label{tab:four-models}
  \vspace{4pt}
  \begin{tabularx}{\textwidth}{@{}L{2.6cm} L{1.5cm} L{3.1cm} L{3.3cm} Y@{}}
    \toprule
    \textbf{Model} & $\boldsymbol{R_2}$ & \textbf{Limit} & \textbf{Gap for $\boldsymbol{n\ge2}$} & \textbf{Sources} \\
    \midrule
    Fixed order & $1/2$ & $1/2$ & $0$ &
    \cite{krengel1977semiamarts,krengel1978amarts,samuelcahn1984comparison} \\
    \addlinespace[5pt]
    Random order & $3/4$ & $[0.7000149,0.7235)$ & $\Theta(1/n)$ &
    \cite{li2026meanonly,giambartolomei2023prophet}, \cref{rem:R2-exact}, \cref{thm:upper,thm:lower} \\
    \addlinespace[5pt]
    Order selection & $4/5$ & $\Gamma^\star$ & $\frac{1}{800n}\le\Delta_n^{\mathrm{os}}\le\Delta_n^{\mathrm{iid}}$ &
    \cite[Theorems~1, 5, 6]{li2026sharp}, \cref{cor:os-limsup} \\
    \addlinespace[5pt]
    I.i.d. & $\frac{2+\sqrt 2}{4}$ & $\Gamma^\star$ & $C_{\mathrm{iid}}/n+o(1/n)$ &
    \cite{hill1982comparisons,kertz1986stop,correa2021posted,li2026sharp}, \cref{thm:iid-exact,thm:iid-log} \\
    \bottomrule
  \end{tabularx}
\end{table}

We give the historical bounds and the provenance of the rates below.
\begin{enumerate}[leftmargin=2em,itemsep=2pt]
  \item \emph{Fixed order.} Krengel and Sucheston~\cite{krengel1977semiamarts,krengel1978amarts} and Samuel-Cahn~\cite[Section~1, p.~1213; Theorem~1, p.~1214]{samuelcahn1984comparison} showed that $R_n^{\mathrm{fix}} = 1/2$ holds for every $n \ge 2$ (take $X_{n-1} \equiv \mu$, $X_n = 1$ with probability $\mu$ and $0$ otherwise, and $X_1, \dots, X_{n-2} \equiv 0$, letting $\mu \downarrow 0$). Thus $R_n^{\mathrm{fix}} - R_\infty^{\mathrm{fix}} \equiv 0$ for $n \ge 2$.
  \item \emph{I.i.d.\ observations.} Hill and Kertz~\cite[Theorem~A, p.~336; Definitions~3.1, 3.3, 3.10 \& Proposition~3.4, pp.~338--340; Proposition~4.4, p.~342]{hill1982comparisons} characterized $R_n^{\mathrm{iid}} = (1 + \alpha_n)^{-1}$ via the implicit recursion analyzed in \cref{sec:iid}, and proved the bounds $(3e)^{-1} \le \alpha_n \le (e - 1)^{-1}$ (Proposition~3.6, p.~339). Kertz~\cite{kertz1986stop} determined $\lim_{n \to \infty} R_n^{\mathrm{iid}} = \Gamma^\star$ via conjugate duality, Correa, Foncea, Hoeksma, Oosterwijk, and Vredeveld~\cite{correa2021posted} obtained optimal posted-price threshold strategies matching $\Gamma^\star$, and Li~\cite[Theorem~5]{li2026sharp} proved the two-sided $\Theta(1/n)$ order \eqref{eq:os-finite-rate}. Here \cref{sec:iid} and \cref{app:iid-log} derive the exact leading constant $C_{\mathrm{iid}}$ and the second-order logarithmic term $-\frac{C_{\mathrm{iid}}}{6}\frac{\log n}{n^2}$ directly from the Hill--Kertz recursion.
  \item \emph{Order selection.} In order selection, lower bounds progressed from $1 - 1/e$~\cite{chawla2010multi,yan2011mechanism} to $0.7251$~\cite{peng2022order}, $0.7258$~\cite[full version, Theorem~1]{bubna2023prophet}, and $0.74500001$~\cite[Theorem~6.1, p.~30]{peng2026order}, before Li~\cite[Theorems~1 and~5]{li2026sharp} established $R_\infty^{\mathrm{os}} = \Gamma^\star$ and the $\Theta(1/n)$ rate \eqref{eq:os-finite-rate}.
  \item \emph{Random order.} The first guarantees were $1 - 1/e$~\cite[Theorem~1]{esfandiari2017prophet} and the same bound with a single threshold~\cite{ehsani2018prophet}. Later work improved on $1-1/e$~\cite{azar2018prophet}, reaching $0.669$ via blind strategies~\cite[Theorem~1.1, Corollary~4.4]{correa2021prophet} and then $0.688$~\cite[full version, Theorem~1]{chen2025prophet}. The two-stage algorithm of Li~\cite[v2, Theorem~5.3, p.~12]{li2026meanonly} guarantees $\E[\mathrm{ALG}] > 0.7000149\,\E[\max_i X_i]$ for every finite instance given only $\mu=\E[\max_i X_i]$. Known distributions suffice to compute $\mu$, so taking infima gives $R_\infty^{\mathrm{ro}}\ge0.7000149$. Upper bounds for the optimal stopping rule decreased from $\sqrt{3} - 1 \approx 0.73205$~\cite[Theorem~1.3]{correa2021prophet} to $0.7254$~\cite[full version, Theorem~3]{bubna2023prophet} and strictly below $0.7235$~\cite[v6, Theorem~1.1, p.~4]{giambartolomei2023prophet}, bracketing $R_\infty^{\mathrm{ro}} \in [0.7000149,\, 0.7235)$.
  \item \emph{Organization.} \Cref{sec:iid} proves the i.i.d.\ leading term and the order-selection corollary. \Cref{sec:prelim} develops the structural bounds used in \cref{sec:upper,sec:lower}. The proof of \cref{thm:lower} in \cref{sec:regret} invokes the independent separation theorem proved in \cref{sec:bounded}. We conclude in \cref{sec:conclusion}. The appendices contain the examples and the logarithmic refinement.
\end{enumerate}

%==============================================================================
\section{Exact \texorpdfstring{$1/n$}{1/n} Leading Constant for the I.I.D.\ Prophet Inequality}
\label{sec:iid}
%==============================================================================

In this section we prove the leading-order statements of \cref{thm:iid-exact} and \cref{cor:os-limsup} (with the second-order logarithmic refinement proved in \cref{app:iid-log}). Throughout this section, we work exclusively with $n$ i.i.d.\ nonnegative random variables $X_1, \dots, X_n \sim F$ with $0 < \E[X_1] < \infty$; in particular, we never use zero-padding, as appending a deterministic zero violates identical distribution.

%------------------------------------------------------------------------------
\subsection{Exact Finite-\texorpdfstring{$n$}{n} Recursion from Bellman Increments}
\label{sec:iid-recursion}
%------------------------------------------------------------------------------

We first give a short, self-contained derivation of the Hill--Kertz finite-$n$ characterization~\cite[Theorem~A \& Proposition~3.4]{hill1982comparisons} in the notation needed for our asymptotic analysis.

\begin{proposition}[Exact finite-$n$ i.i.d.\ recursion]
  \label[proposition]{prop:iid-recursion}
  For every integer $n \ge 2$ and every $\alpha \ge 0$, define the sequence $x_0(\alpha), x_1(\alpha), \dots, x_n(\alpha)$ by
  \begin{equation}
    \label{eq:hk-recursion}
    x_0(\alpha) := 0, \qquad
    x_{j+1}(\alpha) := \frac{n}{n - 1}\, x_j(\alpha)^{1 - 1/n} + \frac{\alpha}{n - 1} \qquad (0 \le j < n).
  \end{equation}
  Then there exists a unique $\alpha_n \in (0,\, 1 - 1/n)$ satisfying the terminal boundary condition $x_n(\alpha_n) = 1$, and the worst-case $n$-item i.i.d.\ competitive ratio is given exactly by
  \begin{equation}
    \label{eq:Rn-iid-exact}
    R_n^{\mathrm{iid}} = \frac{1}{1 + \alpha_n}.
  \end{equation}
\end{proposition}

\begin{proof}
  \emph{Step 1: Existence and uniqueness of $\alpha_n \in (0, 1 - 1/n)$.}
  By induction on $j \ge 1$, the map $\alpha \mapsto x_j(\alpha)$ is continuous and strictly increasing on $[0, \infty)$ with $x_j(0) = 0$. Moreover, for $\alpha > 0$, induction gives $0 = x_0(\alpha) < x_1(\alpha) < \dots < x_n(\alpha)$: indeed $x_1(\alpha) = \frac{\alpha}{n-1} > 0$, and if $x_j(\alpha) > x_{j-1}(\alpha)$ then $x_{j+1}(\alpha) - x_j(\alpha) = \frac{n}{n-1}(x_j(\alpha)^{1-1/n} - x_{j-1}(\alpha)^{1-1/n}) > 0$. At $\alpha = 1 - 1/n$, we have $x_1 = \frac{1 - 1/n}{n-1} = \frac{1}{n}$; inductively, if $x_j \ge \frac{j}{n}$ for $1 \le j < n$, then $(j/n)^{1-1/n} > j/n$ (since $0 < j/n < 1$) gives
  \[
    x_{j+1}
    = \frac{n}{n-1} x_j^{1-1/n} + \frac{1}{n}
    > \frac{j}{n-1} + \frac{1}{n}
    = \frac{j+1}{n} + \frac{j}{n(n-1)}
    > \frac{j+1}{n}.
  \]
  Hence $x_n(1 - 1/n) > 1$, whereas $x_n(0) = 0$. By the intermediate value theorem and strict monotonicity, a unique $\alpha_n \in (0, 1 - 1/n)$ solves $x_n(\alpha_n) = 1$. Writing $x_j := x_j(\alpha_n)$ and $q_j := x_j^{1/n}$, we have $0 = q_0 < q_1 < \dots < q_{n-1} < q_n = 1$.

  \smallskip\noindent\emph{Step 2: Lower bound $R_n^{\mathrm{iid}} \ge (1 + \alpha_n)^{-1}$.}
  Let $X_1, \dots, X_n \stackrel{\mathrm{i.i.d.}}{\sim} F$ be nonnegative with $0 < \E[X_1] < \infty$, where $F(x) := \Prob(X_1 \le x)$. Define the Bellman values with $j$ remaining observations by $v_0 := 0$ and $v_j := \E[\max(X_1, v_{j-1})]$ for $1 \le j \le n$, and let $d_j := v_j - v_{j-1} \ge 0$ be the Bellman increments. Then $v_n = \sum_{j=1}^n d_j$ is the optimal online reward, and for every $1 \le j \le n$,
  \[
    d_j = \E[(X_1 - v_{j-1})^+] = \int_{v_{j-1}}^\infty (1 - F(x))\,dx.
  \]
  In particular, $d_1 \ge d_2 \ge \dots \ge d_n \ge 0$, and for every $1 \le j \le n - 1$,
  \[
    \int_{v_{j-1}}^{v_j} F(x)\,dx
    = (v_j - v_{j-1}) - \int_{v_{j-1}}^{v_j} (1 - F(x))\,dx
    = d_j - (d_j - d_{j+1})
    = d_{j+1}.
  \]
  If $d_n = 0$, let $m < n$ be the largest index with $d_m > 0$; then $d_{m+1} = \int_{v_m}^\infty (1 - F(x))\,dx = 0$ implies $X_1 \le v_m$ almost surely, so $\OPT = \E[\max_{i \le n} X_i] \le v_m = v_n$ and $V^{\mathrm{iid}}/\OPT = 1 > (1 + \alpha_n)^{-1}$. Thus we may assume $d_1 \ge d_2 \ge \dots \ge d_n > 0$.

  For the offline expectation $\OPT = \int_0^\infty (1 - F(x)^n)\,dx$, apply Jensen's inequality to the concave function $u \mapsto 1 - u^n$ on each interval $[v_{j-1}, v_j]$ ($1 \le j \le n - 1$), together with $1 - F(x)^n \le n(1 - F(x))$ on $[v_{n-1}, \infty)$:
  \begin{align}
    \OPT
    &= \sum_{j=1}^{n-1} \int_{v_{j-1}}^{v_j} (1 - F(x)^n)\,dx + \int_{v_{n-1}}^\infty (1 - F(x)^n)\,dx \nonumber\\
    &\le \sum_{j=1}^{n-1} d_j\biggl[1 - \Bigl(\frac{1}{d_j}\int_{v_{j-1}}^{v_j} F(x)\,dx\Bigr)^n\biggr]
         + n \int_{v_{n-1}}^\infty (1 - F(x))\,dx \nonumber\\
    &= \sum_{j=1}^{n-1} \Bigl(d_j - \frac{d_{j+1}^n}{d_j^{n-1}}\Bigr) + n d_n
     =: \Phi(d_1, \dots, d_n).
    \label{eq:iid-jensen-ub}
  \end{align}
  By convexity of $u \mapsto u^n$ on $(0, \infty)$, every $u > 0$ and $q > 0$ satisfy $u^n \ge q^n + n q^{n-1}(u - q) = n q^{n-1} u - (n - 1) q^n$. Setting $u = d_{j+1}/d_j$ and $q = q_j = x_j^{1/n}$ and multiplying by $d_j > 0$ gives
  \[
    -\frac{d_{j+1}^n}{d_j^{n-1}}
    \le (n - 1) q_j^n d_j - n q_j^{n-1} d_{j+1}
    = (n - 1) x_j d_j - n x_j^{1 - 1/n} d_{j+1}
    \qquad (1 \le j \le n - 1).
  \]
  Summing over $1 \le j \le n - 1$ and adding $\sum_{j=1}^{n-1} d_j + n d_n$, the recursion \eqref{eq:hk-recursion} (with $x_0 = 0$ and $x_n = 1$) makes every coordinate coefficient equal to $1 + \alpha_n$:
  \begin{itemize}[leftmargin=2em,itemsep=1pt]
    \item for $j = 1$: $1 + (n - 1) x_1 = 1 + \alpha_n$;
    \item for $2 \le j \le n - 1$: $1 + (n - 1) x_j - n x_{j-1}^{1 - 1/n} = 1 + \alpha_n$;
    \item for $j = n$: $n - n x_{n-1}^{1 - 1/n} = 1 + (n - 1) x_n - n x_{n-1}^{1 - 1/n} = 1 + \alpha_n$.
  \end{itemize}
  Consequently, $\OPT \le \Phi(d_1, \dots, d_n) \le (1 + \alpha_n)\sum_{j=1}^n d_j = (1 + \alpha_n) v_n$, proving $R_n^{\mathrm{iid}} \ge (1 + \alpha_n)^{-1}$.

  \smallskip\noindent\emph{Step 3: Matching step distributions and upper bound $R_n^{\mathrm{iid}} \le (1 + \alpha_n)^{-1}$.}
  Define $d_1^* := 1$, $d_{j+1}^* := q_j d_j^*$ for $1 \le j \le n - 1$ (strictly positive and decreasing since $0 < q_1 < \dots < q_{n-1} < 1$), and $v_0^* := 0$, $v_j^* := \sum_{r=1}^j d_r^*$. For any $\varepsilon \in (0, 1 - q_{n-1})$, define a right-continuous cumulative distribution function $F_\varepsilon$ on $[0, \infty)$ by
  \[
    F_\varepsilon(x) :=
    \begin{cases}
      q_j, & v_{j-1}^* \le x < v_j^* \quad (1 \le j \le n - 1),\\
      1 - \varepsilon, & v_{n-1}^* \le x < v_{n-1}^* + d_n^*/\varepsilon,\\
      1, & x \ge v_{n-1}^* + d_n^*/\varepsilon.
    \end{cases}
  \]
  Since $0 < q_1 < \dots < q_{n-1} < 1 - \varepsilon < 1$, $F_\varepsilon$ is a valid CDF of a nonnegative discrete random variable. Its tail integrals satisfy $\int_{v_{n-1}^*}^\infty (1 - F_\varepsilon(x))\,dx = \varepsilon \cdot (d_n^*/\varepsilon) = d_n^*$ and, for $1 \le j \le n - 1$, $\int_{v_{j-1}^*}^{v_j^*} (1 - F_\varepsilon(x))\,dx = (1 - q_j) d_j^* = d_j^* - d_{j+1}^*$. Summing yields $\int_{v_{j-1}^*}^\infty (1 - F_\varepsilon(x))\,dx = d_j^*$ for every $1 \le j \le n$, so induction on $j$ recovers the Bellman values $v_j(F_\varepsilon) = v_j^*$ identically for all $0 \le j \le n$. Meanwhile,
  \begin{align*}
    \OPT(F_\varepsilon)
    &= \int_0^\infty (1 - F_\varepsilon(x)^n)\,dx
     = \sum_{j=1}^{n-1} (1 - q_j^n) d_j^* + \frac{1 - (1 - \varepsilon)^n}{\varepsilon} d_n^*\\
    &\xrightarrow{\varepsilon \downarrow 0}
    \sum_{j=1}^{n-1} (1 - q_j^n) d_j^* + n d_n^*
    = \Phi(d_1^*, \dots, d_n^*).
  \end{align*}
  Because $d_{j+1}^*/d_j^* = q_j$ achieves equality in every tangent-line inequality in Step~2, $\Phi(d_1^*, \dots, d_n^*) = (1 + \alpha_n) v_n^*$. Hence $R_n^{\mathrm{iid}} \le \lim_{\varepsilon \downarrow 0} v_n^*/\OPT(F_\varepsilon) = (1 + \alpha_n)^{-1}$, completing the proof.
\end{proof}

\begin{remark}[Small-$n$ verification]
  At $n = 2$, \eqref{eq:hk-recursion} reads $x_1 = \alpha_2$ and $x_2 = 2\sqrt{\alpha_2} + \alpha_2 = 1$, giving $\alpha_2 = (\sqrt{2} - 1)^2$ and $R_2^{\mathrm{iid}} = (1 + \alpha_2)^{-1} = \frac{2 + \sqrt{2}}{4} \approx 0.85355339$, matching~\cite[Example~3.5(a), p.~339]{hill1982comparisons}. At $n = 3$, \eqref{eq:hk-recursion} yields $\alpha_3 \approx 0.22138419$ and $R_3^{\mathrm{iid}} \approx 0.81874320$.
\end{remark}

%------------------------------------------------------------------------------
\subsection{Continuous Limit and Uniform Parameter Boundedness}
\label{sec:iid-uniform}
%------------------------------------------------------------------------------

Set $h := 1/n$ and $\ell(x) := -\log x$ for $x \in (0, 1]$ (with the convention $0\cdot\ell(0)^k := 0$ for all $k \ge 1$). Rewriting \eqref{eq:hk-recursion} as an explicit Euler step of step size $h$,
\begin{equation}
  \label{eq:euler-form}
  x_{j+1} = x_j + h F_{\alpha_n, h}(x_j) \qquad (0 \le j < n),
\end{equation}
where for $\alpha > 0$, $h \in (0, 1/2]$, and $x \in [0, 1]$,
\begin{equation}
  \label{eq:F-def}
  F_{\alpha, h}(x)
  := \frac{\alpha + x + (x^{1-h} - x)/h}{1 - h}
  = \frac{\alpha}{1 - h} + \frac{x^{1-h}}{h(1 - h)} - \frac{x}{h}.
\end{equation}
As $h \downarrow 0$, $F_{\alpha, h}(x)$ converges pointwise to the continuous vector field
\begin{equation}
  \label{eq:f-def}
  f_\alpha(x) := \alpha + x - x\log x = \alpha + x(1 + \ell(x)),
\end{equation}
whose separable ODE $x'(t) = f_\alpha(x(t))$, $x(0) = 0$, $x(1) = 1$, corresponds to the integral equation $I(\alpha) = \int_0^1 \frac{dx}{f_\alpha(x)} = 1$ in \eqref{eq:alpha-star-def}. Since $I(\alpha)$ is strictly decreasing on $(0, \infty)$ with $\lim_{\alpha \downarrow 0} I(\alpha) = \int_0^1 \frac{dx}{x(1 - \log x)} = \int_1^\infty \frac{du}{u} = +\infty$ and $\lim_{\alpha \to \infty} I(\alpha) = 0$, the equation $I(\alpha) = 1$ has a unique solution $\alpha_\star > 0$. Differentiating under the integral sign gives $I \in C^\infty(0, \infty)$ with
\[
  I'(\alpha_\star) = -\int_0^1 \frac{dx}{f_{\alpha_\star}(x)^2} = -D_\star < 0.
\]

All subsequent error estimates require that $\alpha_n$ stay uniformly bounded away from $0$. (Although Hill and Kertz~\cite[Proposition~3.6, p.~339]{hill1982comparisons} proved the explicit lower bound $\alpha_n \ge (3e)^{-1}$, we give a self-contained five-line proof below.)

\begin{lemma}[Uniform parameter bounds]
  \label[lemma]{lem:alpha-bounded}
  There exists an absolute constant $a_0 > 0$ such that
  \begin{equation}
    \label{eq:alpha-bounded}
    a_0 \le \alpha_n < 1 - \frac{1}{n} \qquad \text{for all } n \ge 2.
  \end{equation}
\end{lemma}

\begin{proof}
  The upper bound $\alpha_n < 1 - 1/n$ and positivity $\alpha_n > 0$ were proved in \cref{prop:iid-recursion}. For every $x \in (0, 1)$ and $h = 1/n \in (0, 1/2]$, differentiating \eqref{eq:F-def} yields
  \begin{equation}
    \label{eq:F-deriv}
    F_{\alpha, h}'(x) = \frac{x^{-h} - 1}{h} > 0,
  \end{equation}
  so $F_{\alpha_n, h}$ is strictly increasing on $[0, 1]$. On each interval $[x_j, x_{j+1}]$, we have $F_{\alpha_n, h}(x) \ge F_{\alpha_n, h}(x_j)$ and $x_{j+1} - x_j = h F_{\alpha_n, h}(x_j)$, whence
  \[
    \int_0^1 \frac{dx}{F_{\alpha_n, h}(x)}
    = \sum_{j=0}^{n-1} \int_{x_j}^{x_{j+1}} \frac{dx}{F_{\alpha_n, h}(x)}
    \le \sum_{j=0}^{n-1} \frac{x_{j+1} - x_j}{F_{\alpha_n, h}(x_j)}
    = \sum_{j=0}^{n-1} h
    = 1.
  \]
  If a subsequence satisfied $\alpha_{n_k} \to 0$, then for every fixed $x \in (0, 1)$ we would have $F_{\alpha_{n_k}, 1/n_k}(x) \to x(1 - \log x)$, so Fatou's lemma would give $\int_0^1 \frac{dx}{x(1 - \log x)} \le \liminf_{k \to \infty} \int_0^1 \frac{dx}{F_{\alpha_{n_k}, 1/n_k}(x)} \le 1$, contradicting $\int_0^1 \frac{dx}{x(1 - \log x)} = +\infty$. Thus $\inf_{n \ge 2} \alpha_n > 0$.
\end{proof}

%------------------------------------------------------------------------------
\subsection{Modified Time Integral and Vector-Field Cancellation}
\label{sec:iid-cancellation}
%------------------------------------------------------------------------------

To cancel the first-order Euler discretization error, define for $\alpha > 0$ and $h \in (0, 1/2]$ the \emph{modified time integral}
\begin{equation}
  \label{eq:T-h-def}
  \mathcal{T}_h(\alpha)
  := \int_0^1 \frac{dx}{F_{\alpha, h}(x)} + \frac{h}{2}\log\frac{1 + \alpha}{\alpha}.
\end{equation}
Because $F_{\alpha, h}(0) = \frac{\alpha}{1 - h}$ and $F_{\alpha, h}(1) = \frac{1 + \alpha}{1 - h}$, the correction term equals $\frac{h}{2}\log\frac{F_{\alpha, h}(1)}{F_{\alpha, h}(0)} = \frac{h}{2}\int_0^1 \frac{F_{\alpha, h}'(x)}{F_{\alpha, h}(x)}\,dx$. Remarkably, when $1/F_{\alpha, h}$ is expanded in powers of $h$, the logarithmic correction cancels \emph{identically}.

\begin{lemma}[Uniform vector-field expansion and cancellation]
  \label[lemma]{lem:T-expansion}
  There exists a constant $C_{\mathrm{vf}} > 0$ (depending only on $a_0$) such that for all $\alpha \in [a_0, 1]$ and all $h \in (0, 1/4]$,
  \begin{equation}
    \label{eq:T-expansion}
    \left|\mathcal{T}_h(\alpha) - \Bigl(1 - \frac{h}{2}\Bigr) I(\alpha)\right| \le C_{\mathrm{vf}}\, h^2.
  \end{equation}
\end{lemma}

\begin{proof}
  Fix $\alpha \in [a_0, 1]$ and $h \in (0, 1/4]$. For any $x \in (0, 1]$, set $u := \ell(x) = -\log x \ge 0$ and $t := hu \ge 0$. By Taylor's theorem for $e^t$,
  \[
    0 \le e^t - 1 - t - \frac{t^2}{2} \le \frac{t^3}{6} e^t.
  \]
  Multiplying by $x/h = e^{-u}/h$ and using $1 - h \ge 3/4$ gives the global bound
  \[
    0 \le \frac{x^{1-h} - x}{h} - x\ell(x) - \frac{h}{2} x\ell(x)^2
    \le \frac{h^2}{6} u^3 e^{-(1-h)u}
    \le \frac{h^2}{6} \sup_{u \ge 0} \bigl(u^3 e^{-3u/4}\bigr)
    = \frac{32}{3 e^3} h^2.
  \]
  Using $\frac{1}{1 - h} = 1 + h + \frac{h^2}{1 - h}$ with $0 \le \frac{h^2}{1 - h} \le \frac{4}{3} h^2$, together with the uniform bounds $a_0 \le f_\alpha(x) \le 2 + e^{-1}$ and $0 \le x\ell(x)^2 \le 4 e^{-2}$ on $[0, 1]$, we obtain
  \[
    F_{\alpha, h}(x) = f_\alpha(x) + h B_\alpha(x) + r_1(\alpha, x, h),
    \qquad
    B_\alpha(x) := f_\alpha(x) + \frac{1}{2} x\ell(x)^2,
  \]
  where $|r_1(\alpha, x, h)| \le C_a h^2$ uniformly over $(\alpha, x, h) \in [a_0, 1] \times [0, 1] \times (0, 1/4]$. Moreover, since $e^{hu} - 1 \ge hu$ and $(1 - h)^{-1} > 1$, we have $F_{\alpha, h}(x) \ge f_\alpha(x) \ge a_0$ everywhere. Setting $A := f_\alpha(x) \ge a_0$, $B := B_\alpha(x)$, and $F := F_{\alpha, h}(x) = A + h B + r_1 \ge a_0$, we have
  \[
    \frac{1}{F} - \frac{1}{A} + \frac{h B}{A^2}
    = \frac{A^2 - A F + h B F}{A^2 F}
    = \frac{h^2 B^2 - A r_1 + h B r_1}{A^2 F}.
  \]
  Because $A, F \ge a_0$ and $A, B$ are uniformly bounded on $[a_0, 1] \times [0, 1]$, there is a constant $C_{\mathrm{vf}}$ (depending only on $a_0$) such that uniformly on $[a_0, 1] \times [0, 1] \times (0, 1/4]$,
  \[
    \left|\frac{1}{F_{\alpha, h}(x)} - \frac{1}{f_\alpha(x)} + h\Bigl(\frac{1}{f_\alpha(x)} + \frac{x\ell(x)^2}{2 f_\alpha(x)^2}\Bigr)\right|
    \le C_{\mathrm{vf}}\, h^2.
  \]
  Integrating over $x \in [0, 1]$ yields
  \begin{equation}
    \label{eq:invF-int}
    \int_0^1 \frac{dx}{F_{\alpha, h}(x)}
    = (1 - h) I(\alpha) - \frac{h}{2}\int_0^1 \frac{x\ell(x)^2}{f_\alpha(x)^2}\,dx + R(\alpha, h),
    \qquad |R(\alpha, h)| \le C_{\mathrm{vf}}\, h^2.
  \end{equation}
  To evaluate the remaining integral, note that $f_\alpha'(x) = \ell(x)$ on $(0, 1]$ and differentiate $x\ell(x)/f_\alpha(x)$:
  \[
    \frac{d}{dx}\Bigl(\frac{x\ell(x)}{f_\alpha(x)}\Bigr)
    = \frac{\ell(x) - 1}{f_\alpha(x)} - \frac{x\ell(x)^2}{f_\alpha(x)^2}.
  \]
  Since $\lim_{x \downarrow 0} \frac{x\ell(x)}{f_\alpha(x)} = 0$ (as $f_\alpha(0) = \alpha \ge a_0 > 0$) and $\frac{1 \cdot \ell(1)}{f_\alpha(1)} = 0$, integrating over $[\varepsilon, 1]$ and letting $\varepsilon \downarrow 0$ gives
  \[
    \int_0^1 \frac{x\ell(x)^2}{f_\alpha(x)^2}\,dx
    = \int_0^1 \frac{\ell(x)}{f_\alpha(x)}\,dx - I(\alpha)
    = \int_0^1 \frac{f_\alpha'(x)}{f_\alpha(x)}\,dx - I(\alpha)
    = \log\frac{1 + \alpha}{\alpha} - I(\alpha).
  \]
  Substituting this identity into \eqref{eq:invF-int} and adding $\frac{h}{2}\log\frac{1 + \alpha}{\alpha}$ cancels the $\log\frac{1+\alpha}{\alpha}$ terms identically:
  \[
    \mathcal{T}_h(\alpha)
    = (1 - h) I(\alpha)
      - \frac{h}{2}\Bigl(\log\frac{1 + \alpha}{\alpha} - I(\alpha)\Bigr)
      + \frac{h}{2}\log\frac{1 + \alpha}{\alpha}
      + R(\alpha, h)
    = \Bigl(1 - \frac{h}{2}\Bigr) I(\alpha) + R(\alpha, h). \qedhere
  \]
\end{proof}

%------------------------------------------------------------------------------
\subsection{Zero-Endpoint Control and Step-Defect Bound}
\label{sec:iid-endpoint}
%------------------------------------------------------------------------------

It remains to show that $\mathcal{T}_h(\alpha_n) = 1 + O(h^2 \log(1/h))$. In this subsection (and in \cref{app:iid-log}), we abbreviate the Euler vector field by $F(x) := F_{\alpha_n, h}(x)$ (distinct from the cumulative distribution function in \cref{sec:iid-recursion}), and set $F_j := F(x_j)$ and $\Delta_j := x_{j+1} - x_j = h F_j$ for $0 \le j \le n - 1$. Because $F(0) = \frac{\alpha_n}{1 - h}$ and $F(1) = \frac{1 + \alpha_n}{1 - h}$, the modified time integral telescopes exactly over the grid $0 = x_0 < x_1 < \dots < x_n = 1$:
\begin{equation}
  \label{eq:T-telescope}
  \mathcal{T}_h(\alpha_n) - 1 = \sum_{j=0}^{n-1} e_j,
  \qquad
  e_j := \int_{x_j}^{x_{j+1}} \frac{dx}{F(x)} + \frac{h}{2}\log\frac{F(x_{j+1})}{F(x_j)} - h.
\end{equation}
The main subtlety is that $F'(x) = (x^{-h} - 1)/h \to +\infty$ and $F''(x) = -x^{-1-h}$ blow up as $x \downarrow 0$, so standard smooth Euler--Maclaurin error bounds fail near $j = 0$. We split the sum at a fixed constant index $j_0$: on the first $j_0$ steps ($0 \le j < j_0$), an exact trapezoidal cancellation absorbs the $1/h$ singularity in $\phi(x) := \frac{x^{1-h}}{h(1-h)} - \frac{x}{h}$ and yields $O(h^2)$; on the remaining steps ($j \ge j_0$), the grid points satisfy $\Delta_j \le x_j/2$ and a third-order Taylor expansion gives $O(h^2 \log(1/h))$.

\begin{proposition}[Step-defect bound at $\alpha_n$]
  \label[proposition]{prop:T-defect}
  There exists a constant $C_{\mathrm{step}} > 0$ (depending only on $a_0$) such that for all sufficiently large $n$ (with $h = 1/n$),
  \begin{equation}
    \label{eq:T-defect}
    |\mathcal{T}_h(\alpha_n) - 1| \le C_{\mathrm{step}}\, h^2 \log\frac{1}{h}.
  \end{equation}
\end{proposition}

\begin{proof}
  Let $h = 1/n \le 1/4$. By \cref{lem:alpha-bounded} and monotonicity of $F(x) = F_{\alpha_n, h}(x)$,
  \[
    a_0 \le \frac{\alpha_n}{1 - h} = F(0) \le F(x) \le F(1) = \frac{1 + \alpha_n}{1 - h} \le \frac{8}{3} < 3
    \qquad (\forall x \in [0, 1]).
  \]
  Hence every step satisfies $a_0 h \le \Delta_j = h F(x_j) \le 3h$, and summing from $0$ to $j - 1$ gives
  \begin{equation}
    \label{eq:grid-bounds}
    a_0 j h \le x_j \le 3 j h \qquad (0 \le j \le n).
  \end{equation}
  Fix the constant integer $j_0 := \lceil 6/a_0 \rceil$. Assume $n$ is large enough that $h \le 1/4$, $n > j_0$, $h \log\frac{1}{a_0 h} \le 1$, and $4 j_0 h\bigl(1 + e\log\frac{1}{a_0 h}\bigr) \le a_0/2$. On $(0, 1]$, the derivatives of $F$ are given identically by
  \begin{equation}
    \label{eq:F-higher-derivs}
    \begin{aligned}
      F'(x) &= \frac{x^{-h} - 1}{h} = \frac{e^{h\ell(x)} - 1}{h},\\
      F''(x) &= -x^{-1-h}, \qquad
      F'''(x) = (1 + h) x^{-2-h}, \qquad
      F^{(4)}(x) = -(1 + h)(2 + h) x^{-3-h}.
    \end{aligned}
  \end{equation}
  For all $x \in [x_1, 1] \subseteq [a_0 h, 1]$, we have $1 \le x^{-h} = e^{h\log(1/x)} \le e^{h\log(1/(a_0 h))} \le e$, and hence the uniform logarithmic bound
  \begin{equation}
    \label{eq:F-prime-bound}
    0 \le F'(x) = \frac{e^{h\ell(x)} - 1}{h} \le e\log\frac{1}{x} \qquad (\forall x \in [x_1, 1]).
  \end{equation}

  \smallskip\noindent\textbf{Range 1: Zero-endpoint steps ($0 \le j < j_0$).}
  Write $\phi(x) := \frac{x^{1-h}}{h(1-h)} - \frac{x}{h}$, so $F(x) = F(0) + \phi(x)$ and $\phi'(x) = F'(x) > 0$ on $(0, 1)$. For every $x \in [0, x_{j_0}]$, monotonicity of $\phi$ and \eqref{eq:grid-bounds}--\eqref{eq:F-prime-bound} (evaluated at $x_{j_0} \ge x_1$) give
  \[
    0 \le \phi(x) \le \phi(x_{j_0})
    = \frac{x_{j_0}}{1 - h}\Bigl(1 + \frac{x_{j_0}^{-h} - 1}{h}\Bigr)
    \le 4 j_0 h\Bigl(1 + e\log\frac{1}{a_0 h}\Bigr)
    \le \frac{a_0}{2}.
  \]
  In particular, $\phi(x_{j_0}) = O(h \log(1/h))$. For each $0 \le j < j_0$, we have $F_j = F(x_j) \in [a_0, 3]$, and we set $\psi_j(x) := F(x) - F_j = \phi(x) - \phi(x_j)$ and $u_j(x) := \psi_j(x)/F_j \in [0, 1/2]$ on $[x_j, x_{j+1}]$. Using $\bigl|\frac{1}{1+u} - (1 - u)\bigr| \le u^2$ and $|\log(1 + u) - u| \le u^2$ for $u \in [0, 1/2]$, together with $\Delta_j = h F_j \le 3h$, we obtain
  \begin{align*}
    \int_{x_j}^{x_{j+1}} \frac{dx}{F(x)}
    &= \frac{\Delta_j}{F_j} - \frac{1}{F_j^2}\int_{x_j}^{x_{j+1}} \psi_j(x)\,dx + O\bigl(h^3 \log^2(1/h)\bigr),\\
    \frac{h}{2}\log\frac{F(x_{j+1})}{F(x_j)}
    &= \frac{\Delta_j}{2 F_j^2}\,\psi_j(x_{j+1}) + O\bigl(h^3 \log^2(1/h)\bigr).
  \end{align*}
  Since $\Delta_j/F_j = h$ and $\psi_j(x_j) = 0$, adding the two expansions yields
  \[
    e_j
    = \frac{1}{F_j^2}\left[\frac{\Delta_j}{2}\bigl(\psi_j(x_j) + \psi_j(x_{j+1})\bigr)
      - \int_{x_j}^{x_{j+1}} \psi_j(x)\,dx\right]
      + O\bigl(h^3 \log^2(1/h)\bigr).
  \]
  Because the trapezoidal error vanishes identically on affine functions (hence on $-\phi(x_j) - x/h$), the bracket simplifies to the trapezoidal error of $g(x) := \frac{x^{1-h}}{h(1-h)}$ on $[x_j, x_{j+1}]$:
  \[
    \tau_j := \frac{\Delta_j}{2}\bigl(g(x_j) + g(x_{j+1})\bigr) - \int_{x_j}^{x_{j+1}} g(x)\,dx.
  \]
  \begin{itemize}[leftmargin=2em,itemsep=2pt]
    \item For $j = 0$ ($x_0 = 0$, $x_1 = \Delta_0 \in [a_0 h, 3h]$), direct integration gives an exact cancellation of the $1/h$ factor:
    \[
      \tau_0
      = \frac{1}{h(1 - h)}\left(\frac{x_1^{2-h}}{2} - \frac{x_1^{2-h}}{2 - h}\right)
      = -\frac{x_1^{2-h}}{2(1 - h)(2 - h)}.
    \]
    Since $x_1^{2-h} = x_1^2 x_1^{-h} \le 9 e h^2$, we have $|\tau_0| \le 6 e h^2 = O(h^2)$.
    \item For $1 \le j < j_0$, $g$ is $C^2$ on $[x_j, x_{j+1}]$ with $g''(x) = -x^{-1-h}$, so the standard trapezoidal error formula gives $\tau_j = \frac{\Delta_j^3}{12} g''(\xi_j) = -\frac{\Delta_j^3}{12} \xi_j^{-1-h}$ for some $\xi_j \in (x_j, x_{j+1})$. Since $\xi_j \ge x_1 \ge a_0 h$, we have $\xi_j^{-1-h} \le e/(a_0 h)$, whence $|\tau_j| \le \frac{(3h)^3 e}{12 a_0 h} = \frac{9e}{4 a_0} h^2 = O(h^2)$.
  \end{itemize}
  Summing over the fixed finite number $j_0$ of indices yields
  \begin{equation}
    \label{eq:range1-bound}
    \sum_{j=0}^{j_0 - 1} |e_j| \le C_1'\, h^2
  \end{equation}
  for a constant $C_1'$ depending only on $a_0$.

  \smallskip\noindent\textbf{Range 2: Interior steps ($j_0 \le j \le n - 1$).}
  For every $j \ge j_0$, \eqref{eq:grid-bounds} and $j_0 \ge 6/a_0$ ensure $x_j \ge a_0 j_0 h \ge 6h \ge 2 \Delta_j$, so $\Delta_j \le x_j/2$ and $[x_j, x_{j+1}] \subseteq [x_j, \frac{3}{2} x_j]$. For $t \in [0, \Delta_j]$, define
  \begin{equation}
    \label{eq:Ej-def}
    E_j(t) := \int_{x_j}^{x_j + t} \frac{dx}{F(x)} + \frac{t}{2 F(x_j)}\log\frac{F(x_j + t)}{F(x_j)} - \frac{t}{F(x_j)},
  \end{equation}
  so that $E_j(0) = 0$ and $E_j(\Delta_j) = e_j$ (as $\Delta_j / F_j = h$). Recall $F_j = F(x_j)$, and set $g_1(t) := \frac{1}{F(x_j + t)}$ and $g_2(t) := \log F(x_j + t)$. Differentiating \eqref{eq:Ej-def} repeatedly using the Leibniz rule on $t(g_2(t) - g_2(0))$ gives
  \begin{align}
    E_j'(t) &= g_1(t) + \frac{1}{2 F_j}\bigl(g_2(t) - g_2(0) + t g_2'(t)\bigr) - \frac{1}{F_j}, \nonumber\\
    E_j''(t) &= g_1'(t) + \frac{1}{2 F_j}\bigl(2 g_2'(t) + t g_2''(t)\bigr), \nonumber\\
    E_j'''(t) &= g_1''(t) + \frac{1}{2 F_j}\bigl(3 g_2''(t) + t g_2'''(t)\bigr).
    \label{eq:Ej-derivs}
  \end{align}
  Since $g_1(0) = 1/F_j$, $g_1'(0) = -F'(x_j)/F_j^2$, and $g_2'(0) = F'(x_j)/F_j$, we have $E_j(0) = E_j'(0) = E_j''(0) = 0$. Moreover, evaluating at $t = 0$ with $g_1'' = \frac{2(F')^2 - F F''}{F^3}$ and $g_2'' = \frac{F F'' - (F')^2}{F^2}$ records the exact third derivative (used in \cref{app:iid-log}):
  \begin{equation}
    \label{eq:Ej3-zero}
    E_j'''(0) = \frac{F'(x_j)^2 + F(x_j) F''(x_j)}{2 F(x_j)^3}.
  \end{equation}
  For $0\le t\le\Delta_j$, we have \[ x:=x_j+t\in[x_j,x_{j+1}]\subseteq[x_1,1],\qquad x\le\tfrac32 x_j. \] Using $F(x) \in [a_0, 3]$, \eqref{eq:F-higher-derivs}--\eqref{eq:F-prime-bound}, $t \le \Delta_j \le x_j/2$, and the elementary bounds $\sup_{u \in (0, 1]} u \log^k(1/u) < \infty$ ($k = 1, 2, 3$), we have
  \[
    |F'(x)| \le e\log\frac{1}{x_j}, \qquad
    |F''(x)| \le \frac{e}{x_j}, \qquad
    |F'''(x)| \le \frac{2e}{x_j^2}.
  \]
  Hence $|g_1''(t)| = O(1/x_j)$, $|g_2''(t)| = O(1/x_j)$, and $t |g_2'''(t)| = t\cdot O(1/x_j^2) = O(1/x_j)$ uniformly on $[0, \Delta_j]$ (where $g_2''' = \frac{F^2 F''' - 3 F F' F'' + 2(F')^3}{F^3}$). Therefore $|E_j'''(t)| \le C_2'/x_j$ on $[0, \Delta_j]$ for a constant $C_2'$ depending only on $a_0$. By Taylor's theorem, there exists $\xi_j \in (0, \Delta_j)$ with
  \[
    |e_j| = |E_j(\Delta_j)| = \frac{\Delta_j^3}{6} |E_j'''(\xi_j)| \le \frac{C_2'}{6}\frac{\Delta_j^3}{x_j} \le \frac{3 C_2'}{2}\, h^2 \frac{\Delta_j}{x_j}.
  \]
  Because $x \le \frac{3}{2} x_j$ on $[x_j, x_{j+1}]$, we have $\frac{\Delta_j}{x_j} \le \frac{3}{2}\int_{x_j}^{x_{j+1}} \frac{dx}{x}$. Summing over $j_0 \le j \le n - 1$ gives
  \begin{equation}
    \label{eq:range2-bound}
    \sum_{j=j_0}^{n-1} |e_j|
    \le \frac{9 C_2'}{4}\, h^2 \int_{x_{j_0}}^{1} \frac{dx}{x}
    = \frac{9 C_2'}{4}\, h^2 \log\frac{1}{x_{j_0}}
    \le \frac{9 C_2'}{4}\, h^2 \log\frac{1}{a_0 j_0 h}
    = O\Bigl(h^2 \log\frac{1}{h}\Bigr).
  \end{equation}
  Combining \eqref{eq:T-telescope}, \eqref{eq:range1-bound}, and \eqref{eq:range2-bound} proves \eqref{eq:T-defect}.
\end{proof}

%------------------------------------------------------------------------------
\subsection{Proof of Theorem~\ref{thm:iid-exact}, Corollary~\ref{cor:os-limsup}, and Numerical Verification}
\label{sec:iid-proof}
%------------------------------------------------------------------------------

\begin{proof}[Proof of \cref{thm:iid-exact} and \cref{cor:os-limsup}, leading terms]
  Evaluate the expansion in \cref{lem:T-expansion} at $\alpha_n\in[a_0,1]$. The error bound in \cref{prop:T-defect} gives
  \[
    \Bigl(1 - \frac{h}{2}\Bigr) I(\alpha_n) = 1 + O\Bigl(h^2 \log\frac{1}{h}\Bigr),
  \]
  and dividing by $1 - h/2$ yields
  \begin{equation}
    \label{eq:I-alpha-n-asymp}
    I(\alpha_n) = 1 + \frac{h}{2} + O\Bigl(h^2 \log\frac{1}{h}\Bigr).
  \end{equation}
  Since $I$ is strictly decreasing and smooth on $[a_0, 1]$ with $I(\alpha_\star) = 1$ and $I'(\alpha_\star) = -D_\star < 0$, \eqref{eq:I-alpha-n-asymp} implies first that $\alpha_n \to \alpha_\star$ and then, by Taylor expansion of $I^{-1}$ at $1$,
  \begin{equation}
    \label{eq:alpha-n-asymp}
    \alpha_n = \alpha_\star - \frac{h}{2 D_\star} + O\Bigl(h^2 \log\frac{1}{h}\Bigr)
    = \alpha_\star - \frac{1}{2 D_\star n} + O\Bigl(\frac{\log n}{n^2}\Bigr).
  \end{equation}
  Finally, substituting \eqref{eq:alpha-n-asymp} into \cref{prop:iid-recursion} ($R_n^{\mathrm{iid}} = (1 + \alpha_n)^{-1}$) and expanding $(1 + \alpha)^{-1}$ around $\alpha_\star$ with derivative $-(\Gamma^\star)^2$ gives
  \[
    R_n^{\mathrm{iid}}
    = \Gamma^\star - (\Gamma^\star)^2 (\alpha_n - \alpha_\star) + O(n^{-2})
    = \Gamma^\star + \frac{(\Gamma^\star)^2}{2 D_\star}\cdot\frac{1}{n} + O\Bigl(\frac{\log n}{n^2}\Bigr)
    = \Gamma^\star + \frac{C_{\mathrm{iid}}}{n} + O\Bigl(\frac{\log n}{n^2}\Bigr),
  \]
  establishing \eqref{eq:iid-main} and \eqref{eq:iid-limit}. The refined expansion \eqref{eq:iid-log-preview} is proved in \cref{app:iid-log} (\cref{thm:iid-log}).

  For \cref{cor:os-limsup}, \cite[Theorem~5, p.~4]{li2026sharp} gives $\frac{1}{800n} \le R_n^{\mathrm{os}} - \Gamma^\star \le R_n^{\mathrm{iid}} - \Gamma^\star$ for all $n \ge 1$; multiplying by $n$ and taking $\liminf$ and $\limsup$ via \eqref{eq:iid-limit} yields \eqref{eq:os-limsup}.
\end{proof}

\Cref{tab:iid-numerics} illustrates the convergence in \cref{thm:iid-exact,thm:iid-log}. We solve \eqref{eq:hk-recursion} with $x_n(\alpha_n)=1$ and report $R_n^{\mathrm{iid}}=(1+\alpha_n)^{-1}$. The fourth column approaches $-1/12$ slowly because its error is $O(1/\log n)$.

\begin{table}[H]
  \centering
  \footnotesize
  \setlength{\tabcolsep}{6pt}
  \caption{Numerical values from \eqref{eq:hk-recursion}. The last column removes the first-order and logarithmic terms proved in \cref{thm:iid-exact,thm:iid-log}.}
  \label{tab:iid-numerics}
  \vspace{4pt}
  \begin{tabular}{rrrrr}
    \toprule
    $n$ & $R_n^{\mathrm{iid}}$ & $n(R_n^{\mathrm{iid}} - \Gamma^\star)$ & $\frac{\mathcal{T}_{1/n}(\alpha_n) - 1}{(\log n)/n^2}$ & $n^2\bigl(R_n^{\mathrm{iid}} - \Gamma^\star - \frac{C_{\mathrm{iid}}}{n} + \frac{C_{\mathrm{iid}}}{6}\frac{\log n}{n^2}\bigr)$ \\
    \midrule
    $2$      & $0.8535533906$ & $0.2162261170$ & $+0.067467$ & $-0.026509$ \\
    $3$      & $0.8187432025$ & $0.2199086112$ & $-0.055144$ & $-0.026326$ \\
    $10$     & $0.7686308438$ & $0.2319051171$ & $-0.097027$ & $-0.022970$ \\
    $50$     & $0.7502396019$ & $0.2399634892$ & $-0.094609$ & $-0.020464$ \\
    $200$    & $0.7466522057$ & $0.2423747096$ & $-0.091944$ & $-0.019724$ \\
    $1000$   & $0.7456835809$ & $0.2432488040$ & $-0.089973$ & $-0.019459$ \\
    $5000$   & $0.7454890272$ & $0.2434756357$ & $-0.088720$ & $-0.019392$ \\
    $\infty$ & $\Gamma^\star \approx 0.7454403321$ & $C_{\mathrm{iid}} \approx 0.2435486590$ & $-1/12 \approx -0.083333$ & $O(1)$ \\
    \bottomrule
  \end{tabular}
\end{table}

%==============================================================================
\section{Worst-case instances in random order}
\label{sec:prelim}
%==============================================================================

To analyze worst-case $n$-item instances rigorously, we pass to a compactified model that retains the contribution to the first moment from rare values escaping to $+\infty$ as pure rare-value parameters. Throughout the paper, we abbreviate $S \setminus j := S \setminus \{j\}$ for any subset $S$ and element $j$. In continuous-time embeddings of a uniform random permutation, we write $U_i \stackrel{\mathrm{i.i.d.}}{\sim} \Unif[0, 1]$ for \emph{forward} arrival times (smaller $U_i$ arrives earlier) and $\bar{U}_i := 1 - U_i \stackrel{\mathrm{i.i.d.}}{\sim} \Unif[0, 1]$ for \emph{remaining} arrival times (larger $\bar{U}_i$ arrives earlier).

\begin{definition}[Compactified model and Bellman recursion]
  \label[definition]{def:compact}
  A \emph{compactified $n$-item instance} $\mathcal{I} = \{(X_i, c_i)\}_{i=1}^n$ consists of $n$ independent nonnegative integrable random variables $X_1, \dots, X_n$ ($\E[X_i] < \infty$, the \emph{ordinary parts}) and $n$ nonnegative scalars $c_1, \dots, c_n \ge 0$ (the \emph{pure rare-value parameters}). For each $i \in [n]$, define the Bellman operator $F_i : \R \to [0, \infty)$ by
  \begin{equation}
    \label{eq:Fi-def}
    F_i(v) := c_i + \E[\max(X_i, v)] = c_i + v + \E[(X_i - v)^+] = c_i + v + \int_v^\infty \Prob(X_i > x)\,dx.
  \end{equation}
  The optimal online value function $V_{\mathcal{I}}(S)$ (abbreviated $V(S)$) on subsets $S \subseteq [n]$ is defined recursively by $V(\emptyset) := 0$ and
  \begin{equation}
    \label{eq:bellman}
    V(S) := \frac{1}{|S|} \sum_{i \in S} F_i\bigl(V(S \setminus \{i\})\bigr) \qquad (S \ne \emptyset),
  \end{equation}
  and the offline prophet expectation is
  \begin{equation}
    \label{eq:D-def}
    D(\mathcal{I}) := \sum_{i=1}^{n} c_i + \E\Bigl[\max_{1 \le i \le n} X_i\Bigr].
  \end{equation}
\end{definition}

\noindent\emph{Operational semantics and derivative conventions.}
The Bellman recursion \eqref{eq:bellman} corresponds directly to the following pathwise game in a uniform random arrival order: whenever an online policy has not yet stopped and encounters item $i$, it automatically receives the scalar rare reward $c_i$ (representing the expected contribution of an infinitesimal-probability jackpot on label $i$ that triggers immediate acceptance) and then observes $X_i$ and decides whether to accept $X_i$ and stop or reject $X_i$ and continue. In particular, refusing all ordinary values yields expected reward $\sum_{i=1}^n c_i$, and any policy on $S_1 \subseteq S_2$ can be executed on $S_2$ by rejecting all ordinary realizations in $S_2 \setminus S_1$ (while still collecting any encountered $c_i \ge 0$), showing that $V(S)$ is nondecreasing in $S$.

From \eqref{eq:Fi-def}, each $F_i$ is convex, nondecreasing, and $1$-Lipschitz on $\R$. Prior to smooth mollification in \cref{sec:curvature}, we write $F'_{i,+}(v) := \Prob(X_i \le v) = 1 - \Prob(X_i > v) \in [0, 1]$ for the right derivative of $F_i$ (which equals the ordinary derivative wherever $X_i$ has no atom at $v$), so $F_i(v) - v F'_{i,+}(v) = c_i + \E[X_i \ind_{\{X_i > v\}}] \ge 0$ for all $v \ge 0$. In the distributional (measure) sense, the second derivative of $F_i$ on $\R$ is the law $\mu_i$ of $X_i$ (extending \eqref{eq:Fi-def} to $v < 0$ ensures that any atom at $0$ is included in $\mu_i$), whence $\int_{[0, \infty)} x\,dF'_{i,+}(x) = \E[X_i]$.

\begin{lemma}[Compactification]
  \label[lemma]{lem:compactification}
  For every integer $n \ge 1$,
  \[
    \inf_{\mathcal{I}:\, 0 < D(\mathcal{I}) < \infty} \frac{V_{\mathcal{I}}([n])}{D(\mathcal{I})} = R_n^{\mathrm{ro}},
  \]
  where the infimum ranges over all compactified $n$-item instances with $0 < D(\mathcal{I}) < \infty$. Moreover, there exists a compactified $n$-item instance $\mathcal{I}^* = \{(X_i, c_i)\}_{i=1}^n$ with $D(\mathcal{I}^*) = 1$ and $V_{\mathcal{I}^*}([n]) = R_n^{\mathrm{ro}}$.
\end{lemma}

\begin{proof}
  Every compactified instance $\{(X_i, c_i)\}_{i=1}^n$ with $0 < D(\mathcal{I}) < \infty$ is the $M \to \infty$ limit of ordinary instances in which $X_i$ is replaced by $M$ with probability $c_i/M$ independently (with $V$ and $\OPT$ converging to $V_{\mathcal{I}}([n])$ and $D(\mathcal{I})$), so compactification cannot decrease the infimum $R_n^{\mathrm{ro}}$. Conversely, let $(X_1^{(r)}, \dots, X_n^{(r)})$ be a sequence of ordinary instances normalized so that $\OPT^{(r)} = 1$ and $V^{(r)} \to R_n^{\mathrm{ro}}$. Since $0 \le \E[X_i^{(r)}] \le 1$, each sequence of laws is tight on $[0, \infty)$; passing to a common subsequence, we have both weak convergence $X_i^{(r)} \Rightarrow X_i$ and moment convergence $\E[X_i^{(r)}] \to a_i \in [0, 1]$ for every $i \in [n]$. By Fatou's lemma, $\E[X_i] \le a_i < \infty$, so $c_i := a_i - \E[X_i] \in [0, 1]$. Choosing a diagonal sequence $R_r \to \infty$ of common continuity points of all $X_i$ such that $\Prob(X_i^{(r)} > R_r) \le 1/R_r \to 0$ and $\E[X_i^{(r)} \ind_{\{X_i^{(r)} \le R_r\}}] \to \E[X_i]$ for all $i \in [n]$, we also obtain $\E[X_i^{(r)} \ind_{\{X_i^{(r)} > R_r\}}] = \E[X_i^{(r)}] - \E[X_i^{(r)} \ind_{\{X_i^{(r)} \le R_r\}}] \to a_i - \E[X_i] = c_i$.

  For every fixed $v \ge 0$, $\bigl|\E[(X_i^{(r)} - v)^+ \ind_{\{X_i^{(r)} > R_r\}}] - \E[X_i^{(r)} \ind_{\{X_i^{(r)} > R_r\}}]\bigr| \le v/R_r \to 0$, whence $F_i^{(r)}(v) \to F_i(v)$ pointwise. Because every $F_i^{(r)}$ is uniformly $1$-Lipschitz, induction on $|S|$ yields $V^{(r)}(S) \to V_{\mathcal{I}^*}(S)$ for all $S \subseteq [n]$, giving $V_{\mathcal{I}^*}([n]) = R_n^{\mathrm{ro}}$. For the offline expectation, write $Y_i^{(r)} := X_i^{(r)} \ind_{\{X_i^{(r)} \le R_r\}}$ and $Z_i^{(r)} := X_i^{(r)} \ind_{\{X_i^{(r)} > R_r\}}$. Then
  \begin{multline*}
    \max_i Y_i^{(r)} + \sum_{i=1}^n Z_i^{(r)}
    - \sum_{i \ne j} Z_i^{(r)} \ind_{\{X_j^{(r)} > R_r\}}
    - \sum_{i=1}^n \bigl(\max_j Y_j^{(r)}\bigr) \ind_{\{X_i^{(r)} > R_r\}}\\
    \le \max_i X_i^{(r)}
    \le \max_i Y_i^{(r)} + \sum_{i=1}^n Z_i^{(r)}.
  \end{multline*}
  By independence of $X_i^{(r)}$ and $X_j^{(r)}$ for $i \ne j$,
  \[
    \E\bigl[Z_i^{(r)} \ind_{\{X_j^{(r)} > R_r\}}\bigr]
    = \E[Z_i^{(r)}]\,\Prob(X_j^{(r)} > R_r) \le \frac{1}{R_r} \longrightarrow 0.
  \]
  For each $j$, $\Prob(Y_j^{(r)}\ne X_j^{(r)})\le 1/R_r\to0$, so $Y_j^{(r)}\Rightarrow X_j$. The diagonal choice gives convergence of the means. For every $L>0$, subtracting the expectations of the bounded continuous truncation $y\mapsto y\wedge L$ on $[0,\infty)$ gives
  \[
    \limsup_{r\to\infty}\E[Y_j^{(r)}\ind_{\{Y_j^{(r)}>2L\}}]
    \le 2\lim_{r\to\infty}\E[(Y_j^{(r)}-L)^+]
    =2\E[(X_j-L)^+]\longrightarrow0
  \]
  as $L\to\infty$. For any prescribed tolerance, first choose $L$ to control all sufficiently large $r$, then increase it to cover the finitely many remaining indices. This proves uniform integrability. The same property holds for the maximum, since its tail above any threshold is bounded by the sum of the $n$ individual tails above that threshold. Independence gives joint weak convergence to the product distribution, hence convergence in distribution of the maxima and therefore convergence of their expectations. For any fixed $\Lambda > 0$, splitting $\max_j Y_j^{(r)}$ at $\Lambda$ gives $\E[(\max_j Y_j^{(r)}) \ind_{\{X_i^{(r)} > R_r\}}] \le \Lambda/R_r + \sum_j \E[Y_j^{(r)} \ind_{\{Y_j^{(r)} > \Lambda\}}]$, which vanishes upon letting $r \to \infty$ and then $\Lambda \to \infty$. Hence $1 = \OPT^{(r)} \to \sum_{i=1}^n c_i + \E[\max_i X_i] = D(\mathcal{I}^*)$.
\end{proof}

\begin{lemma}[Truncation and rare-mass bounds]
  \label[lemma]{lem:truncation}
  For every $n \ge 2$, we have $R_n^{\mathrm{ro}} \le R_2^{\mathrm{ro}} \le \frac{3}{4}$, and there exists a normalized worst-case compactified $n$-item instance $\{(X_i, c_i)\}_{i=1}^n$ ($D = 1$, $V([n]) = R_n^{\mathrm{ro}}$) satisfying
  \begin{equation}
    \label{eq:Xi-bound}
    0 \le X_i \le R_n^{\mathrm{ro}} \le \frac{3}{4} \qquad (\forall i \in [n]),
  \end{equation}
  and, setting $C_* := \sum_{i=1}^n c_i$,
  \begin{equation}
    \label{eq:Cstar-bound}
    \frac{1}{4} \le 1 - R_n^{\mathrm{ro}} \le C_* \le R_n^{\mathrm{ro}} \le \frac{3}{4}.
  \end{equation}
\end{lemma}

\begin{proof}
  For $n = 2$, taking $(X_1, c_1) = (1, 0)$ and $(X_2, c_2) = (0, 1)$ gives $D = 2$ and $V(\{1,2\}) = \frac{1}{2}(\max(1,1) + (1 + 1)) = \frac{3}{2}$, so $R_n^{\mathrm{ro}} \le R_2^{\mathrm{ro}} \le \frac{3}{4}$ for all $n \ge 2$. Given any normalized worst-case $n$-item instance $\{(X_i, c_i)\}_{i=1}^n$, replace each $X_i$ by $\tilde{X}_i := \min(X_i, R_n^{\mathrm{ro}})$ and set $\tilde{c}_i := c_i + \E[(X_i - R_n^{\mathrm{ro}})^+]$. For every $x \ge 0$ and every $v \in [0, R_n^{\mathrm{ro}}]$, we have $(x - R_n^{\mathrm{ro}})^+ + (\min(x, R_n^{\mathrm{ro}}) - v)^+ = (x - v)^+$. Since $V(S \setminus \{i\}) \le V([n]) = R_n^{\mathrm{ro}}$ for all $S$, it follows that $\tilde{F}_i(v) = F_i(v)$ at all relevant continuation values, so $\tilde{V}(S) = V(S)$ for all $S \subseteq [n]$; in particular $\tilde{V}([n]) = R_n^{\mathrm{ro}}$. Meanwhile, $\sum_i (X_i - R_n^{\mathrm{ro}})^+ \ge (\max_i X_i - R_n^{\mathrm{ro}})^+$ pointwise, so
  \[
    \tilde{D} = \sum_{i=1}^n c_i + \sum_{i=1}^n \E[(X_i - R_n^{\mathrm{ro}})^+] + \E[\min(\max_i X_i, R_n^{\mathrm{ro}})]
    \ge \sum_{i=1}^n c_i + \E[\max_i X_i] = 1.
  \]
  By minimality of $R_n^{\mathrm{ro}}$, $R_n^{\mathrm{ro}} = \tilde{V}([n]) \ge R_n^{\mathrm{ro}} \tilde{D}$, forcing $\tilde{D} = 1$. Thus the truncated instance achieves $R_n^{\mathrm{ro}}$ and satisfies \eqref{eq:Xi-bound}.

  For \eqref{eq:Cstar-bound}, refusing all ordinary values yields expected reward $C_*$ under the operational semantics of \cref{def:compact}, so $C_* \le V([n]) = R_n^{\mathrm{ro}}$. Conversely, \eqref{eq:Xi-bound} implies $\E[\max_i X_i] \le R_n^{\mathrm{ro}}$, hence $C_* = 1 - \E[\max_i X_i] \ge 1 - R_n^{\mathrm{ro}} \ge \frac{1}{4}$.
\end{proof}

\begin{remark}[Exact two-item competitive ratio $R_2^{\mathrm{ro}} = 3/4$]
  \label[remark]{rem:R2-exact}
  The upper bound $R_2^{\mathrm{ro}} \le 3/4$ in \cref{lem:truncation} is tight. Indeed, let $X, Y \ge 0$ be independent with $a := \E[X] \ge b := \E[Y] > 0$ (if $b = 0$, then $V^{\mathrm{ro}} = D = a$), and set $u := \E[\min(X, b)] = \int_0^b \Prob(X > t)\,dt$, $v := \E[\min(Y, a)] = \int_0^a \Prob(Y > t)\,dt$, and $w := \E[\min(X, Y)] = \int_0^\infty \Prob(X > t)\Prob(Y > t)\,dt$. Clearly $0 \le u, v \le b$, while $V^{\mathrm{ro}} = \frac{1}{2}(\E[\max(X, b)] + \E[\max(Y, a)]) = a + b - \frac{u + v}{2}$ and $D = a + b - w$. Because $t \mapsto \Prob(X > t)$ and $t \mapsto \Prob(Y > t)$ are nonincreasing on $[0, a]$, Chebyshev's integral inequality gives
  \[
    w \ge \int_0^a \Prob(X > t)\Prob(Y > t)\,dt
      \ge \frac{1}{a}\Bigl(\int_0^a \Prob(X > t)\,dt\Bigr)\Bigl(\int_0^a \Prob(Y > t)\,dt\Bigr)
      \ge \frac{uv}{a}.
  \]
  Hence $4 V^{\mathrm{ro}} - 3 D = a + b - 2u - 2v + 3w \ge a + b - 2u - 2v + \frac{3uv}{a}$. This expression is bilinear in $(u, v) \in [0, b]^2$, so its minimum is attained at one of the four vertices $(0, 0), (b, 0), (0, b), (b, b)$, where its values are $a + b > 0$, $a - b \ge 0$, $a - b \ge 0$, and $a - 3b + \frac{3b^2}{a} = \frac{1}{a}\bigl[(a - \frac{3}{2}b)^2 + \frac{3}{4}b^2\bigr] > 0$, respectively. Thus $V^{\mathrm{ro}} \ge \frac{3}{4} D$ for all two-item instances, proving $R_2^{\mathrm{ro}} = 3/4$.
\end{remark}

\begin{lemma}[Finite support]
  \label[lemma]{lem:finite-support}
  For every $n \ge 2$, there exists a normalized worst-case compactified $n$-item instance satisfying \eqref{eq:Xi-bound}--\eqref{eq:Cstar-bound} in which every $X_i$ is supported on at most $2^{n-1} + 1$ points in $[0, R_n^{\mathrm{ro}}]$.
\end{lemma}

\begin{proof}
  Start with the minimizer in \cref{lem:truncation}. Fix a label $i$ and hold all other distributions and all rare rewards fixed. The values $V(S\setminus i)$ for $S\ni i$ are unaffected by the choice of distribution for $X_i$. On $[0,R_n^{\mathrm{ro}}]$ define the $m\le 2^{n-1}$ distinct functions $f_\ell(x)=(x-V(S\setminus i))^+$ and put $g_i(x)=\E[\max(x,\max_{j\ne i}X_j)]$. Matching the expectations of the $f_\ell$ preserves every Bellman value by induction in \eqref{eq:bellman}. The offline objective is $C_*+\E[g_i(X_i)]$.

  The vector of expectations of $(f_1,\ldots,f_m,g_i)$ belongs to the convex hull of the image of this interval. Indeed, the image is compact by continuity, and its convex hull is compact by Carath\'eodory's theorem, so it contains the limit of finite averages approximating the expectation. The same theorem represents this vector by at most $m+2$ points. If there are $m+2$ positive weights $w_r$ at points $x_r$, choose a nonzero dependence
  \[
     \sum_r d_r(1,f_1(x_r),\ldots,f_m(x_r))=0
  \]
  and choose its sign so that $\sum_r d_rg_i(x_r)\ge0$. Since $\sum_r d_r=0$, there are both signs. Replacing $w_r$ by $w_r+\lambda d_r$ with $\lambda=\min_{d_r<0}w_r/(-d_r)$ removes at least one point, preserves the moments and normalization, and cannot decrease $D$. As $V([n])=R_n^{\mathrm{ro}}>0$ is unchanged, \cref{lem:compactification} forces $D=1$. Repeating for each label gives the claimed support bound.
\end{proof}

Next, we extract first-order optimality inequalities from a finite-support worst-case instance. Because finite-support distributions can have atoms coinciding with continuation thresholds $V(S \setminus \{j\})$, different optimal tie-breaking rules can yield different directional derivatives. To combine multiple perturbations simultaneously and preserve survival monotonicity, we restrict to subset-monotone tie-breaking policies before applying Sion's minimax theorem. Throughout \cref{lem:first-order} and \cref{prop:uniform-bounds}, for every $t \in [0, 1]$ we use the canonical regular conditional probability $\Prob_{\pi}(\cdot \mid U_i = t)$ obtained by fixing $U_i = t$ while generating all realizations $(X_j)_{j \in [n]}$ and all other arrival times $(U_j)_{j \ne i}$ independently from their original laws (so the endpoint $t = 1$ is unambiguously defined).

\begin{lemma}[Common monotone optimal strategy and first-order bounds]
  \label[lemma]{lem:first-order}
  Let $\mathcal{I} = \{(X_i, c_i)\}_{i=1}^n$ ($n \ge 2$) be a finite-support normalized worst-case instance from \cref{lem:finite-support}. Represent the uniform arrival order via i.i.d.\ forward arrival times $U_1, \dots, U_n \sim \Unif[0, 1]$ (smaller $U_j$ arrives earlier). There exists a randomized optimal strategy $\pi^*$ for $\mathcal{I}$ (implemented by drawing a deterministic optimal strategy before the run begins) such that, letting $I_i \in \{0, 1\}$ denote the indicator that $\pi^*$ has not stopped before item $i$ arrives and $S_i := \{j \in [n] \setminus \{i\} : U_j > U_i\}$ the remaining set after $i$, the following hold simultaneously:
  \begin{align}
    \Prob_{\pi^*}(\text{accepts a positive ordinary value}) &\le R_n^{\mathrm{ro}}\,\Prob\Bigl(\max_{1 \le i \le n} X_i > 0\Bigr) \le R_n^{\mathrm{ro}},
      \label{eq:accept-pos}\\
    \E_{\pi^*}\bigl[I_i (x - V(S_i))^+\bigr] &\le R_n^{\mathrm{ro}}\,\E\Bigl[\Bigl(x - \max_{j \ne i} X_j\Bigr)^+\Bigr]
      \quad (\forall i \in [n],\; \forall x \in \supp(X_i)),
      \label{eq:mass-zero}\\
    \Prob_{\pi^*}(I_i = 1 \mid U_i = t) &\ge \alpha := \frac{1}{4}
      \qquad (\forall t \in [0, 1],\; \forall i \text{ with } \supp(X_i) \ne \{0\}).
      \label{eq:survival-lb}
  \end{align}
\end{lemma}

\begin{proof}
  Index the finite positive support of each $X_j$ as $\supp(X_j) \setminus \{0\} = \{x_{j, 1}, \dots, x_{j, m_j}\}$. Represent a deterministic policy for $\mathcal{I}$ as a finite decision table indexed by $(j, r, S)$ ($j \in [n]$, $r \in \{1, \dots, m_j\}$, $S \subseteq [n] \setminus \{j\}$) specifying whether to accept or reject the $r$-th positive support point of $X_j$ when remaining set $S$ follows $j$, together with the rule that any realization $X_j = 0$ is rejected whenever $V(S) > 0$ (and also rejected on the tie $0 = V(S)$). Let $\Pi^*$ be the finite set of deterministic policies optimal in every Bellman state for $\mathcal{I}$ (which agree on strict inequalities $x_{j, r} > V(S)$ and $x_{j, r} < V(S)$, differing only on ties $x_{j, r} = V(S)$), and let $\Pi^*_{\mathrm{mon}} \subseteq \Pi^*$ be those whose decision table is \emph{subset-monotone}: if $\pi$ rejects $(j, r)$ at remaining set $S$, then $\pi$ also rejects $(j, r)$ at every superset $S' \supseteq S$.

  Let $\mathcal{P} := \{(i, x) : i \in [n],\; x \in \supp(X_i) \setminus \{0\}\}$ (finite), and let $\Delta_{\mathrm{sim}}$ be the compact simplex of nonnegative weight vectors $\mathbf{w} = (w_0, (w_{i,x})_{(i,x) \in \mathcal{P}})$ summing to $1$. For small $\varepsilon > 0$ (smaller than $\min_{(i,x) \in \mathcal{P}} x$ and smaller than all positive gaps $|x - V(S \setminus \{j\})|$) and any $\mathbf{w} \in \Delta_{\mathrm{sim}}$, construct the perturbed instance $\mathcal{I}(\varepsilon; \mathbf{w})$ by: (i) shifting each positive support point $x_{j, r}$ down to $x_{j, r}(\varepsilon) := x_{j, r} - w_0 \varepsilon > 0$, and (ii) moving fraction $w_{i,x}\varepsilon$ of the point mass $p_i(x) := \Prob(X_i = x)$ at each $(i,x) \in \mathcal{P}$ down to $0$.

  For every fixed $\mathbf{w} \in \Delta_{\mathrm{sim}}$ and small $\varepsilon > 0$, let $\pi_{\mathrm{rej}}(\varepsilon; \mathbf{w})$ be the unique statewise optimal decision table for $\mathcal{I}(\varepsilon; \mathbf{w})$ that rejects all ties (including every zero realization, even if $V_{\varepsilon, \mathbf{w}}(S) = 0$), viewed via its decision table on the common index set $\{(j, r, S)\}$. Because $V_{\varepsilon,\mathbf{w}}(S)$ is nondecreasing in $S$, $\pi_{\mathrm{rej}}(\varepsilon; \mathbf{w})$ is subset-monotone for every $\varepsilon > 0$. Since the space of decision tables is finite, along a subsequence $\varepsilon_k \downarrow 0$ the table of $\pi_{\mathrm{rej}}(\varepsilon_k; \mathbf{w})$ is constantly equal to a single table $\pi_0$. By continuity $V_{\varepsilon_k, \mathbf{w}}(S) \to V(S)$ and $x_{j, r}(\varepsilon_k) \to x_{j, r}$, every strict inequality $x_{j, r} > V(S)$ or $x_{j, r} < V(S)$ persists for all sufficiently large $k$, so $\pi_0$ makes the optimal action on all strict inequalities and inherits subset-monotonicity; hence $\pi_0 \in \Pi^*_{\mathrm{mon}}$. By minimality of $R_n^{\mathrm{ro}}$, $V(\mathcal{I}(\varepsilon_k; \mathbf{w})) - R_n^{\mathrm{ro}} D(\mathcal{I}(\varepsilon_k; \mathbf{w})) \ge 0 = V(\mathcal{I}) - R_n^{\mathrm{ro}} D(\mathcal{I})$. Dividing by $\varepsilon_k$ and letting $k \to \infty$ (cross-terms between $w_0\varepsilon$ and $w_{i,x}\varepsilon$ are $O(\varepsilon^2)$) gives
  \begin{align*}
    \Phi(\pi_0, \mathbf{w})
    &:= w_0 \Bigl(R_n^{\mathrm{ro}} \Prob\bigl(\max_j X_j > 0\bigr)
        - \Prob_{\pi_0}(\text{accepts positive ord.\ value})\Bigr)\\
    &\quad + \sum_{(i,x)\in\mathcal{P}} w_{i,x} p_i(x)
        \Bigl(R_n^{\mathrm{ro}} \E\bigl[(x - \max_{j \ne i} X_j)^+\bigr]
        - \E_{\pi_0}\bigl[I_i(x - V(S_i))^+\bigr]\Bigr)
    \ge 0.
  \end{align*}
  (Note that for any $\pi \in \Pi^*$, the continuation value at $S_i$ is always $V(S_i)$, and at a tie $x = V(S_i)$ we have $(x - V(S_i))^+ = 0$.) Identify $\conv(\Pi^*_{\mathrm{mon}})$ with the compact convex set of pre-run probability distributions over $\Pi^*_{\mathrm{mon}}$ (drawing one deterministic $\pi \in \Pi^*_{\mathrm{mon}}$ independently before the run begins). The bilinear functional $\Phi(\pi, \mathbf{w})$ is affine in $\pi \in \conv(\Pi^*_{\mathrm{mon}})$ and linear in $\mathbf{w} \in \Delta_{\mathrm{sim}}$. By Sion's minimax theorem~\cite{sion1958general},
  \[
    \max_{\pi \in \conv(\Pi^*_{\mathrm{mon}})} \min_{\mathbf{w} \in \Delta_{\mathrm{sim}}} \Phi(\pi, \mathbf{w})
    = \min_{\mathbf{w} \in \Delta_{\mathrm{sim}}} \max_{\pi \in \conv(\Pi^*_{\mathrm{mon}})} \Phi(\pi, \mathbf{w}) \ge 0.
  \]
  Let $\pi^* \in \conv(\Pi^*_{\mathrm{mon}})$ achieve the outer maximum. Evaluating $\Phi(\pi^*, \mathbf{w}) \ge 0$ at the extreme points of $\Delta_{\mathrm{sim}}$ immediately yields \eqref{eq:accept-pos} and \eqref{eq:mass-zero} (for $x = 0$, \eqref{eq:mass-zero} is trivial since $(0 - V(S_i))^+ = 0$).

  Finally, we prove \eqref{eq:survival-lb}. Fix $i \in [n]$ with $\supp(X_i) \ne \{0\}$ (so $\E[X_i] > 0$) and any deterministic $\pi \in \Pi^*_{\mathrm{mon}}$. Fix all other pairs $\{(U_j, X_j)\}_{j \ne i}$, and let $S_j(t) := \{k \in [n] \setminus \{j\} : U_k > U_j\}$ when $U_i$ is set to $t \in [0, 1]$. As $t$ increases, for every $j \ne i$ with $U_j < t$ the set $S_j(t)$ still contains $i$ and is unchanged, while the set of items arriving before $i$ grows; thus $I_i^\pi(t)$ is pointwise nonincreasing in $t$, so $\Prob_\pi(I_i^\pi = 1 \mid U_i = t) \ge \Prob_\pi(I_i^\pi = 1 \mid U_i = 1)$. Moreover, for every $u \in [0, 1]$ and $j \ne i$, we have $S_j(u) \subseteq S_j(1)$, and $i \in S_j(1)$ gives $V(S_j(1)) \ge \E[X_i] > 0$, so under $U_i = 1$ the policy $\pi$ strictly rejects every zero realization $X_j = 0$ ($j \ne i$). On the event $E^\pi := \{\pi \text{ never accepts a positive ordinary value on } [0, 1]\}$ (evaluated at the original random $U_i$), note that $\pi$ cannot have stopped early by accepting a zero realization $X_k = 0$ prior to any item $j \ne i$ with $X_j > 0$: indeed, if $X_j > 0$ then $\E[X_j] > 0$, so at the earlier arrival of $k$ we had $j \in S_k(U_i)$ and hence $V(S_k(U_i)) \ge \E[X_j] > 0 = X_k$, forcing $\pi$ to reject $X_k = 0$. Therefore, on $E^\pi$, every $j \ne i$ with $X_j > 0$ was actually reached and rejected at $S_j(U_i)$, and by subset-monotonicity of $\pi \in \Pi^*_{\mathrm{mon}}$ is also rejected at $S_j(1) \supseteq S_j(U_i)$. Thus $I_i^\pi(1) \ge \ind_{E^\pi}$ pointwise. Letting $E$ denote the event that the pre-run randomized policy $\pi^* \in \conv(\Pi^*_{\mathrm{mon}})$ never accepts a positive ordinary value, taking expectations and averaging over the mixing distribution of $\pi^*$ yields, via \eqref{eq:accept-pos} and \cref{lem:truncation},
  \begin{align*}
    \Prob_{\pi^*}(I_i = 1 \mid U_i = t)
    &\ge \Prob_{\pi^*}(I_i = 1 \mid U_i = 1)
     \ge \Prob_{\pi^*}(E)\\
    &= 1 - \Prob_{\pi^*}(\text{accepts positive ord.\ value})
     \ge 1 - R_n^{\mathrm{ro}} \ge \frac{1}{4}. \qedhere
  \end{align*}
\end{proof}

\begin{proposition}[Uniform tail, expectation, and square-root moment bounds]
  \label[proposition]{prop:uniform-bounds}
  There exist universal constants $K, K' > 0$ (independent of $n$) such that every finite-support normalized worst-case $n$-item instance $\{(X_i, c_i)\}_{i=1}^n$ ($n \ge 2$) from \cref{lem:finite-support} satisfies, with $M_{\mathrm{tot}} := C_* + \sum_{j=1}^n \E[X_j]$ and $H(x) := \sum_{j=1}^n \Prob(X_j > x)$,
  \begin{align}
    \sum_{j=1}^n \Prob(X_j \ge x) &\le 1 + \log\frac{2 M_{\mathrm{tot}}}{\alpha^2 x}
      \qquad (0 < x \le 1,\;\; \alpha = 1/4), \label{eq:tail-M}\\
    M_{\mathrm{tot}} \le K, \qquad H(x) &\le K + \log\frac{1}{x} \qquad (0 < x \le 1), \label{eq:H-bound}\\
    \sum_{i=1}^n \E[\sqrt{X_i}] &\le K'. \label{eq:sqrt-bound}
  \end{align}
\end{proposition}

\begin{proof}
  Let $\pi^*$ be as in \cref{lem:first-order}. First fix $i \in [n]$ and $x \in \supp(X_i) \cap (0, 1]$ (note $M_{\mathrm{tot}} \ge D = 1$ and $x \le R_n^{\mathrm{ro}} \le 3/4$). For any $I_i \in \{0, 1\}$ and $V \ge 0$, the pointwise inequality $I_i (x - V)^+ \ge I_i x - V$ holds without any independence assumption. Conditioning on $U_i = 1 - s$ (so remaining time is $\bar{U}_i = s \in [0, 1]$), each $j \ne i$ belongs to $S_i$ independently with probability $s$, whence $\E[V(S_i) \mid U_i = 1 - s] \le \E[\sum_{j \in S_i} (c_j + \E[X_j]) \mid U_i = 1 - s] \le s M_{\mathrm{tot}}$. Combining this with \eqref{eq:survival-lb} and nonnegativity gives
  \[
    \E_{\pi^*}\bigl[I_i (x - V(S_i))^+ \mid U_i = 1 - s\bigr] \ge (\alpha x - s M_{\mathrm{tot}})_+.
  \]
  Since $\alpha x / M_{\mathrm{tot}} < 1$, integrating over $s \in [0, 1]$ gives $\E_{\pi^*}[I_i (x - V(S_i))^+] \ge \int_0^{\alpha x/M_{\mathrm{tot}}} (\alpha x - s M_{\mathrm{tot}})\,ds = \frac{\alpha^2 x^2}{2 M_{\mathrm{tot}}}$. Comparing with the right-hand side of \eqref{eq:mass-zero}, which is bounded by $R_n^{\mathrm{ro}} x\,\Prob(\max_{j \ne i} X_j < x) \le x \prod_{j \ne i}(1 - \Prob(X_j \ge x)) \le x \exp(-\sum_{j \ne i} \Prob(X_j \ge x))$, and dividing by $x > 0$ yields
  \[
    \sum_{j \ne i} \Prob(X_j \ge x) \le \log\frac{2 M_{\mathrm{tot}}}{\alpha^2 x}.
  \]
  Adding $\Prob(X_i \ge x) \le 1$ gives \eqref{eq:tail-M} for $x \in \supp(X_i) \cap (0, 1]$. For an arbitrary $x \in (0, 1]$, if $\sum_j \Prob(X_j \ge x) = 0$ then \eqref{eq:tail-M} is trivial (as $2 M_{\mathrm{tot}}/(\alpha^2 x) \ge 32 > 1$); otherwise let $x^* := \min \bigcup_{j=1}^n (\supp(X_j) \cap [x, \infty))$. Then $x^* \ge x$, $x^* \in \supp(X_i)$ for some $i$, and $\Prob(X_j \ge x) = \Prob(X_j \ge x^*)$ for every $j \in [n]$, so applying the support-point bound at $x^*$ gives \eqref{eq:tail-M} for all $x \in (0, 1]$.

  To bootstrap $M_{\mathrm{tot}} \le K$, integrate $H(x) \le \sum_j \Prob(X_j \ge x)$ over $(0, 3/4]$ using \eqref{eq:Xi-bound}:
  \[
    M_{\mathrm{tot}} = C_* + \int_0^{3/4} H(x)\,dx
    \le \frac{3}{4} + \int_0^{3/4} \left(1 + \log\frac{2}{\alpha^2} + \log M_{\mathrm{tot}} + \log\frac{1}{x}\right) dx
    = \frac{3}{4}\log M_{\mathrm{tot}} + C_0(\alpha),
  \]
  where $C_0(\alpha) := \frac{3}{4}(3 + \log(2/\alpha^2) - \log(3/4))$ is an explicit constant. Using $\log M_{\mathrm{tot}} \le \frac{1}{3} M_{\mathrm{tot}} + \log 3 - 1$ yields $M_{\mathrm{tot}} \le K_0(\alpha)$ uniformly in $n$. Setting $K := \max\{K_0(\alpha),\, 1 + \log(2 K_0(\alpha)/\alpha^2)\}$ gives \eqref{eq:H-bound}. Finally, substituting $u = \sqrt{x}$ yields
  \[
    \sum_{i=1}^n \E[\sqrt{X_i}] = \int_0^{R_n^{\mathrm{ro}}} \frac{H(x)}{2\sqrt{x}}\,dx
    \le \int_0^1 \frac{K + \log(1/x)}{2\sqrt{x}}\,dx
    = \int_0^1 (K + 2\log(1/u))\,du = K + 2 =: K'. \qedhere
  \]
\end{proof}

%==============================================================================
\section{The upper bound for random order}
\label{sec:upper}
%==============================================================================

In this section we prove \cref{thm:upper}. Fix arbitrary integers $m > n \ge 2$, and let $\mathcal{I} = \{(X_i, c_i)\}_{i=1}^m$ be a finite-support normalized worst-case $m$-item instance ($D_{\mathrm{orig}} = 1$, $V_{\mathrm{orig}} = R_m^{\mathrm{ro}}$) satisfying \cref{lem:truncation,prop:uniform-bounds} with the universal constants $K, K'$.

%------------------------------------------------------------------------------
\subsection{Heavy--Light Decomposition and I.I.D.\ Compression}
\label{sec:compression}
%------------------------------------------------------------------------------

For each $i \in [m]$, let $m_i := \E[\sqrt{X_i}]$ and $\bar{F}_i(x) := \Prob(X_i > x)$ (using $\bar{F}_i$ for tail probabilities to avoid conflict with the point-mass notation $p_i(x)$ in \cref{sec:prelim}). Because $u \mapsto \bar{F}_i(u)$ is nonincreasing, Markov's inequality gives $\bar{F}_i(x) = \Prob(\sqrt{X_i} > \sqrt{x}) \le m_i / \sqrt{x}$, whence
\begin{equation}
  \label{eq:L2-sqrt}
  \int_0^\infty \bar{F}_i(x)^2\,dx \le m_i \int_0^\infty \frac{\bar{F}_i(x)}{\sqrt{x}}\,dx
  = 2 m_i \int_0^\infty \frac{\bar{F}_i(x)}{2\sqrt{x}}\,dx = 2 m_i^2.
\end{equation}
Partition $[m] = A \cup B$ into a \emph{heavy set} $B$ and a \emph{light set} $A$ by
\[
  B := \Bigl\{i \in [m] : m_i > \frac{2K'}{n}\Bigr\},
  \qquad
  A := [m] \setminus B = \Bigl\{i \in [m] : m_i \le \frac{2K'}{n}\Bigr\}.
\]
By \eqref{eq:sqrt-bound}, $|B| < \frac{K'}{2K'/n} = \frac{n}{2}$, so $|B| \le \lfloor n/2 \rfloor$ and
\[
  L := n - |B| \ge \frac{n}{2}, \qquad \delta := \frac{1}{L} \le \frac{2}{n}.
\]
Set $H_A(x) := \sum_{i \in A} \bar{F}_i(x)$ and $c_A := \sum_{i \in A} c_i$. Define an i.i.d.\ compressed distribution $Y$ on $[0, R_m^{\mathrm{ro}}]$ by
\begin{equation}
  \label{eq:Y-def}
  \Prob(Y > x) := \min\Bigl\{1,\, \frac{H_A(x)}{L}\Bigr\} \qquad (x \ge 0).
\end{equation}
The \emph{compressed $n$-item instance} $\mathcal{I}_{\mathrm{comp}}$ retains the heavy items $\{(X_j, c_j)\}_{j \in B}$ unchanged and replaces $A$ by $L$ i.i.d.\ copies of $(Y, c_A/L)$. Let $W_{L, B}$ and $D_{\mathrm{comp}}$ denote its optimal online value and offline expectation. Because $\mathcal{I}_{\mathrm{comp}}$ has $|B| + L = n$ items,
\begin{equation}
  \label{eq:Pn-comp}
  R_n^{\mathrm{ro}}\, D_{\mathrm{comp}} \le W_{L, B}.
\end{equation}

\begin{lemma}[Offline compression loss]
  \label[lemma]{lem:D-comp}
  The compressed instance satisfies
  \begin{equation}
    \label{eq:D-comp}
    D_{\mathrm{comp}} \ge 1 - \frac{2(K')^2}{n}.
  \end{equation}
\end{lemma}

\begin{proof}
  Both $\mathcal{I}$ and $\mathcal{I}_{\mathrm{comp}}$ have total rare mass $C_*$, so
  \[
    1 - D_{\mathrm{comp}}
    = D_{\mathrm{orig}} - D_{\mathrm{comp}}
    = \int_0^{R_m^{\mathrm{ro}}} \Bigl(\prod_{j \in B}(1 - \bar{F}_j(x))\Bigr)
      \left[\Bigl(1 - \min\Bigl\{1, \frac{H_A(x)}{L}\Bigr\}\Bigr)^L - \prod_{i \in A}(1 - \bar{F}_i(x))\right] dx.
  \]
  If $H_A(x) \ge L$, the bracketed term is $-\prod_{i \in A}(1 - \bar{F}_i(x)) \le 0$. If $H_A(x) < L$, then $(1 - H_A(x)/L)^L \le e^{-H_A(x)} = \prod_{i \in A} e^{-\bar{F}_i(x)}$. Since $0 \le 1 - u \le e^{-u} \le 1$ and $e^{-u} - (1 - u) \le \frac{1}{2} u^2$ for all $u \in [0, 1]$, telescoping gives
  \[
    \prod_{i \in A} e^{-\bar{F}_i(x)} - \prod_{i \in A}(1 - \bar{F}_i(x))
    \le \sum_{i \in A}\bigl(e^{-\bar{F}_i(x)} - (1 - \bar{F}_i(x))\bigr)
    \le \frac{1}{2} \sum_{i \in A} \bar{F}_i(x)^2.
  \]
  Integrating over $x \in [0, R_m^{\mathrm{ro}}]$ and applying \eqref{eq:L2-sqrt}, $m_i \le 2K'/n$ for $i \in A$, and \eqref{eq:sqrt-bound} yields
  \[
    1 - D_{\mathrm{comp}} \le \frac{1}{2} \sum_{i \in A} \int_0^\infty \bar{F}_i(x)^2\,dx
    \le \sum_{i \in A} m_i^2
    \le \frac{2K'}{n} \sum_{i \in A} m_i
    \le \frac{2(K')^2}{n}. \qedhere
  \]
\end{proof}

%------------------------------------------------------------------------------
\subsection{Hybrid Poisson Intermediate Model}
\label{sec:poisson}
%------------------------------------------------------------------------------

To relate $W_{L, B}$ to $V_{\mathrm{orig}} = R_m^{\mathrm{ro}}$, we introduce a hybrid continuous-time model on remaining time $t \in [0, 1]$ with a visible remaining-time clock and visible item identities: each heavy item $j \in B$ arrives once at an independent $\Unif[0, 1]$ remaining time, while each light item $i \in A$ generates an independent rate-$1$ Poisson arrival stream whose arrivals each carry an independent fresh draw of $X_i$ and automatically award the scalar rare reward $c_i$ prior to the accept/reject decision on $X_i$ (following the operational semantics of \cref{def:compact}). Conditional on the set $S \subseteq B$ of unarrived heavy items at remaining time $t \in (0, 1]$, their remaining arrival times are i.i.d.\ $\Unif[0, t]$. Define the aggregate light-item Bellman increment
\begin{equation}
  \label{eq:g-def}
  g(v) := \sum_{i \in A} \bigl(F_i(v) - v\bigr) = c_A + \int_v^\infty H_A(x)\,dx \qquad (v \in \R).
\end{equation}
Notice that $g(0) \le M_{\mathrm{tot}} \le K$, its right derivative satisfies $g'_+(v) = -H_A(v) \le 0$ (ordinary derivative wherever no $X_i$, $i \in A$, has an atom at $v$), and its distributional second derivative is the measure $g'' = \sum_{i \in A} \mu_i \ge 0$ with $\int_{[0, \infty)} x\,g''(dx) = \sum_{i \in A} \E[X_i]$. Let $v_S(t)$ denote the optimal online value in this hybrid model at remaining time $t \in (0, 1]$ with unarrived heavy subset $S \subseteq B$, and set $v_S(0) := V_{\mathrm{only}\,B}(S)$ (the pure heavy-set Bellman value from \eqref{eq:bellman}, with $v_\emptyset(0) = 0$). 
For $p=|S|$ and $\ell=|A|$, the probability of seeing no arrival as remaining time decreases from $t$ to $s$ is $(s/t)^p e^{-\ell(t-s)}$. Conditioning on the first arrival gives, for $t>0$,
\[
 e^{\ell t}t^p v_S(t)=\int_0^t e^{\ell s}
 \left[s^p\sum_{i\in A}F_i(v_S(s))
       +s^{p-1}\sum_{j\in S}F_j(v_{S\setminus j}(s))\right]\,ds .
\]
We omit the second term for $p=0$. Each light label has intensity one and leaves the heavy set unchanged. Each heavy label has intensity $1/s$ and leaves the set upon arrival. The values are bounded by the expected sum of all payments and marks. The integral therefore gives continuity for $t>0$, and differentiation gives
\begin{equation}
  \label{eq:poisson-ode}
  v_S'(t) = g\bigl(v_S(t)\bigr) + \frac{1}{t}\sum_{j \in S} \Bigl[F_j\bigl(v_{S \setminus j}(t)\bigr) - v_S(t)\Bigr] \qquad (t \in (0, 1]).
\end{equation}
Multiplying \eqref{eq:poisson-ode} by the integrating factor $t^{|S|}$, integrating over $[\varepsilon, t]$, letting $\varepsilon \downarrow 0$ (using $t^{|S|} v_S(t) \to 0$ for $S \ne \emptyset$ and $v_\emptyset(t) \to 0$), and substituting $s = tr$ gives the equivalent integral representation
\begin{equation}
  \label{eq:poisson-int}
  v_S(t) = \int_0^1 \left[t r^{|S|} g\bigl(v_S(tr)\bigr) + r^{|S|-1} \sum_{j \in S} F_j\bigl(v_{S \setminus j}(tr)\bigr)\right] dr \qquad (t \in [0, 1]).
\end{equation}
For $S=\emptyset$ the sum term in \eqref{eq:poisson-int} is zero. The first part of \cref{lem:vS-props} gives continuity at zero without differentiating the integral. For $S\ne\emptyset$ the heavy-only Bellman recursion fixes
\[
   v_S(0)=|S|^{-1}\sum_{j\in S}F_j(v_{S\setminus j}(0)).
\]
The sum in \eqref{eq:poisson-ode} therefore vanishes at zero and is $O(t)$ by Lipschitz continuity. We prove the needed endpoint regularity for the smoothed problem in \cref{sec:curvature}.

\begin{lemma}[Slope bounds and sublinearity]
  \label[lemma]{lem:vS-props}
  For every hybrid Poisson instance (original or smoothly mollified as in \cref{sec:curvature}), every $S \subseteq B$, and every $t \in (0, 1]$, the value function $v_S$ is $g(0)$-Lipschitz and nondecreasing on $[0, 1]$, with
  \begin{equation}
    \label{eq:vS-bounds}
    0 \le v_S'(t) \le g(0),
  \end{equation}
  and for smooth $g,F_j$ and $v_S\in C^2([0,1])$ for all $S$ (as established in \cref{sec:curvature}),
  \begin{equation}
    \label{eq:vS-sublin}
    t v_S'(t) \le v_S(t) \qquad (\forall t \in [0, 1]).
  \end{equation}
\end{lemma}

\begin{proof}
  Fix $t \ge 0$ and $\Delta t > 0$. Rescale the remaining-time horizons $[0, t]$ and $[0, t + \Delta t]$ onto the common unit interval $[0, 1]$: in both models, the heavy items in $S$ arrive at i.i.d.\ $\Unif[0, 1]$ remaining times, while each light item $i \in A$ generates an independent Poisson arrival stream of rate $t$ in the first model and of rate $t + \Delta t$ in the second. Decomposing the rate-$(t + \Delta t)$ stream into an independent rate-$t$ stream plus an independent rate-$\Delta t$ stream, ignoring the extra rate-$\Delta t$ stream yields $v_S(t + \Delta t) \ge v_S(t)$, whereas its total expected reward (summing over all arrivals in the extra stream) is at most $\Delta t\,g(0)$, yielding $0 \le v_S(t + \Delta t) - v_S(t) \le g(0)\Delta t$. Hence $v_S$ is nondecreasing and $g(0)$-Lipschitz on $[0, 1]$, giving \eqref{eq:vS-bounds} on $(0, 1]$.

  To prove \eqref{eq:vS-sublin} under smooth mollification, differentiate \eqref{eq:poisson-int} in $t$, multiply by $t$, and subtract from \eqref{eq:poisson-int}; the $t r^{|S|} g(v_S(tr))$ term cancels identically:
  \begin{multline*}
    v_S(t) - t v_S'(t)
    = \int_0^1 \biggl[-t^2 r^{|S|+1} g'\bigl(v_S(tr)\bigr) v_S'(tr)\\
      + r^{|S|-1}\sum_{j \in S}\Bigl(F_j\bigl(v_{S \setminus j}(tr)\bigr)
      - (tr) F_j'\bigl(v_{S \setminus j}(tr)\bigr) v_{S \setminus j}'(tr)\Bigr)\biggr] dr.
  \end{multline*}
  The first integrand term is nonnegative because $g' \le 0$ and $v_S' \ge 0$. Inducting on $|S|$ (with $S = \emptyset$ already settled since the sum over $S$ is empty), the induction hypothesis $(tr) v_{S \setminus j}'(tr) \le v_{S \setminus j}(tr)$, $F_j' \ge 0$, and $F_j(v) - v F_j'(v) = c_j + \E[X_j \ind_{\{X_j > v\}}] \ge 0$ imply every summand is nonnegative. Thus $t v_S'(t) \le v_S(t)$ for all $t \in [0, 1]$.
\end{proof}

\begin{lemma}[Poissonization does not increase optimal online value]
  \label[lemma]{lem:poisson-lb}
  The original $m$-item instance and the hybrid Poisson model satisfy
  \begin{equation}
    \label{eq:Vorig-ge-vB}
    V_{\mathrm{orig}} \ge v_B(1).
  \end{equation}
\end{lemma}

\begin{proof}
  Embed the original $m$-item compactified instance in continuous remaining time $t \in [0, 1]$ by assigning independent remaining arrival times $\bar{U}_k \sim \Unif[0, 1]$ to all $k \in A \cup B$ (larger $\bar{U}_k$ arrives earlier, with forward arrival time $U_k := 1 - \bar{U}_k$); privately generating $m$ sorted uniform timestamps does not change $V_{\mathrm{orig}}$. At remaining time $t \in [0, 1]$, define the pre-arrival and post-arrival unarrived heavy and light subsets by
  \[
    S^{\mathrm{pre}}(t) := \{j \in B : \bar{U}_j \le t\}, \qquad
    S^{\mathrm{post}}(t) := \{j \in B : \bar{U}_j < t\},
  \]
  \[
    R^{\mathrm{pre}}(t) := \{i \in A : \bar{U}_i \le t\}, \qquad
    R^{\mathrm{post}}(t) := \{i \in A : \bar{U}_i < t\}.
  \]
  Almost surely all $\bar{U}_k$ are distinct, so at an arrival time $t = \bar{U}_j$ of a heavy item $j \in B$ we have $j \in S^{\mathrm{pre}}(t)$ and $S^{\mathrm{post}}(t) = S^{\mathrm{pre}}(t) \setminus \{j\}$, whereas at an arrival time $t = \bar{U}_i$ of a light item $i \in A$ we have $S^{\mathrm{post}}(t) = S^{\mathrm{pre}}(t)$.

  Execute the hybrid-Poisson threshold policy $\pi^{\mathrm{Pois}}$ in the original compactified instance: whenever $\pi^{\mathrm{Pois}}$ has not yet stopped and encounters an item $k \in A \cup B$ at remaining time $t = \bar{U}_k$, it automatically collects the rare reward $c_k$ (per \cref{def:compact}) and accepts the ordinary realization $X_k$ if $X_k > v_{S^{\mathrm{post}}(t)}(t)$. Crucially, these acceptance thresholds depend only on $(t, S^{\mathrm{post}}(t))$ and never on the remaining light set $R^{\mathrm{pre}}(t)$ or $R^{\mathrm{post}}(t)$.

  Let $(\mathcal{F}_u)_{u \in [0, 1]}$ be the natural forward filtration generated by the arrival times, identities, and ordinary realizations of all items arriving in forward time $[0, u]$ (remaining time $[1 - u, 1]$). Let $\tau \in [0, 1] \cup \{\infty\}$ be the forward stopping time at which $\pi^{\mathrm{Pois}}$ accepts an ordinary value ($\tau := \infty$ if it never accepts an ordinary value), let $X_{\mathrm{acc}}$ denote the accepted ordinary value on $\{\tau \le 1\}$ (and $0$ on $\{\tau = \infty\}$), and let
  \[
    A(u) := \sum_{k \in A \cup B} c_k \ind_{\{U_k \le u \wedge \tau\}} \qquad (u \in [0, 1])
  \]
  be the cumulative rare reward accrued up to forward time $u$ (frozen once $\pi^{\mathrm{Pois}}$ stops). Define the $\mathcal{F}_u$-adapted value process
  \[
    \mathcal{M}(u) := A(u) + v_{S^{\mathrm{post}}(1-u)}(1-u)\,\ind_{\{u < \tau\}} + X_{\mathrm{acc}}\,\ind_{\{u \ge \tau\}} \qquad (u \in [0, 1]).
  \]
  Almost surely no item arrives at $u = 0$, so $\mathcal{M}(0) = v_B(1)$. At $u = 1$, $S^{\mathrm{post}}(0) = \emptyset$ and $v_\emptyset(0) = 0$, so $\mathcal{M}(1) = A(1) + X_{\mathrm{acc}}\ind_{\{\tau \le 1\}}$ is the exact pathwise reward of $\pi^{\mathrm{Pois}}$ in the original compactified instance, giving $\E[\mathcal{M}(1)] = V_{\mathrm{orig}}(\pi^{\mathrm{Pois}}) \le V_{\mathrm{orig}}$.

  For forward time $u<1$ put $t=1-u$, $S=S^{\mathrm{pre}}(t)$ and $R=R^{\mathrm{pre}}(t)$. The predictable indicator of being active just before $u$ is $\ind_{\{u\le\tau\}}$. In particular, it includes the jump at which the gambler stops. Given the history $\mathcal F_{u-}$ just before $u$, each label still present has arrival intensity $1/t$ and an independent mark with its original distribution. Indeed, its forward time conditional on survival to $u$ is uniform on $[u,1]$. Between arrivals the active process has drift $-v'_S(t)$ per unit forward time.

  At a heavy arrival $j\in S$ the new heavy set is $S\setminus j$. At a light arrival $i\in R$ the new light set is $R\setminus i$ and the heavy set stays $S$. Thus, including the automatic rare reward, the expected jumps given the pre-arrival history and the arriving identity while active are
  \[
    \begin{aligned}
      j\in S:\quad &c_j+\E[\max(X_j,v_{S\setminus j}(t))]-v_S(t)
         =F_j(v_{S\setminus j}(t))-v_S(t),\\
      i\in R:\quad &c_i+\E[\max(X_i,v_S(t))]-v_S(t)
         =F_i(v_S(t))-v_S(t).
    \end{aligned}
  \]
  Write $D_i(t)=F_i(v_S(t))-v_S(t)$ for $i\in A$. Compensating the jumps and integrating the continuous drift gives
  \begin{align*}
    &\E[\mathcal M(1)-\mathcal M(0)]\\
    &\quad=\int_0^1\E\left[\ind_{\{u\le\tau\}}
       \left(-v'_S(t)+\frac1t\sum_{j\in S}
          [F_j(v_{S\setminus j}(t))-v_S(t)]
          +\frac1t\sum_{i\in R}D_i(t)\right)\right]du.
  \end{align*}
  For example, one can first compensate up to $1-\varepsilon$. The drift is bounded by \cref{lem:vS-props}, the marks and continuation values are bounded for this fixed truncated instance, and each label has expected integrated intensity $\int_0^1\Prob(U_k\ge u)/(1-u)\,du=1$. These bounds justify passage to the endpoint. By \eqref{eq:poisson-ode}, the first two terms in parentheses sum to $-g(v_S(t))=-\sum_{i\in A}D_i(t)$. As $u$ runs from $0$ to $1$, $t$ runs from $1$ to $0$, so $du=-dt$ and reversing the limits yields
  \begin{equation}
    \label{eq:light-compensation}
    \E[\mathcal M(1)-\mathcal M(0)]
    =\int_0^1\sum_{i\in A}\E\left[\ind_{\{1-t\le\tau\}}
        \left(\frac{\ind_{\{i\in R\}}}{t}-1\right)D_i(t)\right]dt.
  \end{equation}
  Fix $0<t\le1$ and $i\in A$. Given $\mathcal G_{-i}=\sigma((\bar U_k,X_k):k\ne i)$, the heavy set $S$ and $D_i(t)\ge0$ are fixed. Let $\tau_{-i}$ be the stopping time obtained by skipping $i$ with the same thresholds and all other timestamps unchanged. On $\{i\in R\}=\{\bar U_i\le t\}$ the two runs agree strictly before $1-t$. Otherwise the light arrival can only stop the original run earlier, since its rejection leaves all later thresholds unchanged. Thus
  \[
    \E[\ind_{\{1-t\le\tau\}}\ind_{\{i\in R\}}\mid\mathcal G_{-i}]
      =t\,\ind_{\{1-t\le\tau_{-i}\}}
      \ge t\,\E[\ind_{\{1-t\le\tau\}}\mid\mathcal G_{-i}].
  \]
  Multiplying by $D_i(t)/t$ and averaging proves nonnegativity of every summand in \eqref{eq:light-compensation}. Hence $V_{\mathrm{orig}}\ge\E[\mathcal M(1)]\ge v_B(1)$.
\end{proof}

%------------------------------------------------------------------------------
\subsection{Discrete-to-Poisson Comparison Along a Single Random Path}
\label{sec:discrete-to-poisson}
%------------------------------------------------------------------------------

In the compressed instance $\mathcal{I}_{\mathrm{comp}}$, let $W_{k, S}$ denote the optimal online value when $k \in \{0, 1, \dots, L\}$ i.i.d.\ copies of $(Y, c_A/L)$ and the heavy subset $S \subseteq B$ remain. Set $t_k := k\delta = k/L$. Because $F_Y(v) = v + \delta c_A + \int_v^\infty \min\{1, \delta H_A(x)\}\,dx \le v + \delta g(v)$, the exact Bellman recursion $(k + |S|) W_{k,S} = k F_Y(W_{k-1,S}) + \sum_{j \in S} F_j(W_{k, S \setminus j})$ satisfies
\begin{equation}
  \label{eq:WkS-ineq}
  (k + |S|) W_{k, S} \le k\bigl[W_{k-1, S} + \delta g(W_{k-1, S})\bigr] + \sum_{j \in S} F_j(W_{k, S \setminus j}),
\end{equation}
with base case $W_{0, S} = V_{\mathrm{only}\,B}(S) = v_S(0) = v_S(t_0)$. Define the one-step discretization error
\begin{equation}
  \label{eq:ekS-def}
  e_{k, S} := \Bigl[\delta v_S'(t_k) - \bigl(v_S(t_k) - v_S(t_{k-1})\bigr)\Bigr]_+ \qquad (1 \le k \le L).
\end{equation}
For $k = 1$, \eqref{eq:vS-bounds} gives $e_{1, S} \le \delta v_S'(t_1) \le g(0)\delta$. Whenever $v_S \in C^2([0, 1])$ (as under the smooth mollification of \cref{sec:curvature}), the fundamental theorem of calculus gives, for every $k \ge 2$,
\begin{equation}
  \label{eq:ekS-curv}
  e_{k, S}
  = \left[\int_{t_{k-1}}^{t_k} \int_t^{t_k} v_S''(u)\,du\,dt\right]_+
  \le \delta \int_{t_{k-1}}^{t_k} \bigl(v_S''(t)\bigr)_+\,dt.
\end{equation}

\begin{lemma}[Single-path error expansion]
  \label[lemma]{lem:path-expansion}
  Assume $g, \{F_j\}_{j \in B}, \{v_S\}_{S \subseteq B} \in C^2([0, 1])$ (as in the smoothed model of \cref{sec:curvature}). In a uniform random permutation of the $L$ copies of $Y$ and $|B|$ heavy items, let $S_k \subseteq B$ denote the remaining heavy subset at the arrival of the $(L - k + 1)$-th copy of $Y$ (so $S_1 \subseteq S_2 \subseteq \dots \subseteq S_L \subseteq B$). Then
  \begin{equation}
    \label{eq:WLB-vB}
    W_{L, B} - v_B(1) \le 2 g(0)\delta + \delta \sum_{k=2}^{L} \E \int_{t_{k-1}}^{t_k} \bigl(v_{S_k}''(t)\bigr)_+\,dt.
  \end{equation}
\end{lemma}

\begin{proof}
  Set $\Delta_{k, S} := (W_{k, S} - v_S(t_k))_+$, with $\Delta_{0, S} = 0$. Multiplying \eqref{eq:poisson-ode} at $t = t_k = k\delta$ by $t_k = k\delta$, rearranging, and adding $k v_S(t_k)$ to both sides gives
  \[
    (k + |S|) v_S(t_k) = k\bigl[v_S(t_k) - \delta v_S'(t_k) + \delta g(v_S(t_k))\bigr] + \sum_{j \in S} F_j\bigl(v_{S \setminus j}(t_k)\bigr).
  \]
  Since $F_Y$ and every $F_j$ are nondecreasing and $1$-Lipschitz, we have $F_j(W_{k, S \setminus j}) - F_j(v_{S \setminus j}(t_k)) \le \Delta_{k, S \setminus j}$ and
  \[
    F_Y(W_{k-1, S}) \le F_Y\bigl(v_S(t_{k-1})\bigr) + \Delta_{k-1, S}
    \le v_S(t_{k-1}) + \delta g\bigl(v_S(t_{k-1})\bigr) + \Delta_{k-1, S}.
  \]
  Subtracting the equation for $(k + |S|) v_S(t_k)$ from the exact recursion for $(k + |S|) W_{k, S}$ yields
  \[
    \Delta_{k, S} \le \frac{k}{k+|S|}\Bigl(\Delta_{k-1, S} + e_{k, S} + \delta\bigl[g(v_S(t_{k-1})) - g(v_S(t_k))\bigr]\Bigr)
    + \frac{1}{k+|S|}\sum_{j \in S} \Delta_{k, S \setminus j}.
  \]
  The transition weights $\frac{k}{k+|S|}$ and $\frac{1}{k+|S|}$ are precisely the step probabilities of the uniform random permutation starting from $(L, B)$, in which the transition $(k, S_k) \to (k-1, S_k)$ occurs exactly once for each $k \in \{1, \dots, L\}$. Unrolling by induction on $k + |S|$ gives
  \[
    W_{L, B} - v_B(1) \le \Delta_{L, B}
    \le \E[e_{1, S_1}] + \sum_{k=2}^L \E[e_{k, S_k}]
      + \delta\,\E\left[\sum_{k=1}^L \Bigl(g\bigl(v_{S_k}(t_{k-1})\bigr) - g\bigl(v_{S_k}(t_k)\bigr)\Bigr)\right].
  \]
  Along every sample path, $S_k \supseteq S_{k-1}$ implies $v_{S_k}(t_{k-1}) \ge v_{S_{k-1}}(t_{k-1})$, and since $g$ is nonincreasing, $g(v_{S_k}(t_{k-1})) \le g(v_{S_{k-1}}(t_{k-1}))$ for $2 \le k \le L$. Therefore the final sum telescopes pathwise:
  \[
    \sum_{k=1}^L \Bigl(g\bigl(v_{S_k}(t_{k-1})\bigr) - g\bigl(v_{S_k}(t_k)\bigr)\Bigr)
    \le g\bigl(v_{S_1}(0)\bigr) - g\bigl(v_{S_L}(1)\bigr) \le g(0).
  \]
  Combining this with $e_{1, S_1} \le g(0)\delta$ and \eqref{eq:ekS-curv} for $k \ge 2$ yields \eqref{eq:WLB-vB}.
\end{proof}

%------------------------------------------------------------------------------
\subsection{Smoothing and the cumulative positive curvature bound}
\label{sec:curvature}
%------------------------------------------------------------------------------

\paragraph{Smoothing the ordinary values.}
Fix $m > n \ge 2$, the heavy--light partition $[m] = A \cup B$, and $L = n - |B|$ from \cref{sec:compression}. For any mollification scale $\eta \in (0, 1)$, replace each ordinary variable $X_i$ ($i \in [m]$) by $X_i^{(\eta)} := X_i + \eta \zeta_i$, where $\zeta_1, \dots, \zeta_m$ are i.i.d.\ random variables with a $C_c^\infty((0, 1))$ density on $(0, 1)$, independent of $\{X_i\}$. Keeping the same partition $A, B$, integer $L$, and rare parameters $\{c_i\}$, define the smoothed tail sum $H_A^{(\eta)}(x) := \sum_{i \in A} \Prob(X_i^{(\eta)} > x)$, the smoothed compressed distribution $Y^{(\eta)}$ via $\Prob(Y^{(\eta)} > x) := \min\{1, H_A^{(\eta)}(x)/L\}$, and the smoothed operators $F_j^{(\eta)}, g^{(\eta)}$ and value functions $W_{k, S}^{(\eta)}, v_S^{(\eta)}$ exactly as in \cref{sec:poisson,sec:discrete-to-poisson}.

Because $X_i \le X_i^{(\eta)} \le X_i + \eta$ almost surely, the smoothed total first-moment mass satisfies
\begin{equation}
  \label{eq:K-eta}
  M_{\mathrm{tot}}^{(\eta)} := C_* + \sum_{i=1}^m \E[X_i^{(\eta)}] \le M_{\mathrm{tot}} + m\eta \le K + m\eta =: K_\eta,
\end{equation}
and hence $g^{(\eta)}(0) \le K_\eta$. Moreover, $F_j^{(\eta)}, g^{(\eta)} \in C^\infty(\R)$ retain $0 \le (F_j^{(\eta)})' \le 1$, $(F_j^{(\eta)})'' \ge 0$, $(g^{(\eta)})' \le 0$, $(g^{(\eta)})'' \ge 0$, with $\int_0^\infty x (F_j^{(\eta)})''(x)\,dx = \E[X_j^{(\eta)}]$ and $\int_0^\infty x (g^{(\eta)})''(x)\,dx = \sum_{i \in A} \E[X_i^{(\eta)}]$.

\paragraph{The solution near zero.}
Fix the smoothed instance and omit the superscript $(\eta)$. We show by induction on $p=|S|$ that $v_S$ is smooth on $(0,1]$ and has two continuous derivatives up to $0$. When $p=0$ the equation $v_\emptyset'=g(v_\emptyset)$ with $v_\emptyset(0)=0$ is regular. For $p\ge1$ set
\[
  B_S(t)=\int_0^1 r^{p-1}\sum_{j\in S} F_j(v_{S\setminus j}(tr))\,dr,
  \qquad u_0=B_S(0)=v_S(0).
\]
The induction hypothesis gives $B_S\in C^2([0,1])$. On a short interval $[0,b]$ use the closed affine space
\[
  \mathcal X_b=\{w\in C([0,b]):w(0)=u_0\},
  \qquad \|w\|_\lambda=\sup_{0\le t\le b}e^{-\lambda t}|w(t)|,\quad \lambda>0 .
\]
The distance induced by this norm is complete, since the weight is bounded away from zero. The map
\[
  (\mathcal Pw)(t)=B_S(t)+t\int_0^1 r^p g(w(tr))\,dr
\]
preserves the initial value. For $w,\tilde w\in\mathcal X_b$ and $t\in[0,b]$,
\[
 e^{-\lambda t}|(\mathcal Pw)(t)-(\mathcal P\tilde w)(t)|
 \le t\|g'\|_\infty\!\int_0^1 r^p e^{-\lambda t(1-r)}\,dr
            \,\|w-\tilde w\|_\lambda .
\]
Choose $0<b\le1$ with $b\|g'\|_\infty/(p+1)<1$. This proves contraction in the continuous norm. The unique fixed point is the value in \eqref{eq:poisson-int}, and the regular ODE away from zero gives smoothness on $(0,1]$.

\paragraph{Extending the derivatives.}
Write $A_S=v_S-B_S$. For $t>0$,
\[
    A_S(t)=t^{-p}\int_0^t s^p g(v_S(s))\,ds,\qquad
    A_S'(t)=g(v_S(t))-p\int_0^1 r^p g(v_S(tr))\,dr .
\]
The right side extends continuously to $g(u_0)/(p+1)$ at zero. By the mean value theorem it gives the right derivative there. Thus $v_S\in C^1([0,1])$, and differentiation under the integral now gives
\[
   A_S''(t)=g'(v_S(t))v_S'(t)
       -p\int_0^1 r^{p+1}g'(v_S(tr))v_S'(tr)\,dr .
\]
The same argument gives $A_S''(0)=2g'(u_0)v_S'(0)/(p+2)$. This proves the claimed $C^2$ extension. We use higher derivatives only at positive times. The interval $[0,b]$ and the derivative bounds may depend on the smoothed instance.

\begin{proposition}[Cumulative positive curvature bound]
  \label[proposition]{prop:curvature}
  For every fixed $m>n\ge2$ and $0<\eta<1$, the smoothed model with budget $K_\eta=K+m\eta$ satisfies
  \begin{equation}
    \label{eq:curv-main}
    \sum_{k=2}^{L} \E \int_{t_{k-1}}^{t_k} \bigl((v_{S_k}^{(\eta)})''(t)\bigr)_+\,dt \le 2K_\eta.
  \end{equation}
\end{proposition}

\begin{proof}
  Suppressing the superscript $(\eta)$, set $D_S(t) := v_S'(t) \ge 0$ (with subscript $S$ distinguishing it from the offline expectation $D$) and $U_S(t) := t^2 v_S''(t)$. Since $v_S \in C^2([0, 1])$, $v_S''$ is bounded near $t = 0$ and $U_S(0) = 0$. Multiplying \eqref{eq:poisson-ode} by $t$ gives $t D_S = t g(v_S) + \sum_{j \in S}[F_j(v_{S \setminus j}) - v_S]$. For $t>0$, differentiating twice in $t$ and multiplying the result by $t$ (using $(t^2 v_S'')' = t^2 v_S''' + 2 t v_S''$ and $t v_S'' = U_S/t$) gives
  \begin{equation}
    \label{eq:US-ode}
    U_S' = 2t g'(v_S) D_S + t^2 g''(v_S) D_S^2 + g'(v_S) U_S
         + \sum_{j \in S}\left[t F_j''(v_{S \setminus j}) D_{S \setminus j}^2
         + \frac{F_j'(v_{S \setminus j}) U_{S \setminus j} - U_S}{t}\right].
  \end{equation}
  Define the nonnegative curvature source
  \[
    \mathcal{A}_S(s) := s^2 g''\bigl(v_S(s)\bigr) D_S(s)^2 + s \sum_{j \in S} F_j''\bigl(v_{S \setminus j}(s)\bigr) D_{S \setminus j}(s)^2 \ge 0.
  \]
  Because $g' \le 0$, $D_S \ge 0$, and $0 \le F_j' \le 1$, on $\{U_S > 0\}$ we have $2t g'(v_S) D_S \le 0$, $g'(v_S) U_S \le 0$, and $F_j'(v_{S \setminus j}) U_{S \setminus j} \le (U_{S \setminus j})_+$. Hence $\psi_S(t) := (U_S(t))_+$ satisfies $\psi_S(0) = 0$ and, for a.e.\ $t \in (0, 1]$,
  \[
    \psi_S'(t) \le \mathcal{A}_S(t) + \frac{1}{t}\sum_{j \in S}\bigl[\psi_{S \setminus j}(t) - \psi_S(t)\bigr].
  \]
  Compare with the linear ODE $\Psi_S'(t) = \mathcal{A}_S(t) + \frac{1}{t}\sum_{j \in S}[\Psi_{S \setminus j}(t) - \Psi_S(t)]$, $\Psi_S(0) = 0$. Multiplying by $t^{|S|}$ and inducting on $|S|$ yields $\psi_S(t) \le \Psi_S(t)$, and direct differentiation verifies that $\Psi_S(t) = \int_0^t \E[\mathcal{A}_{T_s}(s)]\,ds$, where $T_s \subseteq S$ retains each element of $S$ independently with probability $s/t$:
  \begin{equation}
    \label{eq:US-int}
    \bigl(U_S(t)\bigr)_+ \le \int_0^t \E\bigl[\mathcal{A}_{T_s}(s)\bigr]\,ds.
  \end{equation}
  Substituting $s = rt$ ($r \in [0, 1]$, $ds = t\,dr$) and dividing by $t^2$ yields
  \begin{equation}
    \label{eq:vSpp-bound}
    \bigl(v_S''(t)\bigr)_+ \le \int_0^1 \E\left[t r^2 g''\bigl(v_T(rt)\bigr) D_T(rt)^2
      + r \sum_{j \in T} F_j''\bigl(v_{T \setminus j}(rt)\bigr) D_{T \setminus j}(rt)^2\right] dr,
  \end{equation}
  where $T \subseteq S$ retains each element of $S$ independently with probability $r$.

  Now couple the path $\{S_k\}_{k=2}^L$ and the thinnings simultaneously on one probability space: let $0 < \gamma_1 < \gamma_2 < \dots < \gamma_L < 1$ be the order statistics of $L$ i.i.d.\ $\Unif[0, 1]$ samples (the remaining arrival times of the $L$ copies of $Y$), draw independent remaining arrival times $\bar{U}_j \sim \Unif[0, 1]$ for $j \in B$, and, for a fixed $r \in (0, 1]$, draw independent indicators $\xi_j \sim \Bern(r)$ for $j \in B$. Then $S_k = \{j \in B : \bar{U}_j < \gamma_k\}$ has the exact joint distribution of \cref{lem:path-expansion}, and
  \[
    T^{(k)} := \{j \in B : \xi_j = 1 \text{ and } \bar{U}_j < \gamma_k\} \subseteq S_k
  \]
  is a probability-$r$ thinning of $S_k$ that is \emph{monotone along the path}: $T^{(2)} \subseteq T^{(3)} \subseteq \dots \subseteq T^{(L)}$.

  \smallskip\noindent\emph{First term ($g''$ integral).}
  Fix $r \in (0, 1]$ and any path realization $\{T^{(k)}\}$. On $(t_{k-1}, t_k)$, set $y(t) := v_{T^{(k)}}(rt)$, so $y'(t) = r D_{T^{(k)}}(rt) \ge 0$. At each junction $t_k$, $T^{(k)} \subseteq T^{(k+1)}$ implies $v_{T^{(k)}}(rt_k) \le v_{T^{(k+1)}}(rt_k)$, so the image intervals $I_k := [v_{T^{(k)}}(rt_{k-1}), v_{T^{(k)}}(rt_k)]$ ($k = 2, \dots, L$) are pairwise disjoint up to endpoints. By \eqref{eq:vS-sublin}, $(rt) D_{T^{(k)}}(rt) \le v_{T^{(k)}}(rt) = y(t)$, so $t r^2 D_{T^{(k)}}(rt)^2\,dt = (rt D_{T^{(k)}}(rt))\cdot(r D_{T^{(k)}}(rt)\,dt) \le y(t)\,dy(t)$. Summing over $k = 2, \dots, L$ gives, pathwise,
  \begin{equation}
    \label{eq:gpp-bound}
    \sum_{k=2}^{L} \int_{t_{k-1}}^{t_k} t r^2 g''\bigl(v_{T^{(k)}}(rt)\bigr) D_{T^{(k)}}(rt)^2\,dt
    \le \sum_{k=2}^{L} \int_{I_k} x g''(x)\,dx
    \le \int_0^\infty x g''(x)\,dx
    = \sum_{i \in A} \E[X_i^{(\eta)}].
  \end{equation}

  \smallskip\noindent\emph{Second term ($F_j''$ integral).}
  Fix $j \in B$. Applying \eqref{eq:vS-sublin} to $T^{(k)} \setminus \{j\}$ gives
  \[
    r D_{T^{(k)} \setminus j}(rt)^2\,dt
    = \frac{1}{rt}\bigl(rt D_{T^{(k)} \setminus j}(rt)\bigr)\bigl(r D_{T^{(k)} \setminus j}(rt)\,dt\bigr)
    \le \frac{1}{rt}\, y_j(t)\,dy_j(t),
  \]
  where $y_j(t) := v_{T^{(k)} \setminus j}(rt)$ sweeps pairwise disjoint intervals $I_{k, j}$ across $k = 2, \dots, L$. Crucially, $(\xi_j, \bar{U}_j)$ is completely independent of $\boldsymbol{\gamma} := (\gamma_1, \dots, \gamma_L)$ and $\{(\bar{U}_i, \xi_i)\}_{i \ne j}$ (which determine the entire path $\{T^{(k)} \setminus \{j\}\}_{k=2}^L$). Conditioning on $\boldsymbol{\gamma}$ and $\{(\bar{U}_i, \xi_i)\}_{i \ne j}$ cancels the $1/r$ factor identically:
  \[
    \E\left[\frac{\ind_{\{j \in T^{(k)}\}}}{rt} \,\middle|\, \boldsymbol{\gamma},\, \{(\bar{U}_i, \xi_i)\}_{i \ne j}\right]
    = \frac{\Prob(\xi_j = 1)\,\Prob(\bar{U}_j < \gamma_k \mid \boldsymbol{\gamma})}{rt}
    = \frac{r \gamma_k}{rt} = \frac{\gamma_k}{t}.
  \]
  Fix the other heavy labels and their thinning indicators. In the $k$th integral only $\gamma_k$ enters. We first change its marginal law separately in each summand. Let $\widehat\gamma_{k+1}$ have the law of the $(k+1)$st order statistic of $L+1$ independent uniforms. Multiplying the density of $\gamma_k$ by $u$ gives $k/(L+1)$ times this density, so for any nonnegative measurable $f$,
  \begin{equation}
    \label{eq:beta-shift}
    \E[\gamma_k f(\gamma_k)]
      =\frac{k}{L+1}\E[f(\widehat\gamma_{k+1})].
  \end{equation}
  For each fixed $t\in(t_{k-1},t_k)$, apply \eqref{eq:beta-shift} conditionally with $f(u)=y_j(t)F_j''(y_j(t))y_j'(t)$ computed using $u$ in place of $\gamma_k$. The remaining factor satisfies
  \[
     \frac{k}{(L+1)t}\le\frac{kL}{(L+1)(k-1)}\le2,\qquad k\ge2.
  \]
  By Tonelli's theorem and linearity, the sum of the resulting expectations depends only on these marginals. We now realize all of them using the order statistics of \emph{one} fresh sample of $L+1$ independent uniforms, independent of the heavy labels and thinning indicators. The sets
  $\{i\in B\setminus j:\xi_i=1,\ \bar U_i<\widehat\gamma_{k+1}\}$
  are then nested in $k$. By monotonicity in time and in the remaining set, the image intervals of the resulting curves $\widehat y_j$ are disjoint up to endpoints. Thus
  \begin{equation}
    \label{eq:Fjpp-bound}
    \begin{aligned}
    \sum_{k=2}^{L}\E\int_{t_{k-1}}^{t_k}
       \frac{\gamma_k}{t}y_j(t)F_j''(y_j(t))\,dy_j(t)
    &\le 2\sum_{k=2}^{L}\E\int_{t_{k-1}}^{t_k}
       \widehat y_j(t)F_j''(\widehat y_j(t))\,d\widehat y_j(t)\\
    &\le 2\int_0^\infty x F_j''(x)\,dx
     =2\E[X_j^{(\eta)}].
    \end{aligned}
  \end{equation}
  Sum over $j$ and integrate over $r\in(0,1]$. Combining \eqref{eq:gpp-bound} and \eqref{eq:Fjpp-bound} gives
  \[
    \sum_{k=2}^L\E\int_{t_{k-1}}^{t_k}(v_{S_k}''(t))_+\,dt
      \le \sum_{i\in A}\E[X_i^{(\eta)}]+2\sum_{j\in B}\E[X_j^{(\eta)}]
      \le 2K_\eta .
  \]
  For $L=1$ the sum is empty.
\end{proof}

\begin{proof}[Proof of \cref{thm:upper}]
  For fixed $m > n \ge 2$ and any mollification scale $\eta \in (0, 1)$, combining \cref{lem:path-expansion} and \cref{prop:curvature} in the smoothed model (using $g^{(\eta)}(0) \le K_\eta = K + m\eta$) gives
  \[
    W_{L, B}^{(\eta)} \le v_B^{(\eta)}(1) + 4(K + m\eta)\delta.
  \]
  Because $X_i \le X_i^{(\eta)} \le X_i + \eta$ almost surely for every $i \in [m]$, we have $\bar{F}_i(x) \le \Prob(X_i^{(\eta)} > x) \le \bar{F}_i(x - \eta)$ (for $x \ge \eta$, and $\le 1$ for $x < \eta$), whence $H_A(x) \le H_A^{(\eta)}(x) \le H_A(x - \eta)$ for $x \ge \eta$ and therefore $Y \preceq_{\mathrm{st}} Y^{(\eta)} \preceq_{\mathrm{st}} Y + \eta$ in first-order stochastic dominance. For $0\le x<\eta$, the upper comparison follows from $\Prob(Y+\eta>x)=1$ and the lower one from $X_i^{(\eta)}\ge X_i$.

  To implement this comparison online, keep arrival times, identities and rare payments unchanged. For each corresponding pair of ordinary marks with original and smoothed CDFs $F,G$ (local notation), the generalized inverses, defined by $F^{-1}(p)=\inf\{z:F(z)\ge p\}$ and likewise for $G$, satisfy
  \[
    F^{-1}(p)\le G^{-1}(p)\le F^{-1}(p)+\eta,\qquad 0<p<1.
  \]
  This holds for heavy marks, compressed copies and individual Poisson marks. Given a current observation $z$ with CDF $F$, draw a fresh independent $U\sim\Unif(0,1)$ and set
  \[
     p=F(z-)+U\bigl(F(z)-F(z-)\bigr).
  \]
  This is the conditional quantile coupling. Indeed, for a uniform rank, the preimage of an atom under $F^{-1}$ is the interval $(F(z-),F(z)]$ up to endpoints, and off the atoms the rank equals $F(z)$ almost surely. Thus $p$ is uniform, $F^{-1}(p)=z$ almost surely, and $G^{-1}(p)$ simulates the other observation. Interchanging $F,G$ gives the reverse simulation. Using fresh randomness at every arrival preserves the joint distribution of the simulated stream, including repeated Poisson arrivals. Running the other policy on this stream matches its stopping decision and rare rewards. The single accepted ordinary reward changes by at most $\eta$, with the indicated sign. Taking suprema in both directions yields
  \[
    W_{L, B} \le W_{L, B}^{(\eta)} \le W_{L, B} + \eta,
    \qquad
    v_B(1) \le v_B^{(\eta)}(1) \le v_B(1) + \eta.
  \]
  At fixed $m,n$, take $\eta\downarrow0$ only in the inequality for the values. No convergence of derivatives is needed. This gives $W_{L, B} \le v_B(1) + 4K \delta$. Combining this with \eqref{eq:Pn-comp}, \cref{lem:D-comp}, \cref{lem:poisson-lb}, and $\delta = 1/L \le 2/n$, we obtain
  \[
    R_n^{\mathrm{ro}}\Bigl(1 - \frac{2(K')^2}{n}\Bigr)
    \le R_n^{\mathrm{ro}} D_{\mathrm{comp}}
    \le W_{L, B}
    \le v_B(1) + 4K \delta
    \le R_m^{\mathrm{ro}} + \frac{8K}{n}.
  \]
  For all $n \ge 4(K')^2$, dividing by $1 - 2(K')^2/n \ge 1/2$ yields $R_n^{\mathrm{ro}} \le R_m^{\mathrm{ro}} + C_{\mathrm{ub}}/n$ for an absolute constant $C_{\mathrm{ub}}$ independent of $m$ and $n$; enlarging $C_{\mathrm{ub}}$ if necessary covers all $2 \le n < 4(K')^2$ trivially (since $R_n^{\mathrm{ro}} \le 1$). Letting $m \to \infty$ sends $R_m^{\mathrm{ro}} \downarrow R_\infty^{\mathrm{ro}}$ and proves \eqref{eq:upper-main}.
\end{proof}

%==============================================================================
\section{The lower bound for random order}
\label{sec:lower}
%==============================================================================

We now turn to \cref{thm:lower}, starting from a finite-support normalized worst-case $n$-item instance $\mathcal{I}_n = \{(X_i, c_i)\}_{i=1}^n$ ($D = 1$, $V([n]) = R_n^{\mathrm{ro}}$) satisfying \cref{lem:truncation,prop:uniform-bounds}. Set $c^{(n)} := C_* = \sum_{i=1}^n c_i \in [1/4, 3/4]$ (abbreviated $c := c^{(n)}$ when $n$ is fixed) and $D_0 := \E[\max_{i \in [n]} X_i] = 1 - c \in [1/4, 3/4]$.

%------------------------------------------------------------------------------
\subsection{Decoupling rare labels and approximating a continuous yield}
\label{sec:decoupling}
%------------------------------------------------------------------------------

We first separate the rare-value parameter $c_i$ of each item from its ordinary part $X_i$. Given any finite compactified set of items $S$, a nonnegative integrable random variable $X_i$ independent of all items in $S$, and $a \ge 0$, form disjoint unions (denoted $\sqcup$) with freshly labeled independent items and write
\[
  w_S(a) := V\bigl(S \sqcup \{(X_i, a)\}\bigr),
  \qquad
  z_S(a) := V\bigl(S \sqcup \{(0, a)\}\bigr),
  \qquad
  u_S(a) := V\bigl(S \sqcup \{(X_i, 0),\, (0, a)\}\bigr).
\]
Notice that $z_S(0) = V(S)$ (adding a zero item $(0, 0)$ does not alter optimal online value) and $w_S(0) = V(S \sqcup \{(X_i, 0)\})$.

\begin{lemma}[Decoupling rare values decreases online value]
  \label[lemma]{lem:decouple}
  For every finite compactified set $S$, every independent integrable $X_i \ge 0$, and every $a \ge 0$,
  \begin{equation}
    \label{eq:decouple-marg}
    w_S(a) - w_S(0) \ge z_S(a) - z_S(0),
  \end{equation}
  and consequently $w_S(a) \ge u_S(a)$.
\end{lemma}

\begin{proof}
  We first prove \eqref{eq:decouple-marg} directly by induction on $|S|$ (requiring neither smoothing nor uniqueness of optimal strategies). Set $\Delta w_S := w_S(a) - w_S(0) \ge 0$ and $\Delta z_S := z_S(a) - z_S(0) \ge 0$. For $S = \emptyset$, $w_\emptyset(a) - w_\emptyset(0) = (\E[X_i] + a) - \E[X_i] = a = z_\emptyset(a) - z_\emptyset(0)$. For $S \ne \emptyset$, subtracting the Bellman recursions \eqref{eq:bellman} for $w_S(a)$ and $w_S(0)$, and analogously for $z_S(a)$ and $z_S(0)$, gives
  \begin{align*}
    (|S| + 1)\Delta w_S &= a + \sum_{j \in S}\Bigl[F_j\bigl(w_{S \setminus j}(a)\bigr) - F_j\bigl(w_{S \setminus j}(0)\bigr)\Bigr],\\
    (|S| + 1)\Delta z_S &= a + \sum_{j \in S}\Bigl[F_j\bigl(z_{S \setminus j}(a)\bigr) - F_j\bigl(z_{S \setminus j}(0)\bigr)\Bigr].
  \end{align*}
  Because each $F_j$ is convex and nondecreasing, the increment $(v, d) \mapsto F_j(v + d) - F_j(v)$ is nondecreasing in both $v \ge 0$ and $d \ge 0$. By subset monotonicity, $w_{S \setminus j}(0) = V((S \setminus j) \sqcup \{(X_i, 0)\}) \ge V(S \setminus j) = z_{S \setminus j}(0)$, and by the induction hypothesis $\Delta w_{S \setminus j} \ge \Delta z_{S \setminus j}$. Hence every summand in $(|S| + 1)\Delta w_S$ dominates the corresponding summand in $(|S| + 1)\Delta z_S$, proving $\Delta w_S \ge \Delta z_S$.

  We next prove $w_S(a) \ge u_S(a)$ by induction on $|S|$. For $S = \emptyset$, $u_\emptyset(a) = \frac{1}{2}(a + \E[X_i]) + \frac{1}{2}\E[\max(X_i, a)] \le a + \E[X_i] = w_\emptyset(a)$. For $S \ne \emptyset$, the Bellman recursions read
  \begin{align*}
    (|S| + 2) u_S(a) &= \bigl(a + w_S(0)\bigr) + F_{X_i}\bigl(z_S(a)\bigr) + \sum_{j \in S} F_j\bigl(u_{S \setminus j}(a)\bigr),\\
    (|S| + 1) w_S(a) &= \bigl(a + F_{X_i}(V(S))\bigr) + \sum_{j \in S} F_j\bigl(w_{S \setminus j}(a)\bigr),
  \end{align*}
  where $F_{X_i}(v) := v + \E[(X_i - v)^+]$. By induction, $u_{S \setminus j}(a) \le w_{S \setminus j}(a)$ and $F_j$ is nondecreasing, so substituting the second sum into the first gives
  \[
    (|S| + 2) u_S(a) \le (|S| + 1) w_S(a) + w_S(0) + \bigl(F_{X_i}(z_S(a)) - F_{X_i}(z_S(0))\bigr).
  \]
  Since $F_{X_i}$ is $1$-Lipschitz and $z_S(a) \ge z_S(0) = V(S)$, \eqref{eq:decouple-marg} implies $F_{X_i}(z_S(a)) - F_{X_i}(z_S(0)) \le z_S(a) - z_S(0) \le w_S(a) - w_S(0)$. Substituting back yields $(|S|+2) u_S(a) \le (|S|+2) w_S(a)$.
\end{proof}

Applying \cref{lem:decouple} successively to $i = 1, \dots, n$ splits $\mathcal{I}_n$ into $n$ pure ordinary labels $(X_1, 0), \dots, (X_n, 0)$ and $n$ independent pure rare labels $(0, c_1), \dots, (0, c_n)$, preserving $D = 1$ while not increasing the online value. For any policy $\pi$, let $X_\pi$ denote the ordinary realization accepted by $\pi$ (with $X_\pi := 0$ if $\pi$ never accepts an ordinary item); by the operational semantics of \cref{def:compact}, each pure rare label $(0, a_r)$ encountered before $\pi$ stops contributes its parameter $a_r$. Thus, fixing $(X_1, \dots, X_n)$, the optimal online value as a function of any $m$ pure rare-label weights $\mathbf{a} = (a_1, \dots, a_m) \in \R_{\ge 0}^m$,
\[
  V(\mathbf{a}) = \sup_\pi \left\{\E[X_\pi] + \sum_{r=1}^m a_r\,\Prob(\pi \text{ reaches rare label } r)\right\},
\]
is jointly convex and permutation-symmetric in $\mathbf{a}$. Averaging $(c_1, \dots, c_n)$ over all $n!$ permutations produces the \emph{homogenized discrete model} with $n$ ordinary labels $X_1, \dots, X_n$ and $n$ identical pure rare labels $(0, c/n)$, whose optimal online value we denote by $W_n^{\mathrm{d}}$. Since this is a $2n$-item compactified instance with $D = 1$, \cref{lem:compactification} gives
\begin{equation}
  \label{eq:Wnd-sand}
  R_n^{\mathrm{ro}} \ge W_n^{\mathrm{d}} \ge R_{2n}^{\mathrm{ro}} \ge R_\infty^{\mathrm{ro}}.
\end{equation}

Next, we pass from discrete pure rare labels to a continuous deterministic yield rate in full generality (so that the same approximation applies both here and in \cref{sec:bounded}). For any finite collection of independent nonnegative integrable ordinary variables $\mathbf{X} = (X_1, \dots, X_k)$ with $D_0(\mathbf{X}) := \E[\max_{1 \le i \le k} X_i]$ and any yield rate $a \ge 0$, define the \emph{continuous yield-rate-$a$ model} as follows: the $k$ ordinary items arrive at independent $\Unif[0, 1]$ forward times $U_1, \dots, U_k$ (smaller $U_i$ arrives earlier), and until stopping at forward time $T_\pi \in [0, 1]$ ($T_\pi = 1$ if $\pi$ never accepts an ordinary item), the gambler deterministically accrues continuous reward $a T_\pi$ in addition to $X_\pi$. Denote its optimal online value by $\Phi(\mathbf{X}; a)$ (abbreviated $\Phi_n(a)$ for the ordinary parts of $\mathcal{I}_n$), and call $D_0(\mathbf{X}) + a$ its \emph{inherited prophet benchmark} (the common offline expectation of the approximating discrete compactified models; note that an omniscient stopping rule inside the continuous model itself need not attain $D_0(\mathbf{X}) + a$).

\begin{approximation}

  Let $\mathbf{X} = (X_1, \dots, X_k)$ be any finite collection of independent nonnegative integrable random variables with $D_0(\mathbf{X}) = \E[\max_{1 \le i \le k} X_i]$, and let $a \ge 0$. For every integer $m \ge 1$, let $W_m(\mathbf{X}; a)$ denote the optimal online value of the $(k + m)$-item compactified instance consisting of $(X_1, 0), \dots, (X_k, 0)$ and $m$ identical pure rare labels $(0, a/m)$. Then
  \begin{equation}
    \label{eq:Wm-sandwich}
    \Phi(\mathbf{X}; a) \le W_m(\mathbf{X}; a) \le \Phi(\mathbf{X}; a) + a\Bigl(\frac{1}{M} + \frac{M}{2\sqrt{m}}\Bigr)
    \qquad (m,M\in\mathbb Z_{>0}).
  \end{equation}
  In particular, $\lim_{m \to \infty} W_m(\mathbf{X}; a) = \Phi(\mathbf{X}; a)$, and consequently
  \begin{equation}
    \label{eq:Phi-ge-rho}
    \Phi(\mathbf{X}; a) \ge R_\infty^{\mathrm{ro}}\bigl(D_0(\mathbf{X}) + a\bigr).
  \end{equation}
\end{approximation}

\begin{proof}
  Embed the $(k + m)$-item instance $W_m(\mathbf{X}; a)$ in continuous forward time $[0, 1]$ by assigning independent $\Unif[0, 1]$ forward arrival times $U_1, \dots, U_k$ to the ordinary items and independent $\Unif[0, 1]$ forward arrival times $V_1, \dots, V_m$ to the $m$ pure rare labels. Let $G_m(u) := \frac{1}{m}\sum_{r=1}^m \ind_{\{V_r \le u\}}$ ($u \in [0, 1]$) be the empirical distribution function of the rare-label arrival times. This clock is available by assigning privately drawn, increasingly sorted uniform times to successive arrivals, since the sorted times are independent of the permutation. We may restrict attention to discrete policies that always reject the ordinary zero on a pure rare label after collecting its payment. Stopping there adds zero, and rejecting every subsequent item instead preserves all accrued payments and can only add nonnegative rewards. Thus stopping occurs at an ordinary arrival or by default at time $1$.

  For the lower bound in \eqref{eq:Wm-sandwich}, any online policy $\pi$ for the continuous model $\Phi(\mathbf{X}; a)$ can be executed in $W_m(\mathbf{X}; a)$ while ignoring all rare-label arrivals; its stopping time $T_\pi$ is then independent of $\{V_r\}_{r=1}^m$, so the expected number of rare labels encountered before stopping is $m\,\E[T_\pi]$ and its expected reward equals $\E[X_\pi] + a\,\E[T_\pi]$. Taking the supremum over $\pi$ gives $W_m(\mathbf{X}; a) \ge \Phi(\mathbf{X}; a)$.

  For the upper bound, let $\pi$ be any such online policy for $W_m(\mathbf{X}; a)$ (which may depend arbitrarily on the observed rare-label arrival history), with forward stopping time $T_\pi \in [0, 1]$. Almost surely no ordinary and rare timestamps coincide, so the rare reward collected by $\pi$ in $W_m(\mathbf{X}; a)$ is $a G_m(T_\pi)$, satisfying the pathwise bound
  \[
    \bigl|a G_m(T_\pi) - a T_\pi\bigr| \le a\,\|G_m - \mathrm{id}\|_\infty := a\sup_{u \in [0, 1]} |G_m(u) - u|.
  \]
  In the continuous model $\Phi(\mathbf{X}; a)$, the gambler can privately simulate $m$ i.i.d.\ $\Unif[0, 1]$ timestamps $V_1, \dots, V_m$ independent of $\{(U_i, X_i)\}_{i=1}^k$ and feed the virtual arrivals to $\pi$ in chronological order, rejecting their zero values and implementing its decisions only on real ordinary items, obtaining expected reward $\E[X_\pi] + a\,\E[T_\pi] \ge (\E[X_\pi] + a\,\E[G_m(T_\pi)]) - a\,\E[\|G_m - \mathrm{id}\|_\infty]$. Taking the supremum over $\pi$ gives $W_m(\mathbf{X}; a) \le \Phi(\mathbf{X}; a) + a\,\E[\|G_m - \mathrm{id}\|_\infty]$.

  To bound $\E[\|G_m - \mathrm{id}\|_\infty]$ elementarily, fix any integer $M \ge 1$ and partition $[0, 1]$ at $u_\ell := \ell/M$ ($0 \le \ell \le M$). Because both $G_m$ and $\mathrm{id}$ are nondecreasing, on every subinterval $[u_{\ell-1}, u_\ell]$ we have $G_m(u) - u \le G_m(u_\ell) - u_{\ell-1} = (G_m(u_\ell) - u_\ell) + 1/M$ and $u - G_m(u) \le u_\ell - G_m(u_{\ell-1}) = (u_{\ell-1} - G_m(u_{\ell-1})) + 1/M$, whence
  \[
    \|G_m - \mathrm{id}\|_\infty
    \le \frac{1}{M} + \max_{0 \le \ell \le M} |G_m(u_\ell) - u_\ell|
    \le \frac{1}{M} + \sum_{\ell=0}^{M} |G_m(u_\ell) - u_\ell|.
  \]
  Since $m G_m(u_\ell) \sim \Bin(m, u_\ell)$, Cauchy--Schwarz gives $\E[|G_m(u_\ell) - u_\ell|] \le \sqrt{u_\ell(1 - u_\ell)/m} \le \frac{1}{2\sqrt{m}}$. The endpoint errors at $\ell=0,M$ vanish almost surely, including when $M=1$. Summing the bounds for the $M-1$ interior points establishes \eqref{eq:Wm-sandwich}. Choosing $M = \lfloor m^{1/4} \rfloor$ and letting $m \to \infty$ gives $W_m(\mathbf{X}; a) \to \Phi(\mathbf{X}; a)$. If $D_0(\mathbf X)+a=0$, then $a=0$ and every ordinary variable is zero almost surely, so \eqref{eq:Phi-ge-rho} holds directly without taking a ratio. Otherwise, since each $(k + m)$-item compactified instance has offline expectation $D_0(\mathbf{X}) + a$, \cref{lem:compactification} gives $W_m(\mathbf{X}; a) \ge R_{k+m}^{\mathrm{ro}}(D_0(\mathbf{X}) + a) \ge R_\infty^{\mathrm{ro}}(D_0(\mathbf{X}) + a)$; letting $m \to \infty$ proves \eqref{eq:Phi-ge-rho}.
\end{proof}

Applying \eqref{eq:Wm-sandwich} and \eqref{eq:Phi-ge-rho} to the ordinary parts of $\mathcal{I}_n$ (where $W_n^{\mathrm{d}} = W_n(\mathbf{X}; c)$ and $D_0 + c = 1$) combines with \eqref{eq:Wnd-sand} to yield
\begin{equation}
  \label{eq:sandwich}
  R_n^{\mathrm{ro}} \ge W_n^{\mathrm{d}} \ge \Phi_n(c) \ge R_\infty^{\mathrm{ro}},
  \qquad
  \Phi_n(a) \ge R_\infty^{\mathrm{ro}}(D_0 + a) \quad (\forall a \ge 0).
\end{equation}

%------------------------------------------------------------------------------
\subsection{Continuation values and the gain from one observation}
\label{sec:yield}
%------------------------------------------------------------------------------

In the continuous yield-rate-$c$ model, let $v_S(t; c)$ denote the optimal online value starting from remaining time $t \ge 0$ and unarrived ordinary label set $S \subseteq [n]$ (with $v_\emptyset(t; c) = c t$). To treat $t=1$ as an interior point, allow every horizon $t>0$ and give each remaining item an independent uniform time on $[0,t]$. Rescaling $[0, t]$ to normalized forward time $[0, 1]$, any stopping rule $\pi$ with normalized stopping time $T_\pi \in [0, 1]$ ($T_\pi = 1$ if it never stops) accrues continuous yield $c t T_\pi$, so
\begin{equation}
  \label{eq:vStc-def}
  v_S(t; c) = \sup_\pi \bigl\{\E[X_\pi] + c t\,\E[T_\pi]\bigr\},
  \qquad
  \Phi_n(c) = v_{[n]}(1; c),
  \qquad
  \Phi_n(0) = v_{[n]}(0; c).
\end{equation}
Notice that $v_S(0; c)$ is independent of $c$ and equals the optimal online value of the pure ordinary subset $S$ (zero yield rate). Unless otherwise stated, we take the canonical tie-rejecting optimal strategy $\pi^{\mathrm{cont}}$, which accepts an arriving item $j$ at remaining time $s$ with post-arrival remaining set $R$ if and only if $X_j > v_R(s; c)$.

\begin{lemma}[$C^1$ regularity and uniform slope bounds]
  \label[lemma]{lem:slope}
  For every $S \subseteq [n]$ and $c > 0$, the function $t \mapsto v_S(t; c)$ belongs to $C^1((0, \infty))$ and satisfies the Bellman ODE
  \begin{equation}
    \label{eq:vStc-ode}
    \partial_t v_S(t; c) = c + \frac{1}{t}\sum_{j \in S}\Bigl(\E\bigl[\max\bigl(X_j, v_{S \setminus j}(t; c)\bigr)\bigr] - v_S(t; c)\Bigr)
    \qquad (t \in (0, \infty)).
  \end{equation}
  Moreover, for every $\epsilon \in (0,1)$, set $a_\epsilon := \frac{1}{8}\, 2^{-8K/\epsilon} > 0$. This constant depends only on $\epsilon$ and $K$. For every $c \in [1/4,3/4]$, every $S \subseteq [n]$, and every $t \in [\epsilon,1]$, we have
  \begin{equation}
    \label{eq:slope-bounds}
    a_\epsilon \le \partial_t v_S(t; c) \le c.
  \end{equation}
\end{lemma}

\begin{proof}
  We first prove $v_S(\cdot; c) \in C^1((0, \infty))$ and \eqref{eq:vStc-ode} by induction on $|S|$. For $S = \emptyset$, $v_\emptyset(t; c) = c t$ is linear. For $S \ne \emptyset$, conditioning on the first arriving item in $S$ (using independent unit uniforms $\bar U_j$, the first arrival has remaining time $M := \max_{j \in S} t\bar{U}_j$ with density $|S| s^{|S|-1}/t^{|S|}$ on $[0, t]$, with expected elapsed waiting time $\E[t - M] = t/(|S| + 1)$ and each $j \in S$ equally likely to arrive first) yields the integral representation
  \[
    v_S(t; c) = \frac{c t}{|S| + 1} + \frac{1}{t^{|S|}}\int_0^t s^{|S|-1}\sum_{j \in S} \E\bigl[\max\bigl(X_j, v_{S \setminus j}(s; c)\bigr)\bigr]\,ds
    \qquad (t \in (0, \infty)).
  \]
  By the induction hypothesis, each $v_{S \setminus j}(\cdot; c)$ is continuous on $[0, \infty)$ (continuity at $0$ follows from \eqref{eq:vStc-def}, which implies $0 \le v_R(t; c) - v_R(0; c) \le c t$). Hence the integrand is continuous on $[0, \infty)$, so the right-hand side is continuously differentiable on $(0, \infty)$, and differentiating in $t$ immediately produces \eqref{eq:vStc-ode}.

  Fix $t>0$ and any policy $\pi^*$ optimal at $(S,t)$, expressed in normalized time. It can be run unchanged on the normalized clock at every horizon $r>0$. By \eqref{eq:vStc-def},
  \[
      v_S(r;c)-v_S(t;c)\ge c(r-t)\E[T_{\pi^*}].
  \]
  Taking difference quotients from both sides, including at $t=1$, gives $\partial_t v_S(t;c)=c\,\E[T_{\pi^*}]$. This applies in particular to $\pi^{\mathrm{cont}}(S,t)$, and $T_{\pi^*}\le1$ gives the upper bound.

  For the lower bound, fix $t \in [\epsilon, 1]$. During the first half of the normalized interval $u \in [0, 1/2]$, the actual remaining time is $s \ge t/2 \ge \epsilon/2$, so waiting until the end guarantees continuation value at least $c s \ge \frac{1}{4}\cdot\frac{\epsilon}{2} = \frac{\epsilon}{8} =: \eta_\epsilon$. Because $\pi^{\mathrm{cont}}(S, t)$ rejects ties, it can stop during $u \in [0, 1/2]$ only if some $j \in S$ arrives in $[0, 1/2]$ with $X_j > \eta_\epsilon$. Using $1 - \frac{1}{2} p \ge 2^{-p}$ for all $p \in [0, 1]$, independence across $j \in S$, Markov's inequality, and \eqref{eq:H-bound},
  \[
    \Prob\bigl(T_{\pi^{\mathrm{cont}}(S, t)} \ge \tfrac{1}{2}\bigr)
    \ge \prod_{j \in S} \Bigl(1 - \frac{1}{2}\Prob(X_j > \eta_\epsilon)\Bigr)
    \ge 2^{-\sum_{j \in S}\Prob(X_j > \eta_\epsilon)}
    \ge 2^{-K/\eta_\epsilon} = 2^{-8K/\epsilon}.
  \]
  Hence $\partial_t v_S(t; c) = c\,\E[T_{\pi^{\mathrm{cont}}(S, t)}] \ge \frac{1}{4}\cdot\frac{1}{2}\cdot 2^{-8K/\epsilon} = a_\epsilon$.
\end{proof}

Now consider embedding the homogenized discrete model $W_n^{\mathrm{d}}$ in continuous remaining time $[0, 1]$: ordinary items arrive at remaining times $\bar{U}_1, \dots, \bar{U}_n \stackrel{\mathrm{i.i.d.}}{\sim} \Unif[0, 1]$, and the $n$ pure rare labels arrive independently at remaining times $\bar{V}_1, \dots, \bar{V}_n \stackrel{\mathrm{i.i.d.}}{\sim} \Unif[0, 1]$. At remaining time $t \in (0, 1)$, the number of remaining pure rare labels is $K(t) := \sum_{r=1}^n \ind_{\{\bar{V}_r < t\}} \sim \Bin(n, t)$. If a gambler in $W_n^{\mathrm{d}}$ executes the continuous-yield optimal policy $\pi^{\mathrm{cont}}$ while completely ignoring the rare-label count $K(\cdot)$, the stopping time is independent of $\{\bar{V}_r\}$, so the expected reward equals $\Phi_n(c)$ exactly.

Suppose instead that at a single ordinary arrival $(x, t, S)$ (remaining time $t$, arriving ordinary value $x$, remaining other ordinary set $S$), the gambler observes $k = K(t)$ \emph{once}, makes the optimal accept/reject decision for $x$ given $k$, and if rejecting, resumes blind execution of $\pi^{\mathrm{cont}}$ from $(S, t)$. Conditioned on $K(t) = k$ and the ordinary history up to $t$, the $k$ remaining rare labels arrive independently and uniformly on $[0, t]$, each arriving before $\pi^{\mathrm{cont}}$ stops with probability $\beta_S(t) := \E[T_{\pi^{\mathrm{cont}}(S, t)}] = \frac{1}{c}\partial_t v_S(t; c)$. Writing $v := v_S(t; c)$, the ordinary part of resuming $\pi^{\mathrm{cont}}$ yields $v - c t \beta_S(t)$, so the conditional continuation value given $K(t) = k$ is exactly
\begin{equation}
  \label{eq:lin-cont}
  V_{\mathrm{cont}}(t, S \mid K(t) = k)
  = \bigl(v - c t \beta_S(t)\bigr) + \frac{ck}{n}\beta_S(t)
  = v + c\beta_S(t)\Bigl(\frac{k}{n} - t\Bigr),
\end{equation}
while the expected reward $c(n-k)/n$ from the $n - k$ already-passed rare labels is identical in both accept and reject branches and cancels in the comparison. Define the one-step expected information gain over the blind decision:
\begin{equation}
  \label{eq:Jn-def}
  J_n(x, t, S) := \E_{k \sim \Bin(n, t)}\!\left[\max\Bigl(x,\; v + c\beta_S(t)\Bigl(\frac{k}{n} - t\Bigr)\Bigr)\right] - \max(x, v).
\end{equation}

\begin{lemma}[One-step information gain]
  \label[lemma]{lem:Jn}
  For all $(x, t, S)$, $J_n(x, t, S) \ge 0$. Moreover, for any fixed $0 < s_0 < \tau < 1$ and $b > 0$, there exist constants $b' > 0$ and $N_0 \in \N$ depending only on $(s_0, \tau, K, b)$ (independent of $n, S, x, t$ and $c \in [1/4, 3/4]$) such that whenever $n \ge N_0$, $t \in [s_0, \tau]$, and $|x - v_S(t; c)| \le b/\sqrt{n}$,
  \begin{equation}
    \label{eq:Jn-lb}
    J_n(x, t, S) \ge \frac{b'}{\sqrt{n}}.
  \end{equation}
\end{lemma}

\begin{proof}
  Nonnegativity $J_n \ge 0$ holds everywhere by Jensen's inequality because $y \mapsto \max(x, y)$ is convex and $\E[k/n - t] = 0$. Now fix $t \in [s_0, \tau]$ and $|x - v| \le b/\sqrt{n}$. Set $\sigma(t) := \sqrt{t(1-t)} \ge \sigma_0 := \sqrt{\min(s_0, 1-\tau)/2} > 0$, $\Delta_n := c\beta_S(t)(k/n - t)$, and $G_n := \frac{k - nt}{\sqrt{n}\sigma(t)}$. By \cref{lem:slope}, $c\beta_S(t) = \partial_t v_S(t; c) \ge a_{s_0} > 0$. If $0 \le x - v \le b/\sqrt{n}$, then $J_n = \E[(\Delta_n - (x-v))_+] \ge \frac{1}{\sqrt{n}}\E[(a_{s_0}\sigma_0 G_n - b)_+]$; if $0 < v - x \le b/\sqrt{n}$, then $J_n = \E[(-\Delta_n - (v-x))_+] \ge \frac{1}{\sqrt{n}}\E[(-a_{s_0}\sigma_0 G_n - b)_+]$. Choosing $z_1 := \frac{b}{a_{s_0}\sigma_0} + 2$, the Berry--Esseen theorem gives $\sup_z |\Prob(G_n \le z) - \Phi_{\mathcal{N}}(z)| \le \frac{C_{\mathrm{BE}}}{\sigma_0\sqrt{n}}$ (where $\Phi_{\mathcal{N}}$ is the standard normal CDF and $C_{\mathrm{BE}}$ is the absolute Berry--Esseen constant), so for all $n \ge N_0(s_0, \tau, K, b)$, both $\Prob(G_n \ge z_1)$ and $\Prob(G_n \le -z_1)$ are at least $\frac{1}{2}(1 - \Phi_{\mathcal{N}}(z_1))$. On those tail events, $|a_{s_0}\sigma_0 G_n| - b \ge 2 a_{s_0}\sigma_0$, yielding \eqref{eq:Jn-lb} with $b' := a_{s_0}\sigma_0(1 - \Phi_{\mathcal{N}}(z_1)) > 0$.
\end{proof}

%------------------------------------------------------------------------------
\subsection{A uniform threshold-crossing bound}
\label{sec:crossing}
%------------------------------------------------------------------------------

Let $\pi_c$ denote the rate-$c$ optimal rule $\pi^{\mathrm{cont}}$ of \cref{sec:yield}.
At remaining time $t$, write $I(t)$ for the indicator that $\pi_c$ has not stopped strictly earlier in forward time. Write $S(t)=\{j:\bar U_j\le t\}$ for the ordinary labels present just before a possible arrival at $t$. In particular, $S(t)$ includes the current label. For $i\in S$ define
\begin{align}
  p_i(S,t,\kappa)
    &:=\Prob\bigl(v_{S\setminus i}(0;c)+\kappa<X_i
                   <v_{S\setminus i}(t;c)-\kappa\bigr),\label{eq:interior-prob}\\
  M_n(t,\kappa)
    &:=\E\biggl[I(t)\sum_{i\in S(t)}p_i(S(t),t,\kappa)\biggr].
    \label{eq:interior-mass}
\end{align}
The probability in $p_i$ uses the original law of $X_i$. We set it to zero if the interval is empty. We need a bound on $M_n$ that holds throughout a time interval, since we will integrate it against the arrival intensity.

\begin{proposition}[One observation of the remaining count]
  \label[proposition]{prop:crossing}
  Fix $0<\epsilon<1/2$ and $0<\kappa<1$. There are $b_*>0$ and $N_*\in\N$, depending only on $\epsilon,\kappa,K$, such that for every $n\ge N_*$ and $\epsilon\le\tau\le1-\epsilon$,
  \begin{equation}
    \label{eq:crossing-quant}
    W_n^{\mathrm d}-\Phi_n(c)\ \ge\ \frac{b_*}{n}\,M_n(\tau,\kappa).
  \end{equation}
  A policy that consults the remaining rare count at most once attains this improvement over $\pi_c$.
\end{proposition}

\begin{proof}
  Fix $\tau\in[\epsilon,1-\epsilon]$ and take
  \[
    s_0=\tfrac12\min\{\epsilon,\kappa\},\qquad d=s_0/8,\qquad b=1.
  \]
  Thus $s_0<\tau$, $cs_0\le3\kappa/8$ and $d<\min\{cs_0,\kappa\}$. On $[s_0,\tau]$ the rule rejects every value at most $d$, since waiting alone pays at least $cs_0$. Apply \cref{lem:Jn} on the single interval $[s_0,1-\epsilon]$, obtaining $b'$ and $N_0$. Choose $N_*\ge N_0$ so that $b/\sqrt{N_*}<\kappa/4$ and assume $n\ge N_*$.

  \smallskip\noindent\textbf{The threshold path.}
  Condition on the ordinary history $\mathcal{H}_\tau$ up to remaining time $\tau$ with $I(\tau) = 1$ and $S(\tau) = S$. Fix a candidate label $i \in S$ and a value $x$ satisfying
  \begin{equation}
    \label{eq:x-interior}
    v_{S \setminus i}(0; c) + \kappa < x < v_{S \setminus i}(\tau; c) - \kappa.
  \end{equation}
  In particular, $x > \kappa > d$. Conditioned on $\mathcal{H}_\tau$, the remaining arrival times $\{\bar{U}_j\}_{j \in S}$ are i.i.d.\ $\Unif[0, \tau]$ and the values $\{X_j\}_{j \in S}$ are independent of $\mathcal{H}_\tau$ and of $\{\bar{U}_j\}_{j \in S}$. Holding $\bar{U}_i$ aside, define for $s \in [0, \tau]$ the post-arrival remaining other-label set $R(s) := \{j \in S \setminus \{i\} : \bar{U}_j < s\}$ (with pre-arrival set in forward time $R(s^+) := \{j \in S \setminus \{i\} : \bar{U}_j \le s\}$) and the moving threshold
  \[
    Z(s) := v_{R(s)}(s; c).
  \]
  At the endpoints of $[s_0, \tau]$, we have $Z(\tau) = v_{S \setminus i}(\tau; c) > x + \kappa$, and by subset monotonicity together with \eqref{eq:slope-bounds} ($\partial_s v \le c$),
  \[
    Z(s_0) = v_{R(s_0)}(s_0; c) \le v_{S \setminus i}(s_0; c) \le v_{S \setminus i}(0; c) + c s_0 < (x - \kappa) + \frac{\kappa}{2} = x - \frac{\kappa}{2}.
  \]
  As actual time advances ($s$ decreases from $\tau$ to $s_0$), $Z(s)$ decreases continuously between arrivals at rate in $[a_{s_0}, c]$ (\cref{lem:slope}), and when a label $j \in S \setminus \{i\}$ arrives at remaining time $s = \bar{U}_j$, we have $R(s^+) = R(s) \cup \{j\}$ and $Z$ jumps downward by $\Delta_j := v_{R(s^+)}(s; c) - v_{R(s)}(s; c) \ge 0$. Set $m_j^{(1)} := \E[X_j]$. We verify $\Delta_j \le m_j^{(1)}$: in the continuous model $(R(s), s)$, simulate a phantom copy $(\bar{U}_j, X_j)$ and execute the optimal policy $\pi$ of $(R(s^+), s)$, except that whenever $\pi$ would accept the phantom item $j$, reject it and reject all subsequent ordinary items, collecting $0$ ordinary reward while continuing to accrue continuous yield $c$ until the horizon ends (which is at least the yield $c(s - \bar{U}_j)$ that $\pi$ accrued). The resulting valid policy loses at most $X_j$ on the event that $\pi$ selects $j$, so $\Delta_j \le \E[X_j \ind_{\{\pi \text{ picks } j\}}] \le m_j^{(1)}$. Consequently, $\sum_{j \in S \setminus \{i\}} m_j^{(1)} \le M_{\mathrm{tot}} \le K$.

  \smallskip\noindent\textbf{Protecting the crossing from earlier stops and jumps.}
  Partition $S \setminus \{i\}$ into
  \[
    G_1 := \Bigl\{j \in S \setminus \{i\} : \Prob(X_j > d) > \frac{1}{2}\Bigr\},
    \qquad
    G_2 := (S \setminus \{i\}) \setminus G_1,
  \]
  and define the independent events
  \[
    E_1 := \{\forall j \in G_1,\; \bar{U}_j < s_0\},
    \qquad
    E_2 := \{\forall j \in G_2,\; X_j \le d\}.
  \]
  By Markov's inequality, $\frac{1}{2}|G_1| \le \sum_{j \in G_1} \Prob(X_j > d) \le K/d$, so $|G_1| \le 2K/d$ and $\Prob(E_1) = (s_0/\tau)^{|G_1|} \ge (s_0/\tau)^{2K/d}$. Using $1 - p \ge e^{-2p}$ on $[0, 1/2]$, $\Prob(E_2) = \prod_{j \in G_2}(1 - \Prob(X_j > d)) \ge e^{-2K/d}$. Notice that $E_1$ only conditions on $\{\bar{U}_j : j \in G_1\}$ (independent of $\{\bar{U}_j : j \in G_2\}$), keeps $R(s_0) \subseteq S \setminus \{i\}$ intact (preserving $Z(s_0) < x - \kappa/2$), and eliminates all jumps by $G_1$ on $[s_0, \tau]$, while $E_2$ is completely independent of all arrival times and hence of $Z(\cdot)$.

  Condition on $E_1$ and fix any target level $y \in [x - b/\sqrt{n},\, x + b/\sqrt{n}]$ (so $Z(s_0) < y < Z(\tau)$). Parameterize forward time by $u := \tau - s \in [0, \tau - s_0]$ with the arrival filtration $\mathcal{F}_u$ of $\{\bar{U}_j : j \in G_2\}$ on remaining time $[\tau - u, \tau]$. For each $j \in G_2$, the arrival indicator $N_j(u) := \ind_{\{\bar{U}_j \ge \tau - u\}}$ has predictable hazard rate $\ind_{\{j \in R(s^+)\}}/s$. Call an arrival of $j \in G_2$ at time $s = \tau - u$ a \emph{dangerous jump} if $Z(s^+) > y \ge v_{R(s^+)\setminus j}(s; c)$, and let $\mathcal{N}_{\mathrm{dj}}(u)$ count dangerous jumps in $[0, u]$. Its predictable intensity is
  \[
    \lambda_{\mathrm{exact}}(s)
    = \frac{1}{s} \sum_{j \in R(s^+) \cap G_2} \ind_{\{Z(s^+) > y \ge v_{R(s^+)\setminus j}(s; c)\}}
    \le \frac{1}{s_0} \sum_{j \in G_2} \ind_{\{0 < Z(s^+) - y \le m_j^{(1)}\}}.
  \]
  Because $Z$ decreases continuously at rate at least $a_{s_0}$ and all jumps are downward, each set $\{s \in [s_0, \tau] : 0 < Z(s^+) - y \le m_j^{(1)}\}$ has Lebesgue measure at most $m_j^{(1)} / a_{s_0}$. Therefore we obtain the \emph{pathwise} bound
  \[
    % Integrated jump intensity
    \int_{s_0}^\tau \lambda_{\mathrm{exact}}(s)\,ds
    \le \frac{1}{s_0} \sum_{j \in G_2} \frac{m_j^{(1)}}{a_{s_0}}
    \le \frac{K}{s_0 a_{s_0}}.
  \]
  Consider the Dol\'eans--Dade process $\mathcal{D}_u := \ind_{\{\mathcal{N}_{\mathrm{dj}}(u) = 0\}} \exp\bigl(\int_{\tau - u}^\tau \lambda_{\mathrm{exact}}(s)\,ds\bigr)$ for $u \in [0, \tau - s_0]$. Because $\mathcal{N}_{\mathrm{dj}}$ is a pure-jump finite-variation counting process with compensator $\int_0^u \lambda_{\mathrm{exact}}(\tau - r)\,dr$ (and distinct continuous arrival times a.s.), Stieltjes integration by parts yields $\mathcal{D}_u - \mathcal{D}_0 = \int_0^u \mathcal{D}_{r^-}(\lambda_{\mathrm{exact}}(\tau - r)\,dr - d\mathcal{N}_{\mathrm{dj}}(r))$. By the pathwise bound above, $0 \le \mathcal{D}_u \le \exp(K/(s_0 a_{s_0}))$ is uniformly bounded, so $\{\mathcal{D}_u\}$ is a true martingale and
  \[
    1 = \mathcal{D}_0 = \E\bigl[\mathcal{D}_{\tau - s_0} \mid E_1\bigr]
    \le \exp\Bigl(\frac{K}{s_0 a_{s_0}}\Bigr)\,\Prob\bigl(\mathcal{N}_{\mathrm{dj}}(\tau - s_0) = 0 \mid E_1\bigr).
  \]
  For fixed $y$, because the arrival times $\{\bar{U}_j : j \in G_2\}$ are continuous and $Z$ has strictly positive slope $\ge a_{s_0}$ between arrivals, the boundary event $\{\exists j \in G_2 : \bar{U}_j \in (s_0, \tau) \text{ and } Z(\bar{U}_j^+) = y\}$ has probability $0$. Hence, almost surely on $\{\mathcal{N}_{\mathrm{dj}}(\tau - s_0) = 0\}$, the piecewise continuous path $Z$ starts above $y$, ends below $y$, and never jumps across or from $y$, so it must cross $y$ continuously at some $s^* \in (s_0, \tau)$. Thus $\Prob(Z \text{ crosses } y \text{ continuously} \mid E_1) \ge p_0 := \exp\{-K/(s_0 a_{s_0})\} > 0$.

  Let $\mathcal{T}(x) := \{s \in [s_0, \tau] : |Z(s) - x| \le b/\sqrt{n}\}$, and let $Z(\mathcal{T}_{\mathrm{cont}}(x))$ be the image of continuity points of $Z$ in $\mathcal{T}(x)$. Since $0 < Z'(s) \le c$ on continuous segments and all jumps of $Z$ as $s$ increases are upward (making continuous-segment images pairwise disjoint), we have $\Leb(Z(\mathcal{T}_{\mathrm{cont}}(x))) = \int_{\mathcal{T}(x)} Z'(s)\,ds \le c\,\Leb(\mathcal{T}(x))$. Taking conditional expectation given $E_1$ and applying Fubini's theorem gives
  \begin{equation}
    \label{eq:coarea-lb}
    \E\bigl[\Leb(\mathcal{T}(x)) \mid E_1\bigr]
    \ge \frac{1}{c} \int_{x - b/\sqrt{n}}^{x + b/\sqrt{n}} \Prob(Z \text{ crosses } y \text{ continuously} \mid E_1)\,dy
    \ge \frac{2 b p_0}{c \sqrt{n}}.
  \end{equation}

  \smallskip\noindent\textbf{Hitting the threshold window.}
  Now release $\bar{U}_i \sim \Unif[0, \tau]$, independent of $E_1$, $E_2$, and $Z(\cdot)$. Setting $\widetilde{\mathcal{E}}_i(x) := E_1 \cap E_2 \cap \{\bar{U}_i \in \mathcal{T}(x)\}$ and recalling $c \le 3/4$, we obtain
  \begin{equation}
    \label{eq:cond-hit}
    \begin{aligned}
      \Prob\bigl(\widetilde{\mathcal{E}}_i(x) \mid \mathcal{H}_\tau,\, X_i = x\bigr)
      &= \Prob(E_1)\Prob(E_2)\,\frac{\E[\Leb(\mathcal{T}(x)) \mid E_1]}{\tau}\\
      &\ge s_0^{2K/d} e^{-2K/d} \frac{2 b p_0}{(3/4)\sqrt{n}}
       =: \frac{b_{\mathrm{hit}}}{\sqrt{n}},
    \end{aligned}
  \end{equation}
  where we used $\tau\le1$. Thus $b_{\mathrm{hit}}>0$ is uniform in $\tau$, the history, $n$ and $c$.

  \smallskip\noindent\textbf{A single observation in the permutation model.}
  We define a single valid randomized online policy $\widetilde{\pi}$ in the discrete permutation model $W_n^{\mathrm{d}}$:
  \begin{enumerate}[leftmargin=2em,itemsep=2pt]
    \item Before any item arrives, $\widetilde{\pi}$ privately draws $2n$ i.i.d.\ $\Unif[0, 1]$ variables, sorts them in decreasing order $1 > T_1 > T_2 > \dots > T_{2n} > 0$, and assigns virtual remaining timestamp $T_m$ to the $m$-th arriving item (ordinary or pure rare). Because order statistics are independent of the uniform arrival permutation, the resulting remaining timestamps $(\bar{U}_1, \dots, \bar{U}_n, \bar{V}_1, \dots, \bar{V}_n)$ are jointly i.i.d.\ $\Unif[0, 1]$. The policy uses each timestamp only when its item arrives. It never consults the unused part of the sorted list.
    \item Follow $\pi^{\mathrm{cont}}$ on the ordinary arrivals, ignoring all pure rare arrivals after collecting their payments. The candidate trigger is the first ordinary arrival after forward time $1-\tau$ with value $>d$. Its forward time $\xi$ is a stopping time for the ordinary arrival history (set $\xi=1$ if absent). On a hit, write $\sigma_d=1-\xi$ and let $i^*$ be its label. The policy deviates only on $\mathcal A_{\mathrm{trig}}$, the event of a hit with no earlier stop.
    \item At this trigger set $t=\sigma_d$, $x=X_{i^*}$ and $S=S(t)\setminus\{i^*\}$. Read $k=K(t)$ once. Accept if $x$ exceeds \eqref{eq:lin-cont} and otherwise resume $\pi^{\mathrm{cont}}$ blindly from $(S,t)$.
  \end{enumerate}
  Let $\mathcal H^{\mathrm{ord}}=\sigma((\bar U_j,X_j):j\in[n])$ denote the $\sigma$-field of the complete ordinary sample. Let $\mathcal H_\xi$ be the ordinary history stopped at $\xi$, including the triggering observation, with no rare arrivals, ranks in the combined stream or unused timestamps. Both the trigger event and, on it, $(x,t,S)$ are $\mathcal H_\xi$-measurable. We use the complete sample only to identify the count distribution. On the trigger, for $0\le k\le n$, independence of the rare timestamps and the tower property give
  \begin{equation}
    \label{eq:trigger-tower}
    \begin{aligned}
      \Prob(K(t)=k\mid\mathcal H_\xi)
       &=\E\bigl[\Prob(K(t)=k\mid\mathcal H^{\mathrm{ord}})\mid\mathcal H_\xi\bigr]\\
       &=\binom nk t^k(1-t)^{n-k}.
    \end{aligned}
  \end{equation}
  We set the gain to zero off the trigger, where the trigger variables need not be evaluated.

  Given $\mathcal H_\xi$, the remaining ordinary labels have independent original values and independent uniform remaining times on $[0,t]$. Indeed, for each possible triggering index in the ordinary sequence, the observed prefix imposes on unseen labels only that they arrive later. The decision to trigger uses that prefix alone. Conditioning further on $K(t)=k$ leaves this distribution unchanged, and the $k$ remaining rare times are independent uniforms on $[0,t]$ up to relabeling. Hence \eqref{eq:lin-cont} gives the conditional mean upon rejection,
  \[
    L_k=v_S(t;c)+c\beta_S(t)(k/n-t).
  \]
  Given the stopped history and $k$, the informed rule earns $\max(x,L_k)$ in expectation from this point. The blind rule decides using $v_S(t;c)$ alone. Averaging over $k$ by \eqref{eq:trigger-tower} gives $\E[L_{K(t)}\mid\mathcal H_\xi]=v_S(t;c)$ and blind expected reward $\max(x,v_S(t;c))$. Earlier payments agree, and off the trigger the two policies coincide. Thus the conditional gain on the trigger is exactly \eqref{eq:Jn-def}. Averaging once more and using optimality of $W_n^{\mathrm d}$ gives
  \begin{equation}
    \label{eq:trigger-gain}
    W_n^{\mathrm{d}} - \Phi_n(c)
    \ge \E\Bigl[\ind_{\mathcal{A}_{\mathrm{trig}}}\, J_n\bigl(X_{i^*}, \sigma_d, S(\sigma_d) \setminus \{i^*\}\bigr)\Bigr].
  \end{equation}
  For each $i \in S(\tau)$, define the event
  \[
    \mathcal{E}_i := \bigl\{I(\tau) = 1,\; v_{S(\tau)\setminus i}(0; c) + \kappa < X_i < v_{S(\tau)\setminus i}(\tau; c) - \kappa,\; \widetilde{\mathcal{E}}_i(X_i)\bigr\}.
  \]
  On $\mathcal{E}_i$, $\bar U_j<s_0\le\bar U_i$ for $j\in G_1$. Thus each of these labels arrives later than $i$ in forward time. Any label in $G_2$ arriving between remaining times $\tau$ and $\bar U_i$ has $X_j\le d<cs_0$, so it can neither stop the rule nor trigger a count observation. Finally $X_i>\kappa>d$. Therefore $\mathcal{E}_i \subseteq \mathcal{A}_{\mathrm{trig}}$, and $i$ is \emph{uniquely} the first ordinary label after forward time $1-\tau$ with value exceeding $d$ (i.e., $i^* = i$ and $\sigma_d = \bar{U}_i$). Consequently, the events $\{\mathcal{E}_i\}_{i \in S(\tau)}$ are \emph{pairwise disjoint}. We use these events only to bound the already averaged expression in \eqref{eq:trigger-gain}. Since $J_n \ge 0$ everywhere and $J_n \ge b'/\sqrt{n}$ on each $\mathcal{E}_i$ by \cref{lem:Jn}, combining with \eqref{eq:cond-hit} and setting $b_* := b_{\mathrm{hit}} b' > 0$ gives
  \begin{align*}
    W_n^{\mathrm{d}} - \Phi_n(c)
    &\ge \E\left[\sum_{i \in S(\tau)} \ind_{\mathcal{E}_i}\,\frac{b'}{\sqrt{n}}\right]\\
    &\ge \frac{b_*}{n}\,\E\left[I(\tau)\sum_{i \in S(\tau)}
         \Prob\Bigl(v_{S(\tau)\setminus i}(0; c) + \kappa < X_i
         < v_{S(\tau)\setminus i}(\tau; c) - \kappa \,\Big|\, S(\tau)\Bigr)\right].
  \end{align*}
  The last expectation is $M_n(\tau,\kappa)$, since each unseen ordinary value has its original law given the ordinary history. The same $b_*=b_{\mathrm{hit}}b^\prime$ and $N_*$ work over the entire interval.
\end{proof}

%------------------------------------------------------------------------------
\subsection{Comparing three yield rates with one policy}
\label{sec:regret}
%------------------------------------------------------------------------------

Write $\rho=R_\infty^{\mathrm{ro}}$. Keep the ordinary instance and the rule $\pi_c$ fixed. We change only the rate at which the policy earns reward while waiting. In particular, when we evaluate the rule at rate $a$, it still uses the thresholds for $c$ and rejects ties. Define
\begin{align}
   G(a)&=\Phi_n(a)-\rho(D_0+a),\label{eq:gap-rate}\\
   L_c(a)&=\E[X_{\pi_c}]+a\,\E[T_{\pi_c}],\qquad
   \operatorname{Reg}(a\mid c)=\Phi_n(a)-L_c(a).
   \label{eq:regret-rate}
\end{align}
The yield changes neither the observed ordinary sample nor the decisions of the fixed rule. Thus $L_c$ is affine even on paths with no acceptance, where $T_{\pi_c}=1$ and $X_{\pi_c}=0$. By \eqref{eq:Phi-ge-rho}, $G(a)\ge0$ for every $a\ge0$. Optimality at $c$ gives $\operatorname{Reg}(c\mid c)=0$.

For $h>0$ the rate $c$ is the convex combination of $0$ and $c+h$ with weights $h/(c+h)$ and $c/(c+h)$. Apply this identity to the affine function $L_c(a)-\rho(D_0+a)=G(a)-\operatorname{Reg}(a\mid c)$ to get
\begin{equation}
   \label{eq:three-rate}
   G(0)+\frac{c}{h}G(c+h)
   =\left(1+\frac{c}{h}\right)G(c)
     +\operatorname{Reg}(0\mid c)+\frac{c}{h}\operatorname{Reg}(c+h\mid c).
\end{equation}
The ordinary variables are bounded, so \cref{thm:bounded-impossibility} gives a uniform positive lower bound on $G(0)$. We next control the two costs on the right. Only the cost at zero needs the count observation.

\begin{lemma}[Regret at the two comparison rates]
  \label[lemma]{lem:two-regrets}
  Fix $0<\epsilon<1/2$, $0<\kappa<1$ and use the constants $b_*,N_*$ from \cref{prop:crossing}. Put
  \[
    B_{\epsilon,\kappa}=\frac{1}{b_*}\log\frac{1-\epsilon}{\epsilon},
    \qquad L_\epsilon=\frac{K+\log(4/\epsilon)}{a_\epsilon},
    \qquad E_n=W_n^{\mathrm d}-\Phi_n(c).
  \]
  For every $n\ge N_*$, $c\in[1/4,3/4]$ arising from the chosen minimizer, and $h>0$,
  \begin{align}
    \operatorname{Reg}(0\mid c)
       &\le 2K\epsilon+\kappa\bigl(K+1+\log(1/\kappa)\bigr)
          +\frac{K\kappa}{a_\epsilon}+B_{\epsilon,\kappa}\,n E_n,
          \label{eq:cost-zero}\\
    \operatorname{Reg}(c+h\mid c)
       &\le \epsilon h+L_\epsilon h^2.
          \label{eq:cost-plus}
  \end{align}
\end{lemma}

\begin{proof}
  \textbf{Bellman losses.}
  At a reached arrival with value $x$, remaining time $t$, and other remaining labels $R$, write $z_a=v_R(t;a)$ and $z=z_c$. The value of an optimal decision at rate $a$ less the value of taking the decision of $\pi_c$ and then acting optimally at $a$ is
  \begin{equation}
    \label{eq:bellman-loss}
    \ell_a(x,t,R)=
    \begin{cases}
      (x-z_a)^+,& x\le z,\\
      (z_a-x)^+,& x>z.
    \end{cases}
  \end{equation}
  In particular a tie at $z_a$ costs zero. A tie at $z$ goes into the first branch, including at rate zero. For each reached decision, add and subtract the optimal continuation payoff after the prescribed action. Iterating conditional expectations cancels the intermediate values. The yield before each decision cancels. If no labels remain after a rejection, both continuation values are exactly $at$. Hence
  \[
    \operatorname{Reg}(a\mid c)=
       \E\sum_{i=1}^n I(\bar U_i)\,
         \ell_a\bigl(X_i,\bar U_i,S(\bar U_i)\setminus i\bigr).
  \]
  This finite sum includes the decision at which $\pi_c$ stops.

  \smallskip\noindent\textbf{Time spent near a threshold.}
  Hold $X_i$ and all other times fixed. Set
  \[
    R_{-i}(t)=\{j\ne i:\bar U_j\le t\},\qquad Z_{-i}(t)=v_{R_{-i}(t)}(t;c).
  \]
  As $t$ increases, labels enter this set. By subset monotonicity and \cref{lem:slope},
  $Z_{-i}(t')-Z_{-i}(t)\ge a_\epsilon(t'-t)$ for $\epsilon\le t<t'\le1$.
  Consequently for any interval $J$ of length $w$, including either or both endpoints,
  \begin{equation}
    \label{eq:band-time}
    \Leb\{t\in[\epsilon,1]:Z_{-i}(t)\in J\}\le w/a_\epsilon .
  \end{equation}
  Since $\bar U_i$ is independent and uniform, this also bounds the conditional probability of arriving in that set. The statement allows atoms of $X_i$ and upward jumps of the threshold.

  \smallskip\noindent\textbf{Removing the yield.}
  Here $z_0=v_R(t;0)=v_R(0;c)\le z$ by \eqref{eq:vStc-def}. By \eqref{eq:bellman-loss} a positive loss equals $x-z_0$ and requires $z_0<x\le z$. On the two time intervals outside $[\epsilon,1-\epsilon]$ we bound each loss by $X_i$. Their total contribution is at most $2\epsilon\sum_i\E X_i\le2K\epsilon$ by independence.

  On the middle time interval, values with $z_0<x\le z_0+\kappa$ contribute at most
  \[
    \sum_i\E\min\{X_i,\kappa\}
    =\int_0^\kappa H(x)\,dx
    \le\kappa\bigl(K+1+\log(1/\kappa)\bigr)
  \]
  by \eqref{eq:H-bound}. For $z-\kappa\le x\le z$, drop the survival indicator and bound the loss by $X_i$. Apply \eqref{eq:band-time} with $J=[X_i,X_i+\kappa]$ to get at most $K\kappa/a_\epsilon$ in total. These two bounds may overlap.

  The remaining values satisfy $z_0+\kappa<x<z-\kappa$. The loss is at most $1$ by \eqref{eq:Xi-bound}. In forward time, each still unseen label has conditional arrival intensity $1/t$ at remaining time $t$, and its mark retains its original law. Thus the expected number of such reached arrivals is
  \[
     \int_\epsilon^{1-\epsilon}\frac{M_n(t,\kappa)}{t}\,dt
        \le \frac{nE_n}{b_*}\int_\epsilon^{1-\epsilon}\frac{dt}{t}
        =B_{\epsilon,\kappa}\,nE_n
  \]
  by \cref{prop:crossing}. To see the factor $1/t$ directly, fix label $i$ and expose the other labels. Up to the decision at $t$, the history before $i$ arrives is the same whether $\bar U_i=t$ or $\bar U_i<t$. In $M_n(t,\kappa)$ the event $\bar U_i\le t$ has probability $t$, whereas arrival in $dt$ has density one. The mark law is independent in both cases. Integrating and summing over $i$ gives the stated formula. This proves \eqref{eq:cost-zero}.

  \smallskip\noindent\textbf{Increasing the yield.}
  From \eqref{eq:vStc-def}, $0\le z_{c+h}-z\le ht$. A positive loss requires $z<x<z_{c+h}$, in which case $\pi_c$ stops. There can be at most one such loss on a path, so $t<\epsilon$ costs at most $\epsilon h$. For $\epsilon\le t\le1$ we have $x>z\ge ct\ge\epsilon/4$. Drop survival, bound the loss by $h$, and apply \eqref{eq:band-time} with $J=[X_i-h,X_i]$. The resulting bound is
  \[
     h\sum_i\Prob(X_i>\epsilon/4)\frac{h}{a_\epsilon}
        \le L_\epsilon h^2.
  \]
  Only the slope at rate $c$ enters this estimate. No upper restriction on $c+h$ is needed.
\end{proof}

\begin{proof}[Proof of \cref{thm:lower}]
  By \eqref{eq:Xi-bound} and \eqref{eq:Cstar-bound}, the ordinary instance satisfies $X_i\le3/4$ and $D_0=1-c\ge1/4$. Apply \cref{thm:bounded-impossibility} with $d_0=1/4$ to obtain $G(0)\ge g_*>0$ uniformly in $n$. Its proof in \cref{sec:bounded} uses the continuous approximation \eqref{eq:Phi-ge-rho} independently of the present argument.

  Set $\Delta_n=R_n^{\mathrm{ro}}-\rho$. Since $D_0+c=1$, \eqref{eq:sandwich} gives
  \[
     G(c)\ge0,\quad E_n\ge0,\qquad G(c)+E_n=W_n^{\mathrm d}-\rho\le\Delta_n.
  \]
  Also $G(c+h)\ge0$ by \eqref{eq:Phi-ge-rho} with benchmark $D_0+c+h=1+h$. Dropping this nonnegative term from the left of \eqref{eq:three-rate} and using \cref{lem:two-regrets}, we obtain
  \begin{equation}
    \label{eq:quantitative-close}
    \begin{aligned}
       g_* \le {}&
       \left(1+\frac{3}{4h}\right)\Delta_n+B_{\epsilon,\kappa}\,n\Delta_n\\
       &+(2K+3/4)\epsilon
       +\kappa\bigl(K+1+\log(1/\kappa)+K/a_\epsilon\bigr)
       +\tfrac34 L_\epsilon h .
    \end{aligned}
  \end{equation}
  First choose $\epsilon\in(0,1/2)$ so that $(2K+3/4)\epsilon\le g_*/6$.
  With $\epsilon$ fixed, choose $0<\kappa<1$ so that $\kappa(K+1+\log(1/\kappa)+K/a_\epsilon)\le g_*/6$. This is possible since $\kappa\log(1/\kappa)\to0$. Finally take
  \[
      h=\min\{1,\,2g_*/(9L_\epsilon)\}>0 .
  \]
  Then $\tfrac34 L_\epsilon h\le g_*/6$. All three choices and the resulting $N_*,B_{\epsilon,\kappa}$ are independent of $n$ and of the chosen $c$. For $n\ge\max\{2,N_*\}$,
  \[
     n\Delta_n\ \ge\
       \frac{g_*}{2(1+3/(4h)+B_{\epsilon,\kappa})}>0 .
  \]
  This proves \eqref{eq:lower-main}.
\end{proof}

%==============================================================================
\section{Bounded ordinary values force a positive gap}
\label{sec:bounded}
%==============================================================================

We prove \cref{thm:bounded-impossibility} for an arbitrary finite instance. We use the compactification in \cref{lem:compactification} and the approximation \eqref{eq:Phi-ge-rho} from \cref{sec:decoupling}. Neither uses \cref{thm:lower} or the crossing argument.

\begin{proof}[Proof of \cref{thm:bounded-impossibility}]
  Fix independent random variables $X_1,\ldots,X_m$ supported on $[0,1]$. Set
  \[
     D=\E\max_i X_i\ge d_0>0,\qquad V=V^{\mathrm{ro}}(X_1,\ldots,X_m),\qquad
     \delta=\tfrac14(1-\rho)d_0,
  \]
  where $\rho=R_\infty^{\mathrm{ro}}\in[1/2,3/4]$. If $D-V<2\delta$, then $V-\rho D>2\delta$. We may therefore assume $D-V\ge 2\delta$.

  \smallskip\noindent\textbf{High values on distinct labels.}
  For $M_{\max}=\max_i X_i\le 1$ we have
  \[
    2\delta \le \E[M_{\max} - V] \le \E[(M_{\max} - V)^+]
    \le \delta + \Prob(M_{\max} > V + \delta),
  \]
  so
  \begin{equation}
    \label{eq:Mmax-tail}
    \Prob\Bigl(\max_i X_i > V + \delta\Bigr) \ge \delta.
  \end{equation}
  Truncate each $X_i$ at $V$ by setting $\tilde{X}_i := \min(X_i, V)$ and rare mass $c_i := \E[(X_i - V)^+]$. Exactly as in \cref{lem:truncation}, because all continuation values are at most $V$, the online optimal value remains $V$, whereas the offline expectation increases to $D + \Delta$, where
  \[
    \Delta := \sum_i \E[(X_i - V)^+] - \E\bigl[(\max_i X_i - V)^+\bigr] \ge 0.
  \]
  By \cref{lem:compactification}, $V\ge R_m^{\mathrm{ro}}(D+\Delta)\ge\rho(D+\Delta)$. Define $p_j=\Prob(X_j>V+\delta)$ and let $N_{\mathrm{hi}}$ count the labels above $V+\delta$. Each such label other than a maximizer adds at least $\delta$ to the sum of excesses beyond the largest excess. Hence
  \[
     V-\rho D\ge \rho\Delta\ge\rho\delta\,\E[(N_{\mathrm{hi}}-1)^+].
  \]
  By \eqref{eq:Mmax-tail}, $\sum_j p_j\ge\delta$. If every $p_j<\delta/8$, take a minimal prefix of labels whose probabilities sum to at least $\delta/4$. The prefix has sum less than $3\delta/8$, leaving at least $\delta/4$ in its complement. Each group contains a high value with probability at least $1-\exp(-\delta/4)$. The two events are independent, so
  \[
      V-\rho D\ge\rho\delta(1-e^{-\delta/4})^2.
  \]
  In the remaining case there is a label $i$ with
  \begin{equation}
    \label{eq:single-item-p}
    p := \Prob(X_i > V + \delta) \ge \frac{\delta}{8} =: p_0 > 0.
  \end{equation}

  \smallskip\noindent\textbf{Lowering a high value and paying for waiting.}
  Fix item $i$ satisfying \eqref{eq:single-item-p}, set $\eta := \delta/4 > 0$, and let $\lambda \in (0, 1]$ be a small constant chosen below. Form a modified continuous yield-rate model by replacing $X_i$ with
  \[
    X_i' := X_i - \eta\,\ind_{\{X_i > V + \delta\}},
  \]
  leaving all $X_j$ ($j \ne i$) unchanged, and adding a deterministic continuous yield rate $a := (1 + \lambda) p \eta$. Since $\max(X_i', \max_{j \ne i} X_j) \ge \max_j X_j - \eta\,\ind_{\{X_i > V + \delta\}}$ pointwise, the inherited prophet benchmark $D' := \E[\max(X_i', \max_{j \ne i} X_j)] + a$ satisfies
  \begin{equation}
    \label{eq:Dprime-lb}
    D' \ge D - p\eta + (1 + \lambda) p\eta = D + \lambda p\eta.
  \end{equation}
  Write $v'_R(t)$ for the modified Bellman value on a subset $R$ with time $t$ left, and $v_R^0$ for the original zero-rate value on $R$. The prime here denotes a change of instance. For every $R$ and $0\le t\le1$,
  \begin{equation}
    \label{eq:modified-bellman}
    -p\eta\,\ind_{\{i\in R\}}\le v'_R(t)-v_R^0\le at .
  \end{equation}
  Indeed the ordinary Bellman operator of $i$ changes at any fixed continuation value $z$ by
  \[
      0\le \E[\max(X_i,z)-\max(X_i',z)]\le p\eta.
  \]
  The other operators are unchanged and all are nondecreasing and $1$-Lipschitz. Induction in \eqref{eq:bellman} thus gives the zero-rate comparison, with the loss charged only once. Adding the yield increases the value by at most $at$ by \eqref{eq:vStc-def}.

  Let $V'=v'_{[m]}(1)$ and choose the optimal rule $\pi'$ that accepts ties. By subset and horizon monotonicity, $v'_R(t)\le V'\le V+a$ for every $R,t$. On $E_{\mathrm{hi}}=\{X_i>V+\delta\}$ we have
  \[
    X_i' = X_i - \eta > V + \frac{3}{4}\delta > V + 2\cdot\frac{\delta}{4} \ge V + (1 + \lambda) p\eta \ge V',
  \]
  so $\pi'$ \emph{always} accepts $X_i'$ whenever it reaches item $i$ and $E_{\mathrm{hi}}$ occurs.

  Write $T$ for the expected forward stopping time of $\pi'$ (time $1$ if no item is accepted), and $q$ for the probability of reaching label $i$. On the original instance simulate the same forward clock by sorting independent uniforms, transform $X_i$ into $X_i'$ for the decision, and keep the original payoff if the rule accepts. This simulation uses no future information. Reaching $i$ is independent of $X_i$. We recover $\eta$ on the event of reaching $i$ with $E_{\mathrm{hi}}$, of probability $qp$, and forgo the yield $aT$ in expectation. Thus $V\ge V'-aT+p\eta q$, or
  \begin{equation}
    \label{eq:Vprime-V}
    V' - V \le (1 + \lambda) p\eta T - p\eta q.
  \end{equation}

  \smallskip\noindent\textbf{Coupling the stopping times.}
  Use forward uniform arrival times $U_j \stackrel{\mathrm{i.i.d.}}{\sim} \Unif[0, 1]$ (smaller $U_j$ arrives earlier), and condition on $\mathcal{G}_{-i} := \{(U_j, X_j)\}_{j \ne i}$. Let $T^- \in [0, 1]$ be the forward stopping time of $\pi'$ on the hypothetical trajectory in which item $i$ never arrives (so $i$ stays in the remaining set throughout $[0, 1]$; set $T^- := 1$ if $\pi'$ never stops). Because prior to $U_i$ the remaining set contains $i$, $\pi'$ reaches item $i$ before stopping if and only if $U_i < T^-$ (up to the null event $U_i = T^-$), giving $q = \E[T^-]$.

  Compare the actual forward stopping time $\tau_{\mathrm{real}}$ of $\pi'$ with $T^-$ across all four exhaustive cases (up to the null event $U_i = T^-$):
  \begin{itemize}[leftmargin=2em,itemsep=2pt]
    \item If $U_i > T^-$, then $\pi'$ already stopped at $T^-$, so $\tau_{\mathrm{real}} = T^-$.
    \item If $U_i < T^-$ and $X_i'$ is rejected, then after time $U_i$ the remaining set omits $i$ and every continuation value is no larger than in the $i$-absent trajectory. Because $\pi'$ accepts ties, if $T^- < 1$ and $\pi'$ has not stopped earlier, the item arriving at $T^-$ still meets or exceeds its lowered threshold, so $\tau_{\mathrm{real}} \le T^-$.
    \item If $U_i < T^-$, $E_{\mathrm{hi}}^c$ occurs, and $X_i'$ is accepted, then $\tau_{\mathrm{real}} = U_i < T^-$.
    \item If $U_i < T^-$ and $E_{\mathrm{hi}}$ occurs (conditional probability $p$, independent of $U_i$), then $\pi'$ stops immediately at $\tau_{\mathrm{real}} = U_i = T^- - (T^- - U_i)$.
  \end{itemize}
  All four cases are summarized by the pathwise inequality $\tau_{\mathrm{real}} \le T^- - \ind_{\{U_i < T^-\} \cap E_{\mathrm{hi}}}(T^- - U_i)$. Taking expectations over $(U_i, X_i)$ given $\mathcal{G}_{-i}$, then over $\mathcal{G}_{-i}$, and applying Jensen's inequality $\E[(T^-)^2] \ge (\E[T^-])^2 = q^2$ yields
  \begin{equation}
    \label{eq:T-q-gap}
    T \le \E[T^-] - p\,\E\int_0^{T^-} (T^- - u)\,du
    = q - \frac{p}{2}\E\bigl[(T^-)^2\bigr]
    \le q - \frac{p}{2} q^2.
  \end{equation}
  Substituting \eqref{eq:T-q-gap} into \eqref{eq:Vprime-V} and maximizing the quadratic over $q \in \R$ (attained at $q^* = \frac{\lambda}{(1+\lambda)p}$) gives
  \begin{equation}
    \label{eq:Vprime-V-quad}
    V' - V \le p\eta\Bigl(\lambda q - \frac{(1 + \lambda) p}{2} q^2\Bigr)
    \le \frac{\eta\lambda^2}{2(1 + \lambda)}.
  \end{equation}
  On the other hand, applying \eqref{eq:Phi-ge-rho} directly to the modified ordinary instance $(X_i', (X_j)_{j \ne i})$ with yield rate $a = (1 + \lambda)p\eta$ yields
  \begin{equation}
    \label{eq:Vprime-rhoDprime}
    V' \ge \rho D' \ge \rho D + \rho\lambda p\eta.
  \end{equation}
  Combining \eqref{eq:Vprime-V-quad} and \eqref{eq:Vprime-rhoDprime} yields
  \[
    V - \rho D
    \ge \eta\Bigl(\rho\lambda p - \frac{\lambda^2}{2(1 + \lambda)}\Bigr)
    \ge \eta\Bigl(\rho\lambda p_0 - \frac{\lambda^2}{2}\Bigr).
  \]
  Take $\lambda=\rho p_0\in(0,1]$. Combining the three cases gives the uniform bound
  \begin{equation}
    \label{eq:bounded-gap}
    V-\rho D\ \ge\
    g_{\rm b}(d_0):=\min\left\{2\delta,\ \rho\delta(1-e^{-\delta/4})^2,\
                      \frac{\eta(\rho p_0)^2}{2}\right\}>0 ,
  \end{equation}
  where $\eta=\delta/4$ and $p_0=\delta/8$. In particular the constant used in \cref{sec:regret} can be taken to be $g_*=g_{\rm b}(1/4)$. To obtain the equivalent assertion about support, any subsequence with essential supremum at most $A$ times the prophet value could be rescaled to $[0,1]$ with $D\ge1/A$. The bound above rules out convergence of its ratios to $\rho$.
\end{proof}

%==============================================================================
\section{Concluding Remarks and Open Problems}
\label{sec:conclusion}
%==============================================================================

The leading i.i.d.\ correction is $C_{\mathrm{iid}}/n$. For random order the gap also has order $1/n$, even though the proof leaves the limiting competitive ratio undetermined. Two questions concern the existence and value of a leading constant.
\begin{enumerate}[leftmargin=2em,itemsep=4pt]
  \item \emph{Order selection.} Does $n(R_n^{\mathrm{os}}-\Gamma^\star)$ converge? If so, what is its limit? By \cref{cor:os-limsup}, every limit point lies in $[1/800,C_{\mathrm{iid}}]$. The common limiting ratio and the common rate leave room for different leading constants.
  \item \emph{Random order.} Does $n(R_n^{\mathrm{ro}}-R_\infty^{\mathrm{ro}})$ converge? If so, what is its limit? \Cref{thm:upper,thm:lower} bound this sequence away from zero and infinity for all sufficiently large $n$. The coefficient in \cref{ex:one-det-N-rare} describes a single family with a different limiting ratio.
\end{enumerate}
Our lower bound uses conservative estimates for avoiding jumps and for the gain from learning the remaining count. Improving these estimates could give more useful finite-horizon guarantees. The role of visible identities is another question, since both the compression argument and the threshold path use the set of remaining labels.

\bibliographystyle{plain}
\bibliography{references}

\begin{thebibliography}{10}

\bibitem{azar2018prophet}
Yossi Azar, Ashish Chiplunkar, and Haim Kaplan.
\newblock Prophet secretary: Surpassing the $1-1/e$ barrier.
\newblock In {\em Proceedings of the 2018 ACM Conference on Economics and
  Computation (EC)}, pages 303--318, 2018.

\bibitem{bubna2023prophet}
Archit Bubna and Ashish Chiplunkar.
\newblock Prophet inequality: Order selection beats random order.
\newblock In {\em Proceedings of the 24th ACM Conference on Economics and
  Computation (EC)}, pages 302--336, 2023.
\newblock Full version: arXiv:2211.04145.

\bibitem{chawla2010multi}
Shuchi Chawla, Jason~D. Hartline, David~L. Malec, and Balasubramanian Sivan.
\newblock Multi-parameter mechanism design and sequential posted pricing.
\newblock In {\em Proceedings of the 42nd ACM Symposium on Theory of Computing
  (STOC)}, pages 311--320, 2010.

\bibitem{chen2025prophet}
Ziyun Chen, Zhiyi Huang, Dongchen Li, and Zhihao~Gavin Tang.
\newblock Prophet secretary and matching: The significance of the largest item.
\newblock In {\em Proceedings of the 2025 Annual ACM-SIAM Symposium on Discrete
  Algorithms (SODA)}, pages 1371--1401, 2025.
\newblock Full version: arXiv:2411.01191.

\bibitem{correa2021posted}
Jos{\'e} Correa, Patricio Foncea, Ruben Hoeksma, Tim Oosterwijk, and Tjark
  Vredeveld.
\newblock Posted price mechanisms and optimal threshold strategies for random
  arrivals.
\newblock {\em Mathematics of Operations Research}, 46(4):1452--1478, 2021.

\bibitem{correa2021prophet}
Jos{\'e} Correa, Raimundo Saona, and Bruno Ziliotto.
\newblock Prophet secretary through blind strategies.
\newblock {\em Mathematical Programming}, 190(1--2):483--521, 2021.

\bibitem{ehsani2018prophet}
Soheil Ehsani, MohammadTaghi Hajiaghayi, Thomas Kesselheim, and Sahil Singla.
\newblock Prophet secretary for combinatorial auctions and matroids.
\newblock In {\em Proceedings of the Twenty-Ninth Annual ACM-SIAM Symposium on
  Discrete Algorithms (SODA)}, pages 700--714, 2018.

\bibitem{esfandiari2017prophet}
Hossein Esfandiari, MohammadTaghi Hajiaghayi, Vahid Liaghat, and Morteza
  Monemizadeh.
\newblock Prophet secretary.
\newblock {\em SIAM Journal on Discrete Mathematics}, 31(3):1685--1701, 2017.

\bibitem{giambartolomei2023prophet}
Giordano Giambartolomei, Frederik Mallmann-Trenn, and Raimundo Saona.
\newblock Prophet inequalities: Separating random order from order selection.
\newblock arXiv:2304.04024v6, 2024.
\newblock v1 submitted April 2023; v6 revised November 2024.

\bibitem{hill1982comparisons}
Theodore~P. Hill and Robert~P. Kertz.
\newblock Comparisons of stop rule and supremum expectations of i.i.d.\ random
  variables.
\newblock {\em The Annals of Probability}, 10(2):336--345, 1982.

\bibitem{kertz1986stop}
Robert~P. Kertz.
\newblock Stop rule and supremum expectations of i.i.d.\ random variables: a
  complete comparison by conjugate duality.
\newblock {\em Journal of Multivariate Analysis}, 19(1):88--112, 1986.

\bibitem{krengel1977semiamarts}
Ulrich Krengel and Louis Sucheston.
\newblock Semiamarts and finite values.
\newblock {\em Bulletin of the American Mathematical Society}, 83(4):745--747,
  1977.

\bibitem{krengel1978amarts}
Ulrich Krengel and Louis Sucheston.
\newblock On semiamarts, amarts, and processes with finite value.
\newblock In James Kuelbs, editor, {\em Probability on Banach Spaces}, volume~4
  of {\em Advances in Probability and Related Topics}, pages 197--266. Marcel
  Dekker, 1978.

\bibitem{li2026meanonly}
Dongchen Li.
\newblock Breaking $0.70$ in prophet secretary using only the mean: A simple
  two-stage running-max algorithm and precommitted limits.
\newblock arXiv:2611.40741v2, 2026.
\newblock v1 submitted November 2026; v2 revised December 2026.

\bibitem{li2026sharp}
Dongchen Li.
\newblock The sharp order-selection prophet inequality.
\newblock Preprint (manuscript, December 2026), 2026.

\bibitem{peng2022order}
Bo~Peng and Zhihao~Gavin Tang.
\newblock Order selection prophet inequality: From threshold optimization to
  arrival time design.
\newblock In {\em Proceedings of the 63rd IEEE Symposium on Foundations of
  Computer Science (FOCS)}, pages 171--178, 2022.

\bibitem{peng2026order}
Bo~Peng and Zhihao~Gavin Tang.
\newblock Order-selection prophet inequality (almost) goes i.i.d.
\newblock arXiv:2610.34892, 2026.

\bibitem{samuelcahn1984comparison}
Ester Samuel-Cahn.
\newblock Comparison of threshold stop rules and maximum for independent
  nonnegative random variables.
\newblock {\em The Annals of Probability}, 12(4):1213--1216, 1984.

\bibitem{sion1958general}
Maurice Sion.
\newblock On general minimax theorems.
\newblock {\em Pacific Journal of Mathematics}, 8(1):171--176, 1958.

\bibitem{yan2011mechanism}
Qiqi Yan.
\newblock Mechanism design via correlation gap.
\newblock In {\em Proceedings of the 22nd Annual ACM-SIAM Symposium on Discrete
  Algorithms (SODA)}, pages 710--719, 2011.

\end{thebibliography}

%==============================================================================
\appendix
\crefalias{section}{appendix}
\section{Exact Computations for the Random-Order Toy Families}
\label{app:toy}
%==============================================================================

For completeness, we provide the full elementary derivations of \eqref{eq:toy-dual-asymp}--\eqref{eq:toy-dual-ratio} and \eqref{eq:toy-1J-asymp} from \cref{sec:overview}.

\begin{proposition}[Exact closed form for \cref{ex:one-det-N-rare}]
  \label[proposition]{prop:toy-dual-exact}
  For $X_0 \equiv 1$ and $N$ i.i.d.\ rare jackpots of mean $c/N$ each ($M \to \infty$ first, total $n = N + 1$ items), if $c > 1$, let $k^* := \lfloor N/c \rfloor$ and $\theta := N/c - k^* \in [0, 1)$. Then \eqref{eq:toy-dual} satisfies the exact identities
  \begin{align*}
    V_N(c) &= c + \frac{1}{2c} + \frac{c - 1}{2c(N + 1)} + \frac{c\,\theta(1 - \theta)}{2N(N + 1)},\\
    r_N(c) &= \frac{c + \frac{1}{2c}}{1 + c} + \frac{c - 1}{2c(1 + c)}\cdot\frac{1}{n}
             + \frac{c\,\theta(1 - \theta)}{2(1 + c)(n - 1)n}
            = \frac{c + \frac{1}{2c}}{1 + c} + \frac{c - 1}{2c(1 + c)}\cdot\frac{1}{N} + O(N^{-2}).
  \end{align*}
  At the unique minimizer $c^* = \frac{1 + \sqrt{3}}{2}$ of $r_\infty(c) = \frac{2c^2 + 1}{2c(1 + c)}$, we have
  \[
    r_\infty(c^*) = \sqrt{3} - 1 \approx 0.7320508,
    \qquad
    \frac{c^* - 1}{2c^*(1 + c^*)} = \frac{9 - 5\sqrt{3}}{6} \approx 0.056624327.
  \]
  If $0 < c \le 1$, then $V_N(c) = 1 + c/2$ and $r_N(c) = \frac{1 + c/2}{1 + c}$ identically for all $N \ge 1$.
\end{proposition}

\begin{proof}
  For fixed $N, c$ and $M > \max(1, c/N)$, set $q := 1 - c/(NM)$. The offline expectation is $D_N^{(M)} = 1 + (M - 1)(1 - q^N) \to 1 + c$ as $M \to \infty$. Conditioned on $k \in \{0, \dots, N\}$ rare jackpots remaining after $X_0 \equiv 1$ arrives (uniformly distributed over $\{0, \dots, N\}$), any realized jackpot $M > 1$ is accepted immediately, so the conditional optimal online reward is
  \[
    M(1 - q^{N - k}) + q^{N - k}\max\bigl\{1,\, M(1 - q^k)\bigr\}
    \xrightarrow{M \to \infty}
    c\Bigl(1 - \frac{k}{N}\Bigr) + \max\Bigl(1,\, \frac{ck}{N}\Bigr)
    = c + \Bigl(1 - \frac{ck}{N}\Bigr)^+.
  \]
  Averaging over $k \in \{0, \dots, N\}$ recovers \eqref{eq:toy-dual}.

  For $c > 1$, the linear expression $1 - ck/N$ is nonnegative on $0 \le k \le k^*$ (vanishing at $k = k^*$ when $N/c \in \N$) and strictly negative for $k > k^*$, so the positive-part sum truncates at $k^*$:
  \begin{align*}
    \sum_{k=0}^{N} \Bigl(1 - \frac{ck}{N}\Bigr)^+
    &= \sum_{k=0}^{k^*} \Bigl(1 - \frac{ck}{N}\Bigr)
     = (k^* + 1)\Bigl(1 - \frac{c k^*}{2N}\Bigr)\\
    &= \Bigl(\frac{N}{c} + 1 - \theta\Bigr)\Bigl(\frac{1}{2} + \frac{c\theta}{2N}\Bigr)
     = \frac{N}{2c} + \frac{1}{2} + \frac{c\,\theta(1 - \theta)}{2N},
  \end{align*}
  where the two linear $\theta$-terms $\frac{\theta}{2}$ and $-\frac{\theta}{2}$ cancel identically. Dividing by $N + 1 = n$ and writing $\frac{N/(2c) + 1/2}{N+1} = \frac{1}{2c} + \frac{c - 1}{2c(N+1)}$ gives the exact formulas for $V_N(c)$ and $r_N(c) = V_N(c)/(1 + c)$. Since $\frac{1}{N+1} = \frac{1}{N} + O(N^{-2})$ and $0 \le \theta(1 - \theta) \le \frac{1}{4}$, the $1/N$ expansion also follows immediately.

  Differentiating $r_\infty(c) = \frac{2c^2 + 1}{2c^2 + 2c}$ gives $r_\infty'(c) = \frac{4c^2 - 4c - 2}{(2c^2 + 2c)^2} = 0 \iff 2c^2 = 2c + 1$, whose positive root is $c^* = \frac{1 + \sqrt{3}}{2}$. Using $2(c^*)^2 = 2c^* + 1$, we obtain $r_\infty(c^*) = \frac{2c^* + 2}{4c^* + 1} = \frac{3 + \sqrt{3}}{3 + 2\sqrt{3}} = \sqrt{3} - 1$, and
  \[
    \frac{c^* - 1}{2c^*(1 + c^*)}
    = \frac{(\sqrt{3} - 1)/2}{4c^* + 1}
    = \frac{\sqrt{3} - 1}{2(3 + 2\sqrt{3})}
    = \frac{(\sqrt{3} - 1)(2\sqrt{3} - 3)}{6}
    = \frac{9 - 5\sqrt{3}}{6} \approx 0.056624327.
  \]
  Finally, if $0 < c \le 1$, then $1 - ck/N \ge 0$ for all $0 \le k \le N$, so $\frac{1}{N+1}\sum_{k=0}^N (1 - ck/N) = 1 - \frac{c}{2}$, yielding $V_N(c) = 1 + c/2$ independently of $N$.
\end{proof}

\cref{tab:dual-family} illustrates the convergence of both $N(r_N(c^*) - r_\infty(c^*))$ and $n(r_N(c^*) - r_\infty(c^*))$ (with $n = N + 1$) to $(9 - 5\sqrt{3})/6 \approx 0.056624327$ across finite values of $N$.

\begin{table}[H]
  \centering
  \footnotesize
  \setlength{\tabcolsep}{5pt}
  \caption{Exact numerical verification of \cref{ex:one-det-N-rare} at $c^* = (1+\sqrt{3})/2$ ($n = N + 1$). Both $N(r_N(c^*) - r_\infty(c^*))$ and $n(r_N(c^*) - r_\infty(c^*))$ converge to $(9 - 5\sqrt{3})/6 \approx 0.056624327$, which is specific to this family and not a global prophet-secretary constant.}
  \label{tab:dual-family}
  \vspace{4pt}
  \begin{tabular}{rrrrrrr}
    \toprule
    $N$ & $n = N + 1$ & $k^* = \lfloor N/c^* \rfloor$ & $V_N(c^*)$ & $r_N(c^*)$ & $N(r_N - r_\infty)$ & $n(r_N - r_\infty)$ \\
    \midrule
    $1$     & $2$     & $0$    & $1.86602540$ & $0.78867513$ & $0.05662433$ & $0.11324865$ \\
    $3$     & $4$     & $2$    & $1.77451905$ & $0.75000000$ & $0.05384758$ & $0.07179677$ \\
    $10$    & $11$    & $7$    & $1.74558257$ & $0.73777000$ & $0.05719197$ & $0.06291117$ \\
    $100$   & $101$   & $73$   & $1.73338831$ & $0.73261610$ & $0.05652964$ & $0.05709493$ \\
    $1000$  & $1001$  & $732$  & $1.73218468$ & $0.73210739$ & $0.05658167$ & $0.05663825$ \\
    $10000$ & $10001$ & $7320$ & $1.73206421$ & $0.73205647$ & $0.05662588$ & $0.05663154$ \\
    $\infty$ & ---    & ---    & $\sqrt{3} \approx 1.73205081$ & $\sqrt{3}-1 \approx 0.73205081$ & $0.05662433$ & $0.05662433$ \\
    \bottomrule
  \end{tabular}
\end{table}

\begin{proposition}[Asymptotic expansion for \cref{ex:n-iid-one-jackpot}]
  \label[proposition]{prop:toy-1J-exact}
  For $X_1, \dots, X_n \stackrel{\mathrm{i.i.d.}}{\sim} \Bern(\lambda/n)$ and one rare jackpot $X_0 \sim M\cdot\Bern(c/M)$ ($M \to \infty$ first, then $n \to \infty$) with $c \ge 1$ and $\lambda > 0$, the exact values in \eqref{eq:toy-1J} satisfy $r_n^{\mathrm{1J}}(\lambda, c) := V_n^{\mathrm{1J}}(\lambda, c)/D_n^{\mathrm{1J}}(\lambda, c) = r_\infty^{\mathrm{1J}}(\lambda, c) + A_r(\lambda, c)/n + O(n^{-2})$, where
  \[
    V_\infty = c + 1 - \frac{1 - e^{-\lambda}}{\lambda},
    \qquad
    D_\infty = c + 1 - e^{-\lambda},
    \qquad
    r_\infty^{\mathrm{1J}}(\lambda, c) = \frac{V_\infty}{D_\infty},
  \]
  and $A_r(\lambda, c) = \frac{A_V D_\infty - V_\infty A_D}{D_\infty^2}$ with $A_V = \frac{(1 - e^{-\lambda}) - e^{-\lambda}(\lambda + \lambda^2/2)}{\lambda}$ and $A_D = \frac{\lambda^2}{2} e^{-\lambda}$. In particular, for $c = \lambda = 1$,
  \[
    r_\infty^{\mathrm{1J}}(1, 1) = \frac{1 + e^{-1}}{2 - e^{-1}} \approx 0.8380995,
    \qquad
    A_r(1, 1) = \frac{2 - \frac{13}{2} e^{-1} + 2 e^{-2}}{(2 - e^{-1})^2} \approx -0.0452530.
  \]
\end{proposition}

\begin{proof}
  For fixed $\lambda > 0$, $c \ge 1$, $n \ge \lambda$, and $M > \max(1, c)$, set $q := 1 - \lambda/n$. Before $X_0$ arrives, waiting for $X_0$ already guarantees expected reward at least $c \ge 1$, so rejecting every ordinary $1$ before $X_0$ is optimal; if $X_0$ arrives and realizes $0$, accepting the first subsequent ordinary $1$ is optimal. Thus
  \[
    D_n^{(M)} = c + \Bigl(1 - \frac{c}{M}\Bigr)(1 - q^n),
    \qquad
    V_n^{(M)} = c + \Bigl(1 - \frac{c}{M}\Bigr)\biggl(1 - \frac{1 - q^{n+1}}{(n + 1)(1 - q)}\biggr),
  \]
  and letting $M \to \infty$ yields \eqref{eq:toy-1J}. Using $\log(1 - \lambda/n) = -\frac{\lambda}{n} - \frac{\lambda^2}{2n^2} + O(n^{-3})$, we have
  \[
    \Bigl(1 - \frac{\lambda}{n}\Bigr)^n = e^{-\lambda}\Bigl(1 - \frac{\lambda^2}{2n} + O(n^{-2})\Bigr),
    \qquad
    \Bigl(1 - \frac{\lambda}{n}\Bigr)^{n+1} = e^{-\lambda}\Bigl(1 - \frac{\lambda + \lambda^2/2}{n} + O(n^{-2})\Bigr).
  \]
  Hence $D_n^{\mathrm{1J}} = c + 1 - e^{-\lambda} + \frac{\lambda^2 e^{-\lambda}}{2n} + O(n^{-2})$. Multiplying $1 - (1 - \lambda/n)^{n+1}$ by $\frac{n}{\lambda(n+1)} = \frac{1}{\lambda}(1 - \frac{1}{n} + O(n^{-2}))$ gives
  \[
    \frac{1 - (1 - \lambda/n)^{n+1}}{(n+1)(\lambda/n)}
    = \frac{1 - e^{-\lambda}}{\lambda}
      + \frac{e^{-\lambda}(\lambda + \lambda^2/2) - (1 - e^{-\lambda})}{\lambda n}
      + O(n^{-2}),
  \]
  yielding $V_n^{\mathrm{1J}} = V_\infty + A_V/n + O(n^{-2})$ and $A_r(\lambda, c) = (A_V D_\infty - V_\infty A_D)/D_\infty^2$. Plugging $c = \lambda = 1$ gives $V_\infty = 1 + e^{-1}$, $D_\infty = 2 - e^{-1}$, $A_V = 1 - \frac{5}{2}e^{-1}$, $A_D = \frac{1}{2}e^{-1}$, and $A_V D_\infty - V_\infty A_D = (1 - \frac{5}{2}e^{-1})(2 - e^{-1}) - \frac{1}{2}e^{-1}(1 + e^{-1}) = 2 - \frac{13}{2}e^{-1} + 2e^{-2}$.
\end{proof}

%==============================================================================
\section{Second-Order Logarithmic Correction for the I.I.D.\ Prophet Inequality}
\label{app:iid-log}
%==============================================================================

In \cref{sec:iid} we showed that $R_n^{\mathrm{iid}} = \Gamma^\star + \frac{C_{\mathrm{iid}}}{n} + O(\frac{\log n}{n^2})$. We now refine the step-defect analysis of \cref{prop:T-defect} by one order in Taylor's theorem to prove that the $\frac{\log n}{n^2}$ remainder is \emph{not} an artifact of the estimate: the singular curvature $F''(x) = -x^{-1-h}$ near $x = 0$ produces an exact second-order logarithmic term $-\frac{C_{\mathrm{iid}}}{6}\frac{\log n}{n^2}$.

\begin{theorem}[Second-order logarithmic correction for pure i.i.d.]
  \label{thm:iid-log}
  With $\Gamma^\star = (1 + \alpha_\star)^{-1}$ and $C_{\mathrm{iid}} = \frac{(\Gamma^\star)^2}{2 D_\star}$ as in \eqref{eq:C-iid-def}, the finite-$n$ worst-case i.i.d.\ competitive ratio satisfies
  \begin{equation}
    \label{eq:iid-log-main}
    R_n^{\mathrm{iid}}
    = \Gamma^\star
      + \frac{C_{\mathrm{iid}}}{n}
      - \frac{C_{\mathrm{iid}}}{6}\frac{\log n}{n^2}
      + O(n^{-2})
    \qquad (n \to \infty).
  \end{equation}
  In particular, $R_n^{\mathrm{iid}} \ne \Gamma^\star + \frac{C_{\mathrm{iid}}}{n} + O(n^{-2})$.
\end{theorem}

\begin{proof}
  Retain all notation and assumptions of \cref{prop:T-defect}: $h = 1/n$, $F(x) = F_{\alpha_n, h}(x)$, $\Delta_j = h F(x_j) \in [a_0 h, 3h]$, $a_0 j h \le x_j \le 3 j h$, and the constant threshold $j_0 = \lceil 6/a_0 \rceil$. We already proved in \eqref{eq:range1-bound} that the zero-endpoint steps contribute only
  \begin{equation}
    \label{eq:log-range1}
    \sum_{j=0}^{j_0 - 1} e_j = O(h^2).
  \end{equation}
  Consider now the interior steps $j_0 \le j \le n - 1$, where $\Delta_j \le x_j/2$ and $[x_j, x_{j+1}] \subseteq [x_j, \frac{3}{2} x_j]$. Recall $E_j(t)$ from \eqref{eq:Ej-def}, with $E_j(0) = E_j'(0) = E_j''(0) = 0$ and $E_j'''(0) = \frac{F'(x_j)^2 + F(x_j) F''(x_j)}{2 F(x_j)^3}$ from \eqref{eq:Ej3-zero}.

  \smallskip\noindent\emph{Step 1: Fourth-order Taylor remainder on $j \ge j_0$.}
  Differentiating \eqref{eq:Ej-derivs} once more yields
  \[
    E_j^{(4)}(t) = g_1'''(t) + \frac{1}{2 F_j}\bigl(4 g_2'''(t) + t g_2^{(4)}(t)\bigr),
  \]
  where $F_j = F(x_j)$, $g_1(t) = 1/F(x_j + t)$, and $g_2(t) = \log F(x_j + t)$, so by the chain rule
  \begin{align*}
    g_1''' &= \frac{-6(F')^3 + 6 F F' F'' - F^2 F'''}{F^4}, \qquad
    g_2''' = \frac{F^2 F''' - 3 F F' F'' + 2(F')^3}{F^3},\\
    g_2^{(4)} &= \frac{F^3 F^{(4)} - 4 F^2 F' F''' - 3 F^2 (F'')^2 + 12 F (F')^2 F'' - 6(F')^4}{F^4}.
  \end{align*}
  For $0\le t\le\Delta_j$, we have \[ x:=x_j+t\in[x_j,x_{j+1}]\subseteq[x_1,1],\qquad x\le\tfrac32 x_j. \] Thus $F(x) \in [a_0, 3]$, $t \le \Delta_j \le x_j/2$, and by \eqref{eq:F-higher-derivs}--\eqref{eq:F-prime-bound},
  \[
    |F'(x)| \le e\log\frac{1}{x_j}, \quad
    |F''(x)| \le \frac{e}{x_j}, \quad
    |F'''(x)| \le \frac{2e}{x_j^2}, \quad
    |F^{(4)}(x)| \le \frac{4e}{x_j^3}.
  \]
  Because $\sup_{u \in (0, 1]} u \log^k(1/u) < \infty$ for every fixed $k \ge 1$, every term in $g_1'''(t)$ and $g_2'''(t)$ is $O(1/x_j^2)$, while every term in $g_2^{(4)}(t)$ is $O(1/x_j^3)$, so multiplying by $t \le x_j/2$ gives $t |g_2^{(4)}(t)| = O(1/x_j^2)$ as well. Thus there is a constant $C_4 > 0$ (depending only on $a_0$) such that $|E_j^{(4)}(t)| \le C_4 / x_j^2$ on $[0, \Delta_j]$ for every $j \ge j_0$.

  Expanding $e_j = E_j(\Delta_j)$ to fourth order around $t = 0$ and substituting $\Delta_j = h F(x_j)$ into $\frac{\Delta_j^3}{6} E_j'''(0)$ cancels $F(x_j)^3$ identically:
  \[
    \frac{\Delta_j^3}{6} E_j'''(0)
    = \frac{h^3 F(x_j)^3}{6} \cdot \frac{F'(x_j)^2 + F(x_j) F''(x_j)}{2 F(x_j)^3}
    = \frac{h^3}{12}\bigl(F'(x_j)^2 + F(x_j) F''(x_j)\bigr),
  \]
  and the fourth-order remainder satisfies
  \[
    \left|e_j - \frac{h^3}{12}\bigl(F'(x_j)^2 + F(x_j) F''(x_j)\bigr)\right|
    \le \frac{\Delta_j^4}{24}\cdot\frac{C_4}{x_j^2}
    \le \frac{81 C_4}{24}\frac{h^4}{(a_0 j h)^2}
    = \frac{27 C_4}{8 a_0^2}\frac{h^2}{j^2}.
  \]
  Summing over $j_0 \le j \le n - 1$ yields a convergent $p$-series bound:
  \begin{equation}
    \label{eq:log-rem4}
    \sum_{j=j_0}^{n-1} \left|e_j - \frac{h^3}{12}\bigl(F'(x_j)^2 + F(x_j) F''(x_j)\bigr)\right|
    \le \frac{27 C_4}{8 a_0^2}\, h^2 \sum_{j=1}^{\infty} \frac{1}{j^2}
    = O(h^2).
  \end{equation}

  \smallskip\noindent\emph{Step 2: Extracting the $-\frac{1}{12} h^2 \log n$ term.}
  First, bound the $(F')^2$ sum. Using $0 \le F'(x_j) \le e\log(1/x_j)$, $h \le \Delta_j / a_0$, and the fact that $x \mapsto \log^2(1/x)$ is decreasing on $(0, 1]$, we obtain a telescoping Riemann-sum bound:
  \begin{align}
    0 \le \frac{h^3}{12} \sum_{j=j_0}^{n-1} F'(x_j)^2
    &\le \frac{e^2 h^2}{12 a_0} \sum_{j=j_0}^{n-1} \log^2\Bigl(\frac{1}{x_j}\Bigr)\Delta_j \nonumber\\
    &\le \frac{e^2 h^2}{12 a_0} \left[\int_{x_{j_0}}^{1} \log^2\Bigl(\frac{1}{x}\Bigr)\,dx
         + 3h \sum_{j=j_0}^{n-1}\Bigl(\log^2\frac{1}{x_j} - \log^2\frac{1}{x_{j+1}}\Bigr)\right] \nonumber\\
    &\le \frac{e^2 h^2}{12 a_0}\left[\int_0^1 \log^2\Bigl(\frac{1}{x}\Bigr)\,dx + 3h \log^2\frac{1}{x_{j_0}}\right]
     = O(h^2),
    \label{eq:log-Fprime-sq}
  \end{align}
  since $\int_0^1 \log^2(1/x)\,dx = 2$ and $h\log^2(1/x_{j_0}) = O(h\log^2 n) = O(1)$.

  Second, evaluate the singular curvature sum. Because $h F(x_j) = \Delta_j$ and $F''(x_j) = -x_j^{-1-h}$,
  \[
    \frac{h^3}{12} \sum_{j=j_0}^{n-1} F(x_j) F''(x_j)
    = -\frac{h^2}{12} \sum_{j=j_0}^{n-1} x_j^{-1-h}\Delta_j.
  \]
  Since $x \mapsto x^{-1-h}$ is decreasing on $(0, 1]$ and $\Delta_j \le 3h$, comparing each term against $\int_{x_j}^{x_{j+1}} x^{-1-h}\,dx$ gives the exact telescoping error bound
  \begin{align*}
    0 &\le \sum_{j=j_0}^{n-1} x_j^{-1-h}\Delta_j - \int_{x_{j_0}}^{1} x^{-1-h}\,dx\\
      &\le 3h \sum_{j=j_0}^{n-1} \bigl(x_j^{-1-h} - x_{j+1}^{-1-h}\bigr)
       \le 3h\, x_{j_0}^{-1-h}
       \le 3h \cdot \frac{e}{a_0 j_0 h}
       = \frac{3e}{a_0 j_0}
       = O(1).
  \end{align*}
  Meanwhile, the integral evaluates in closed form:
  \[
    \int_{x_{j_0}}^{1} x^{-1-h}\,dx
    = \frac{x_{j_0}^{-h} - 1}{h}
    = \frac{e^{h\log(1/x_{j_0})} - 1}{h}.
  \]
  By \eqref{eq:grid-bounds}, $a_0 j_0 h \le x_{j_0} \le 3 j_0 h$, so $\log(1/x_{j_0}) = \log n + O(1)$ and $u := h\log(1/x_{j_0}) \in [0, 1]$ for large $n$. Since $0 \le e^u - 1 - u \le e u^2$ for $u \in [0, 1]$, we obtain
  \[
    \int_{x_{j_0}}^{1} x^{-1-h}\,dx
    = \log\frac{1}{x_{j_0}} + O\bigl(h\log^2 n\bigr)
    = \log n + O(1),
  \]
  and therefore
  \begin{equation}
    \label{eq:log-F-doubleprime}
    \frac{h^3}{12} \sum_{j=j_0}^{n-1} F(x_j) F''(x_j)
    = -\frac{1}{12} h^2 \log n + O(h^2).
  \end{equation}

  \smallskip\noindent\emph{Step 3: Inversion to $\alpha_n$ and $R_n^{\mathrm{iid}}$.}
  Combining \eqref{eq:T-telescope}, \eqref{eq:log-range1}, \eqref{eq:log-rem4}, \eqref{eq:log-Fprime-sq}, and \eqref{eq:log-F-doubleprime} gives
  \[
    \mathcal{T}_h(\alpha_n) = 1 - \frac{1}{12} h^2 \log n + O(h^2).
  \]
  Matching this with \cref{lem:T-expansion} ($\mathcal{T}_h(\alpha_n) = (1 - \frac{h}{2}) I(\alpha_n) + O(h^2)$) and dividing by $1 - h/2$ yields
  \[
    I(\alpha_n) = 1 + \frac{h}{2} - \frac{1}{12} h^2 \log n + O(h^2).
  \]
  Since $\alpha_n - \alpha_\star = O(h)$ by \eqref{eq:alpha-n-asymp} and $I \in C^\infty(0, \infty)$ satisfies $I(\alpha_\star) = 1$ and $I'(\alpha_\star) = -D_\star$, Taylor expansion gives $I(\alpha_n) - 1 = -D_\star(\alpha_n - \alpha_\star) + O(h^2)$, whence
  \[
    \alpha_n = \alpha_\star - \frac{h}{2 D_\star} + \frac{1}{12 D_\star} h^2 \log n + O(h^2).
  \]
  Finally, expanding $R_n^{\mathrm{iid}} = (1 + \alpha_n)^{-1} = \Gamma^\star - (\Gamma^\star)^2(\alpha_n - \alpha_\star) + O(h^2)$ and recalling $C_{\mathrm{iid}} = \frac{(\Gamma^\star)^2}{2 D_\star}$ and $h = 1/n$ gives
  \[
    R_n^{\mathrm{iid}}
    = \Gamma^\star + \frac{(\Gamma^\star)^2}{2 D_\star}\cdot\frac{1}{n}
      - \frac{(\Gamma^\star)^2}{12 D_\star}\cdot\frac{\log n}{n^2} + O(n^{-2})
    = \Gamma^\star + \frac{C_{\mathrm{iid}}}{n} - \frac{C_{\mathrm{iid}}}{6}\frac{\log n}{n^2} + O(n^{-2}). \qedhere
  \]
\end{proof}

\end{document}